%% file: main.tex
\newif\ifConferenceVersion
\newif\ifLLNCSVersion
\newif\ifFullVersion
\newif\ifAnonymous
\newif\ifDraftNotes
\FullVersiontrue

\ifdefined\forceconference
	\ConferenceVersiontrue\LLNCSVersiontrue\FullVersionfalse
\fi

\ifdefined\forceanonymous\Anonymoustrue\fi
\ifdefined\forceauthor\Anonymousfalse\fi
\ifdefined\forcenoteson\DraftNotestrue\fi
\ifdefined\forcenotesoff\DraftNotesfalse\fi

\ifLLNCSVersion
	\documentclass[british,runningheads,envcountsect]{llncs}
\else
	\documentclass[british,letterpaper,11pt]{article}
\fi

\input{macros}

\babelprovide[import,main]{british}

\NewExpandableDocumentCommand{\papertitle}{}{Public-Key Cryptography in \texorpdfstring{\ACzero}{AC0} against \texorpdfstring{\ACzero}{AC0} from~Circuit~Lower~Bounds}

\PaperAffiliation{$\dagger$}{School of Informatics, University of Edinburgh, United Kingdom}
\PaperAuthor[$\dagger$]{Agni Datta}{agnidatta.org@gmail.com}

\PaperDate{December 21, 2026}
\PaperKeywords{public-key encryption, oblivious transfer, unconditional security, constant-depth circuits, AC0, circuit lower bounds, random restrictions, iterated permutation multiplication}

\begin{document}
\maketitle
\input{abstract}
\PrintPaperContents
\input{sections/introduction}
\input{sections/permutation-products}
\input{sections/constructions}
\input{sections/lower-bounds}

\input{sections/consequences}
\input{sections/acknowledgments}
\input{sections/ai-disclosure}

%%%%%%%%%%%%%%%%%%%%%%%%%%%%%%%%%%%%%%%%%%%%%%%%%%%%%%%%%%%%%%%%%%%%%%%%%%%%%%%%
% Bibliography
%%%%%%%%%%%%%%%%%%%%%%%%%%%%%%%%%%%%%%%%%%%%%%%%%%%%%%%%%%%%%%%%%%%%%%%%%%%%%%%%

\PrintPaperBibliography

\end{document}

%% file: macros.tex
\NewDocumentCommand{\PaperProvideSwitch}{O{false}m}{%
	\ifcsname if#2\endcsname
	\else
		\expandafter\newif\csname if#2\endcsname
		\csname #2#1\endcsname
	\fi
}
\PaperProvideSwitch{ConferenceVersion}
\PaperProvideSwitch{PublisherVersion}
\PaperProvideSwitch{LLNCSVersion}
\PaperProvideSwitch{CCSVersion}
\PaperProvideSwitch{SPVersion}
\PaperProvideSwitch{USENIXVersion}
\PaperProvideSwitch[true]{FullVersion}
\PaperProvideSwitch{Anonymous}
\PaperProvideSwitch{DraftNotes}
\newif\ifPaperArticle
\ifPublisherVersion\else\ifLLNCSVersion\else\PaperArticletrue\fi\fi
\newif\ifPaperFullArticle
\ifFullVersion\ifPaperArticle\PaperFullArticletrue\fi\fi

\usepackage{iftex}
\ifPDFTeX
	\DeclareUnicodeCharacter{03B5}{\ensuremath{\varepsilon}}
\fi
\usepackage[british]{babel}
\ifPaperArticle
	\usepackage{titlesec}
\fi
\PassOptionsToPackage{pagebackref,hyperfootnotes=false}{hyperref}
\usepackage[bottom]{footmisc}
\usepackage{hyperref}
\IfPackageLoadedTF{backref}{}{\usepackage[hyperpageref]{backref}}
\PassOptionsToPackage{capitalize}{cleveref}
\PassOptionsToPackage{classfont=sansbold}{tcscrypto}
\ifDraftNotes
	\PassOptionsToPackage{draft}{csmath}
	\PassOptionsToPackage{draft}{llncscrypto}
\else
	\PassOptionsToPackage{final}{csmath}
	\PassOptionsToPackage{final}{llncscrypto}
\fi

\ifPaperArticle
	\ifLuaTeX
		\PassOptionsToPackage{font=concrete}{csmath}
	\else
		\PassOptionsToPackage{font=latinmodern}{csmath}
	\fi
	\ifdefined\PaperFancyTheorems
		\PassOptionsToPackage{theorems=fancy,counters=shared,families=extended,starred=legacy}{csmath}
	\else
		\PassOptionsToPackage{compatibility=legacy-article}{csmath}
	\fi
	\usepackage[
		layout=true,
		graphics=true,
		table=true,
		caption=true,
		lists=true,
		quotes=true,
		microtype=true,
		annotations=true,
		references=true,
		index=true
	]{csmath}
	\usepackage[notoc]{tcscrypto}
\else
	\ifdefined\mathscr\else\usepackage[scr=dutchcal]{mathalpha}\fi
	\usepackage[
		mode=venue,
		font=inherit,
		theorems=inherit,
		paragraphs=inherit,
		cleveref=false,
		annotations=true,
		references=true,
		index=true
	]{csmath}
	\ifPublisherVersion
		\usepackage{amsthm}
		\usepackage[notoc,venuestyle]{tcscrypto}
	\else
		\usepackage[
			theorems=extended,
			references=both,
			proof-headings=complete,
			subfigures=true
		]{llncscrypto}
		\usepackage[notoc]{tcscrypto}
	\fi
\fi

\usepackage[
	tikz=true,
	metadata=true,
	references=both
]{csextras}
\usepackage[figures]{codelines}
\ifPaperArticle
	\usepackage[appendix=false]{csdeferproofs}
\else
	\usepackage[appendix=true]{csdeferproofs}
\fi
\ifPaperArticle\else
	\usepackage{bm,booktabs,colortbl,tabularx,adjustbox,setspace}
\fi
\usepackage{needspace}
\usepackage[most]{tcolorbox}
\ifUSENIXVersion
	\usepackage{usenix}
\fi

\ifPublisherVersion\else
	\counterwithin{equation}{section}
	\counterwithin{figure}{section}
	\counterwithin{table}{section}
\fi

\colorlet{PaperLink}{Blue4}
\colorlet{PaperCite}{DodgerBlue3}
\colorlet{PaperUrl}{Turquoise4}
\colorlet{PaperAccent}{PaperLink}
\colorlet{NoticeRule}{PaleVioletRed1}
\colorlet{NoticeShade}{NoticeRule!15}
\colorlet{HybridChange}{IndianRed2}
\colorlet{DiagramBase}{Aquamarine2}
\colorlet{DiagramAccent}{SlateBlue2}
\colorlet{TableHeadShade}{PaperLink!10}
\colorlet{TableStripeShade}{PaperUrl!8}

\ifLuaTeX
	\ifdefined
		\ifdefined\bm
			\RenewDocumentCommand{\bm}{m}{\symbfup{#1}}
		\else
			\NewDocumentCommand{\bm}{m}{\symbfup{#1}}
		\fi

		\RenewDocumentCommand{\mathbf}{m}{%
			\symbfup{#1}%
		}

		\RenewDocumentCommand{\mbf}{m}{%
			\symbfup{#1}%
		}
	\fi
\fi

\RenewDocumentCommand{\vec}{m}{%
	\mbf{#1}%
}

\ifCCSVersion
	\makeatletter
	\renewcommand{\@proofnamefont}{\normalfont\itshape}
	\makeatother
\fi

\ifPublisherVersion
	\makeatletter
	\@ifundefined{theorem}{%
		\theoremstyle{plain}
		\newtheorem{theorem}{Theorem}[section]
		\newtheorem{corollary}[theorem]{Corollary}
		\newtheorem{lemma}[theorem]{Lemma}
		\newtheorem{proposition}[theorem]{Proposition}
		\theoremstyle{definition}
		\newtheorem{definition}[theorem]{Definition}
		
	}{}
	\makeatother
\fi
\ifLLNCSVersion
	\NewDeferredThm{corollaryE}{corollary}
	\NewDeferredThm{deferredcorollary}{corollary}
	\NewDeferredThm{deferredlemma}{lemma}
	\NewDeferredThm{deferredtheorem}{theorem}
	\NewDeferredThm{lemmaE}{lemma}
	\NewDeferredThm{theoremE}{theorem}
\else
	\NewDeferredThmAlias{corollaryE}{corollary}
	\NewDeferredThmAlias{deferredcorollary}{corollary}
	\NewDeferredThmAlias{deferredlemma}{lemma}
	\NewDeferredThmAlias{deferredtheorem}{theorem}
	\NewDeferredThmAlias{lemmaE}{lemma}
	\NewDeferredThmAlias{theoremE}{theorem}
\fi
\NewDeferredThmAlias{deferredlemmasketch}{lemma}
\NewDeferredThmAlias{deferredtheoremsketch}{theorem}
\NewDeferredThmAlias{lemmaEsketch}{lemma}
\NewDeferredThmAlias{theoremEsketch}{theorem}

\ifPaperArticle
	\docufont{
		definitionhdr=smallcaps,
		highlighthdr=smallcaps,
		remarkhdr=smallcaps,
		theoremhdr=smallcaps,
		definitionbody=normal,
		highlightbody=normal,
		remarkbody=normal,
		theorembody=normal
	}
	\makeatletter
	\@clubpenalty=\clubpenalty
	\makeatother
	\NewDocumentCommand{\PaperQEDSquare}{}{\blacksquare}
	\ifdefined
		\RenewDocumentCommand{\PaperQEDSquare}{}{\mdlgblksquare}
	\fi
	\AtBeginDocument{%
		\SetQEDSymbol{\textcolor{PaperAccent}{\ensuremath{\scriptstyle\PaperQEDSquare}}}%
	}
\fi

\allowdisplaybreaks

\ifPaperArticle
	\makeatletter
	\IfSocketPlugExistsT{refstepcounter/target}{hyperref}{%
		\NewSocketPlug{refstepcounter/target}{paper/titlesec}{%
			\edef\ttl@Hy@saveanchor{\noexpand\MakeLinkTarget{\@currentcounter}}%
		}%
		\NewCommandCopy{\PaperHeadingRefstep}{\ttl@Hy@refstepcounter}%
		\RenewDocumentCommand{\ttl@Hy@refstepcounter}{m}{%
			\IfSocketPlugAssignedT{refstepcounter/target}{hyperref}{%
				\AssignSocketPlug{refstepcounter/target}{paper/titlesec}%
			}%
			\PaperHeadingRefstep{#1}%
			\IfSocketPlugAssignedT{refstepcounter/target}{paper/titlesec}{%
				\AssignSocketPlug{refstepcounter/target}{hyperref}%
			}%
		}%
	}
	\makeatother
\fi

\NewDocumentCommand{\PaperHyperlinkSetup}{}{%
	\hypersetup{%
		colorlinks = true,
		bookmarksnumbered = true,
		bookmarksopen = true,
		bookmarksopenlevel = 2,
		breaklinks = true,
		linktoc = all,
		pdfdisplaydoctitle = true,
		pdflang = en-GB,
		pdfpagelayout = SinglePage,
		pdfstartview = FitH,
		allcolors = PaperLink,
		citecolor = PaperCite,
		urlcolor = PaperUrl%
	}%
}
\IfClassLoadedTF{acmart}{\AtEndPreamble{\PaperHyperlinkSetup}}{\PaperHyperlinkSetup}

\ifDraftNotes
	\usepackage{lineno}
	
	\AtBeginDocument{\linenumbers}
\fi

\NewExpandableDocumentCommand{\paperrunningtitle}{}{\papertitle}

\ifPaperFullArticle
	\usepackage{appendix}
	\usepackage{epigraph}
	\usepackage{fancyhdr}
	\usepackage{footnotehyper}
	\usepackage[nottoc]{tocbibind}
	\RenewDocumentCommand{\headrulewidth}{}{%
		0pt%
	}
	\fancypagestyle{plain}{%
		\fancyhf{}\fancyfoot[C]{\normalfont\scriptsize\thepage}%
		\RenewDocumentCommand{\headrulewidth}{}{%
			0pt%
		}%
	}
\fi

\AddToHook{cmd/maketitle/after}[paper/anonymous-metadata]{%
	\ifAnonymous\hypersetup{pdfauthor={}}\fi%
}

\ExplSyntaxOn
\cs_new:Npn \paper_month_name:n #1
{
	\int_case:nn {#1}
	{
		{1} {January} {2} {February} {3} {March} {4} {April}
		{5} {May} {6} {June} {7} {July} {8} {August}
		{9} {September} {10} {October} {11} {November} {12} {December}
	}
}
\AddToHook {begindocument/end} [paper/date]
{
	\cs_set:Npn \today
	{ \paper_month_name:n {\month} ~ \int_use:N \day , ~ \int_use:N \year }
}
\ExplSyntaxOff

\ExplSyntaxOn
\bool_new:N \g_paper_metadata_bool
\seq_new:N \g_paper_authors_seq
\seq_new:N \g_paper_author_names_seq
\seq_new:N \g_paper_affiliations_seq
\prop_new:N \g_paper_affiliations_prop
\prop_new:N \g_paper_affiliation_countries_prop
\prop_new:N \g_paper_email_affiliations_prop
\prop_new:N \g_paper_affiliation_numbers_prop
\tl_new:N \g_paper_date_tl
\seq_new:N \l_paper_contacts_seq
\int_new:N \l_paper_affiliation_authors_int
\tl_new:N \l_paper_names_tl
\tl_new:N \l_paper_institutes_tl
\tl_new:N \l_paper_native_ids_tl

\NewDocumentCommand{\PaperAffiliation}{O{}mm}
{
	\bool_gset_true:N \g_paper_metadata_bool
	\prop_if_in:NnTF \g_paper_affiliations_prop {#2}
	{\PackageError{paper}{Duplicate~affiliation~#2}{Use~a~unique~affiliation~identifier.}}
	{
		\seq_gput_right:Nn \g_paper_affiliations_seq {#2}
		\prop_gput:Nnn \g_paper_affiliations_prop {#2} {#3}
		\prop_gput:Nnn \g_paper_affiliation_countries_prop {#2} {#1}
		\prop_gput:Nnx \g_paper_affiliation_numbers_prop {#2}
		{\seq_count:N \g_paper_affiliations_seq}
	}
}

\NewDocumentCommand{\PaperAuthor}{O{}O{}mm}
{
	\bool_gset_true:N \g_paper_metadata_bool
	\seq_gput_right:Nn \g_paper_authors_seq {{#1}{#3}{#4}}
	\seq_gput_right:Nn \g_paper_author_names_seq {#3}
	\tl_if_blank:nF {#2}
	{
		\clist_if_in:nnF {#1} {#2}
		{\PackageError{paper}{Email~affiliation~#2~is~not~an~affiliation~of~#3}{Choose~one~of~this~author's~affiliation~identifiers.}}
		\prop_gput:Nnn \g_paper_email_affiliations_prop {#3} {#2}
	}
}

\NewDocumentCommand{\PaperDate}{m}{\bool_gset_true:N \g_paper_metadata_bool\tl_gset:Nn \g_paper_date_tl {#1}}
\NewDocumentCommand{\PaperKeywords}{m}{\hypersetup{pdfkeywords={#1}}}

\tl_new:N \g_paper_publication_tl
\NewDocumentCommand{\PaperPublication}{m}{\bool_gset_true:N \g_paper_metadata_bool\tl_gset:Nn \g_paper_publication_tl {#1}}

\cs_new_protected:Npn \paper_validate_author:nnn #1#2#3
{
	\clist_map_inline:nn {#1}
	{
		\prop_if_in:NnF \g_paper_affiliations_prop {##1}
		{\PackageError{paper}{Unknown~affiliation~##1~for~#2}{Declare~it~with~PaperAffiliation.}}
	}
}

\cs_new_protected:Npn \paper_contact:nnn #1#2#3
{
	\clist_set:Nn \l_tmpa_clist {#1}
	\exp_args:NNV \clist_if_in:NnT \l_tmpa_clist \l_paper_affiliation_tl
	{\int_incr:N \l_paper_affiliation_authors_int}
	\tl_if_blank:nF {#3}
	{
		\prop_get:NnNF \g_paper_email_affiliations_prop {#2} \l_tmpa_tl
		{\tl_set:Nx \l_tmpa_tl {\clist_item:nn {#1}{1}}}
		\str_if_eq:eeT {\l_tmpa_tl} {\l_paper_affiliation_tl}
		{\seq_put_right:Nn \l_paper_contacts_seq {{#2}{#3}}}
	}
}

\cs_new_protected:Npn \paper_print_contact:nn #1#2
{
	\par
	\int_compare:nNnT {\l_paper_affiliation_authors_int} > {1} {#1:~}
	\href{mailto:#2}{\texttt{#2}}
}

\cs_new_protected:Npn \paper_print_contacts:n #1
{
	\tl_set:Nn \l_paper_affiliation_tl {#1}
	\seq_clear:N \l_paper_contacts_seq
	\int_zero:N \l_paper_affiliation_authors_int
	\seq_map_inline:Nn \g_paper_authors_seq {\paper_contact:nnn ##1}
	\seq_map_inline:Nn \l_paper_contacts_seq {\paper_print_contact:nn ##1}
}
\tl_new:N \l_paper_affiliation_tl

\cs_new_protected:Npn \paper_authblk_author:nnn #1#2#3
{
	\tl_if_blank:nTF {#1} {\author{#2}} {\author[#1]{#2}}
}

\cs_new_protected:Npn \paper_authblk_affiliation:n #1
{
	\affil[#1]{\prop_item:Nn \g_paper_affiliations_prop {#1}\paper_print_contacts:n{#1}}
}

\cs_new_protected:Npn \paper_llncs_author:nnn #1#2#3
{
	\tl_if_empty:NF \l_paper_names_tl {\tl_put_right:Nn \l_paper_names_tl {\and}}
	\tl_put_right:Nn \l_paper_names_tl {#2}
	\tl_if_blank:nF {#1}
	{
		\tl_clear:N \l_tmpa_tl
		\clist_map_inline:nn {#1}
		{
			\tl_if_empty:NF \l_tmpa_tl {\tl_put_right:Nn \l_tmpa_tl {,}}
			\tl_put_right:Nx \l_tmpa_tl
			{\prop_item:Nn \g_paper_affiliation_numbers_prop {##1}}
		}
		\tl_put_right:Nx \l_paper_names_tl
		{\exp_not:N\inst{\exp_not:V\l_tmpa_tl}}
	}
}

\cs_new_protected:Npn \paper_llncs_affiliation:n #1
{
	\tl_if_empty:NF \l_paper_institutes_tl {\tl_put_right:Nn \l_paper_institutes_tl {\and}}
	\prop_get:NnN \g_paper_affiliations_prop {#1} \l_tmpa_tl
	\tl_put_right:NV \l_paper_institutes_tl \l_tmpa_tl
	\tl_put_right:Nn \l_paper_institutes_tl {\paper_print_contacts:n{#1}}
}

\cs_new_protected:Npn \paper_acm_author:nnn #1#2#3
{
	\author{#2}
	\clist_map_inline:nn {#1}
	{\affiliation{\institution{\prop_item:Nn \g_paper_affiliations_prop {##1}}\country{\prop_item:Nn \g_paper_affiliation_countries_prop {##1}}}}
	\tl_if_blank:nF {#3} {\email{#3}}
}

\cs_new_protected:Npn \paper_venue_author:nnn #1#2#3
{
	\tl_if_empty:NF \l_paper_names_tl {\tl_put_right:Nn \l_paper_names_tl {\and}}
	\IfClassLoadedTF{IEEEtran}
	{\tl_put_right:Nn \l_paper_names_tl {\IEEEauthorblockN{#2}\IEEEauthorblockA{}}
		\clist_map_inline:nn {#1}
		{\tl_put_right:Nn \l_paper_names_tl {\IEEEauthorblockA{\prop_item:Nn \g_paper_affiliations_prop {##1}}}}
		\tl_if_blank:nF {#3} {\tl_put_right:Nn \l_paper_names_tl {\IEEEauthorblockA{\href{mailto:#3}{\texttt{#3}}}}}}
	{\tl_put_right:Nn \l_paper_names_tl {#2}
		\clist_map_inline:nn {#1}
		{\tl_put_right:Nn \l_paper_names_tl {\\{\small\normalfont\prop_item:Nn \g_paper_affiliations_prop {##1}}}}
		\tl_if_blank:nF {#3} {\tl_put_right:Nn \l_paper_names_tl {\\{\small\normalfont\href{mailto:#3}{\texttt{#3}}}}}}
}

\cs_new_protected:Npn \paper_apply_metadata:
{
	\seq_map_inline:Nn \g_paper_authors_seq {\paper_validate_author:nnn ##1}
	\ifdefined\papertitle
		\ifPaperFullArticle
			\title{\MakeUppercase{\large{\papertitle}}}
		\else
			\title{\papertitle}
		\fi
		\hypersetup{pdftitle={\papertitle}}
	\fi
	\tl_if_empty:NF \g_paper_publication_tl
	{
		\hypersetup{pdfsubject={\tl_use:N \g_paper_publication_tl}}
		\ifPaperArticle
			\csMathTitleDescription{\tl_use:N \g_paper_publication_tl}
		\fi
	}
	\date{\tl_use:N \g_paper_date_tl}
	\ifAnonymous
		\author{Anonymous}
		\ifLLNCSVersion\institute{}\authorrunning{Anonymous}\fi
		\hypersetup{pdfauthor={}}
	\else
		\seq_if_empty:NT \g_paper_authors_seq {\author{}}
		\seq_if_empty:NF \g_paper_authors_seq
		{
			\ifLLNCSVersion
				\seq_map_inline:Nn \g_paper_authors_seq {\paper_llncs_author:nnn ##1}
				\seq_map_function:NN \g_paper_affiliations_seq \paper_llncs_affiliation:n
				\exp_args:NV \author \l_paper_names_tl
				\exp_args:NV \institute \l_paper_institutes_tl
			\else
				\ifPublisherVersion
					\IfClassLoadedTF{acmart}
					{\seq_map_inline:Nn \g_paper_authors_seq {\paper_acm_author:nnn ##1}}
					{\seq_map_inline:Nn \g_paper_authors_seq {\paper_venue_author:nnn ##1}
						\exp_args:NV \author \l_paper_names_tl}
				\else
					\seq_if_empty:NTF \g_paper_affiliations_seq
					{
						\tl_set:Nx \l_paper_names_tl
						{\seq_use:Nnnn \g_paper_author_names_seq {~and~} {,~} {,~and~}}
						\exp_args:NV \author \l_paper_names_tl
					}
					{
						\seq_map_inline:Nn \g_paper_authors_seq {\paper_authblk_author:nnn ##1}
						\seq_map_function:NN \g_paper_affiliations_seq \paper_authblk_affiliation:n
					}
				\fi
			\fi
			\hypersetup{pdfauthor={\seq_use:Nn \g_paper_author_names_seq {~and~}}}
		}
	\fi
}
\AtEndPreamble{\bool_if:NT \g_paper_metadata_bool {\paper_apply_metadata:}}
\ExplSyntaxOff

\NewDocumentCommand{\PaperCentredSectionFormat}{}{%
	\titleformat{\section}{\normalfont\normalsize\rmfamily\scshape\centering}{}{0pt}{}%
}
\NewDocumentCommand{\PaperUnnumberedSection}{m}{%
	\section*{\texorpdfstring{\phantomsection}{}#1}%
	\addcontentsline{toc}{section}{#1}%
}
\ifPaperFullArticle
	\RenewDocumentEnvironment{abstract}{}{%
		\list{}{%
			\setlength{\leftmargin}{0.075\textwidth}%
			\setlength{\rightmargin}{0.075\textwidth}%
			\setlength{\listparindent}{1.5em}%
			\setlength{\itemindent}{\listparindent}%
			\setlength{\parsep}{0pt}%
			\setlength{\topsep}{0pt}%
			\setlength{\partopsep}{0pt}%
		}%
		\item\relax
		\small\ignorespaces
		\parhead{Abstract}\phantomsection
		\addcontentsline{toc}{section}{Abstract}%
	}{\endlist}
	\RenewDocumentCommand{\TcsDocumentHeading}{sm}{%
		\begingroup
		\PaperCentredSectionFormat
		\PaperUnnumberedSection{#2}%
		\endgroup
	}
\fi
\NewDocumentCommand{\PaperEndMatterHeading}{mm}{%
	\PaperUnnumberedSection{#1}%
	\label{#2}%
}
\DeclareDocumentEnvironment{acknowledgements}{+b}{%
	\ifAnonymous\else
		\PaperEndMatterHeading{\acknowledgementsname}{sec:acknowledgements}#1%
	\fi
}{}
\DeclareDocumentEnvironment{aidisclosure}{}{%
	\PaperEndMatterHeading{\aidisclosurename}{sec:ai-disclosure}%
	\ignorespaces
}{}
\RenewExpandableDocumentCommand{\aidisclosurename}{}{AI Methodology}
\NewTColorBox{PaperAINotice}{}{%
	enhanced, breakable, sharp corners, boxrule=0pt, frame hidden,
	colback=NoticeShade,
	borderline west={2pt}{0pt}{NoticeRule},
	left=12pt, right=12pt, top=10pt, bottom=10pt,
	before skip=\medskipamount, after skip=\medskipamount,
}
\NewDocumentCommand{\aidisclaimer}{O{%
			We used large language models during this research and in writing this
			manuscript. In the \hyperref[sec:ai-disclosure]{\aidisclosurename}
			section, we explain how we conducted the research, how and to what
			extent we used these models, the limitations of their use, and the
			ethical considerations we took into account.}}{%
	\begin{PaperAINotice}#1\end{PaperAINotice}%
}
\RenewExpandableDocumentCommand{\acknowledgementsname}{}{Acknowledgements}
\DeclareDocumentCommand{\hybchange}{m}{\textcolor{HybridChange}{#1}}

\NewDocumentCommand{\PrintDeferredProofAppendix}{}{%
	\section{Deferred Proofs}\label{app:deferred-proofs}%
	\IfDeferredProofsActive{\printDeferredProofs}{}%
}

\NewDocumentCommand{\PaperReferencesHeading}{}{%
	\begingroup
	\PaperCentredSectionFormat
	\PaperUnnumberedSection{\refname}%
	\endgroup%
}

\NewDocumentCommand{\PrintPaperBibliography}{}{%
	\begingroup
	\clearpage
	\setstretch{1}%
	\ifPaperFullArticle
		\RenewDocumentCommand{\bibsection}{}{\PaperReferencesHeading}%
	\fi
	\bibliographystyle{alphaurl}%
	\bibliography{bib/abbrev0,bib/crypto,bib/cstheory,bib/master}%
	\clearpage
	\endgroup%
}

\NewDocumentCommand{\PrintPaperContents}{}{%
	\clearpage
	{\setcounter{tocdepth}{2}%
		\ifPaperFullArticle\PaperCentredSectionFormat\fi
		\tableofcontents}%
	\clearpage%
}

\newcounter{PaperTableRow}
\NewDocumentEnvironment{publicationtable}{O{\normalsize}}{%
	\begingroup
	#1%
	\setcounter{PaperTableRow}{0}%
	\RenewDocumentCommand{\arraystretch}{}{1.35}%
	\setlength{\tabcolsep}{6pt}%
	\setlength{\aboverulesep}{0pt}%
	\setlength{\belowrulesep}{0pt}%
}{%
	\endgroup%
}

\NewExpandableDocumentCommand{\TableAlternateRow}{}{%
	\noalign{\stepcounter{PaperTableRow}}%
	\ifnum\value{PaperTableRow}=1
		\rowcolor{TableHeadShade}%
	\else
		\ifodd\value{PaperTableRow}\else
			\rowcolor{TableStripeShade}%
		\fi
	\fi
}

\NewDocumentCommand{\TableHead}{m}{%
	\textsc{#1}%
}

\Crefname{codeline}{Line}{Lines}
\CodelinesSetup{header-color=PaperAccent}
\AtBeginEnvironment{codebox}{\footnotesize}
\AtBeginEnvironment{codelines}{\footnotesize}
\usetikzlibrary{
	arrows.meta,
	backgrounds,
	calc,
	decorations.pathreplacing,
	fit,
	matrix,
	positioning,
	shapes.geometric
}
\NewDocumentCommand{\ProbCond}{m m}{\Pr\left[\begin{array}{l}#1\end{array}\,\middle|\,\begin{array}{l}#2\end{array}\right]}

\NewDocumentCommand{\keydist}{}{\mathcal{K}}
\NewDocumentCommand{\PKELossyKeyGen}{}{\algostyle{PKE.LossyKeyGen}}
\NewDocumentCommand{\PKEObvKeyGen}{}{\algostyle{PKE.ObvKeyGen}}
\NewDocumentCommand{\rl}{}{\keystyle{rl}}
\RenewDocumentCommand{\secparam}{}{n}
\NewDocumentCommand{\testdist}{}{\mathcal{P}}

\NewDocumentCommand{\OTChoose}{}{\algostyle{OT.Choose}}
\NewDocumentCommand{\OTRecover}{}{\algostyle{OT.Recover}}
\NewDocumentCommand{\OTReply}{}{\algostyle{OT.Reply}}

\NewDocumentCommand{\fix}{}{\algostyle{fix}}
\NewDocumentCommand{\idperm}{}{\operatorname{\algostyle{id}}}
\NewDocumentCommand{\layeredgraph}{m}{\mathcal{G}_{#1}}
\NewDocumentCommand{\nodist}{}{\mathcal{D}_{\mathsf{no}}}
\NewDocumentCommand{\pathlen}{}{k}
\NewDocumentCommand{\PermSampler}{}{\algostyle{PermSample}}
\NewDocumentCommand{\permwidth}{}{w}
\NewDocumentCommand{\relabelgroup}{}{\setstyle{R}}
\NewDocumentCommand{\Stab}{}{\operatorname{\algostyle{Stab}}}
\NewDocumentCommand{\stabiliser}{}{\Stab(1)}
\NewDocumentCommand{\targetdist}{m}{\mathcal{D}_{1\to #1}}
\NewDocumentCommand{\uniformdist}{}{\mathcal{U}}
\NewDocumentCommand{\yesdist}{}{\mathcal{D}_{\mathsf{yes}}}

\NewDocumentCommand{\FailEvent}{}{\algostyle{Fail}}

\NewDocumentCommand{\componentdist}{m}{\mathcal{H}_{#1}}
\NewDocumentCommand{\copyset}{m}{C_{#1}}
\NewDocumentCommand{\hostwidth}{}{N}
\NewDocumentCommand{\incmat}{}{\mbf{B}}
\NewDocumentCommand{\IPKEDec}{}{\algostyle{IPKE.Dec}}
\NewDocumentCommand{\IPKEEnc}{}{\algostyle{IPKE.Enc}}
\NewDocumentCommand{\IPKEKeyGen}{}{\algostyle{IPKE.KeyGen}}
\NewDocumentCommand{\IPKELossyKeyGen}{}{\algostyle{IPKE.LossyKeyGen}}
\NewDocumentCommand{\maxdeg}{}{\Delta}
\NewDocumentCommand{\pattern}{}{F}
\NewDocumentCommand{\patternsize}{}{h}

\NewDocumentCommand{\hardparam}{}{\kappa}
\NewDocumentCommand{\pfail}{}{p_{\mathsf{fail}}}
\NewDocumentCommand{\restr}{}{\theta}

\NewDocumentCommand{\obstacle}{m}{\hyperlink{obstacle:#1}{\textsc{Obstacle~#1}}}
\NewDocumentCommand{\obstacledef}{m}{\hypertarget{obstacle:#1}{\textsc{Obstacle~#1}}}

%% file: abstract.tex
\begin{abstract}
	Can public-key encryption be computed by constant-depth circuits, the class \ACzero{}, and still be secure against every constant-depth adversary, with no computational assumption at all? Degwekar, Vaikuntanathan, and Vasudevan (CRYPTO 2016) built pseudorandom generators, secret-key encryption and collision-resistant hash functions in this unconditional \ACzero{} setting, and they asked whether public-key encryption is possible there as well. We answer their question affirmatively, and our schemes are the first public-key primitives of any kind with this unconditional guarantee.

	Our schemes are perfectly correct and \INDCPA{}-secure against every nonuniform \ACzero{} adversary, while their key generation, encryption and decryption are all \ACzero{} circuits. In our main scheme, the public key is a tuple of permutations whose product fixes a point, and the secret key is the path of that point through the permutations. This scheme is also lossy and key-private, with pseudorandom ciphertexts, and from its keys we obtain oblivious transfer and secure two-party computation of $\NC^0$ functions, again in \ACzero{} and without assumptions.

	Behind these results lies a new average-case circuit lower bound for the problem of deciding whether a product of $k$ permutations of $w$ points fixes a given point. For every $k=w^{o(1)}$ that tends to infinity, circuits of polynomial size and constant depth tell a uniform tuple whose product fixes the point from a uniform tuple whose product moves it with advantage at most $w^{-\Omega(k)}$, and an attack that guesses the secret path shows that this bound is tight up to the constant in the exponent. Moreover, the same argument extends from paths to hosts made of randomly placed disjoint copies of any connected graph of bounded degree, where it hides the parity of random vertex labels on the copy through a given vertex, and this gives a second scheme based on incidence matrices.

	\begin{PaperAINotice}
		In light of Anthropic’s recent mass release of cryptography papers and the prospect of retaliation from OpenAI, I feel compelled to make this preliminary draft public. It is regrettable that the ongoing AI arms race forces researchers to prioritise establishing intellectual priority over refining their work, lest an AI company receive credit for an idea I have spent nearly a year developing as a graduate student. This draft does not yet incorporate all the feedback received from colleagues, but the central argument works out. A substantially revised version will follow within the next weeks.
	\end{PaperAINotice}
\end{abstract}

%% file: sections/introduction.tex
\section{Introduction}\label{sec:introduction}

Almost every security proof in cryptography rests on a computational assumption, and recent algorithmic progress raises the question of which guarantees remain if these assumptions fail. In October 2026, OpenAI and Claude (Anthropic) each announced a refutation of the Exponential Time Hypothesis, together with a proof formalised in Lean~\cite{O26a,CA26}. In the same year, researchers found provably subexponential algorithms for \LWEProb{} with polynomial moduli, small errors and slightly more samples than the dimension~\cite{HGH26,LV26a,GHH26}, while the parameters of current standards remain unaffected. Guan and Yogev~\cite{GY26a} call cryptography that plans for such failures ``doomsday'' cryptography. In the extreme case $\P=\NP$, a polynomial-time adversary breaks every public-key scheme, so a guarantee that holds even then needs a proof free of computational assumptions.

The one-time pad is secure against unbounded adversaries, but its key is as long as the message~\cite{Shannon49}. For public-key encryption, an unbounded adversary can find a secret key consistent with the public key and decrypt, so an unconditional proof must restrict the adversary to a class for which we can prove lower bounds. Following this route, earlier work bounds the number of queries to a random function~\cite{M78,STOC:ImpRud89,C:BarMah09}, the memory~\cite{JC:Maurer92b,C:CacMau97}, the running time~\cite{STOC:BRSV17,C:LaVLinWil19} or the depth~\cite{C:DegVaiVas16,AC:WanPan22}. We bound the depth, and we prove that public-key encryption and oblivious transfer, a protocol in which a receiver learns one of the sender's messages of its choice while the choice stays hidden from the sender, with constant-depth honest algorithms are secure against every constant-depth adversary, with no computational assumption.

\parhead{Merkle's Puzzles}In the key agreement of Merkle~\cite{M78}, one party sends $N$ puzzles, each hiding an identifier and a key, and the other party solves a random puzzle and returns its identifier. Here, the honest parties make $\bigO(N)$ queries to a random oracle, while an eavesdropper needs about $N^2$ queries. This quadratic gap is optimal, since every key-agreement protocol in the random-oracle model falls to an eavesdropper with polynomially many queries~\cite{STOC:ImpRud89}, and $\bigO(q^2)$ queries suffice when each honest party makes $q$ queries~\cite{C:BarMah09}. Later work studied the communication of such protocols~\cite{ITCS:HMORY19,TCC:HMYZ23}, replaced the oracle by exponentially hard one-way functions~\cite{TCC:BihGorIsh08} and built witness encryption from Merkle's puzzles~\cite{GY26a}. However, these guarantees give a polynomial gap and need a truly random function, and a scheme secure with a random oracle can be insecure with every concrete hash function~\cite{STOC:CanGolHal98}.

\parhead{Fine-Grained Cryptography}Fine-grained cryptography puts the honest parties and the adversary in related weak classes of computations, bounded either in running time or in depth. Ball, Rosen, Sabin, and Vasudevan~\cite{STOC:BRSV17,C:BRSV18} turned worst-case conjectures for Orthogonal Vectors, 3SUM and All-Pairs Shortest Paths into average-case hardness and proofs of work, and LaVigne, Lincoln, and Vassilevska Williams~\cite{C:LaVLinWil19} built fine-grained key exchange from an average-case assumption on Zero-$k$-Clique. In these results, the adversary runs in a fixed polynomial time larger than that of the honest parties, and security still rests on a conjecture. Degwekar, Vaikuntanathan, and Vasudevan~\cite{C:DegVaiVas16} bounded the depth and put the honest parties and the adversary in the same class, and we follow them, with no oracle and no computational assumption.

\parhead{Constant-Depth Adversaries}We restrict the adversary to \ACzero{}, the class of circuits of polynomial size and constant depth with \AND{}, \OR{}, and \NOT{} gates of unbounded fan-in. Such circuits read the whole public key and ciphertext, run our honest algorithms, add and compare binary numbers and compute every function of logarithmically many bits, and the adversary may use a different circuit for each security parameter. However, they cannot compute the majority or the parity of polynomially many bits~\cite{FOCS:FurSaxSip81,A83a}, and they agree with parity on a $1/2+o(1)$ fraction of inputs~\cite{STOC:Hastad86}. Our guarantee covers the adversaries in this class, and practical attackers may lie outside it.

Degwekar, Vaikuntanathan, and Vasudevan~\cite{C:DegVaiVas16} used these lower bounds to build pseudorandom generators of any polynomial stretch, weak pseudorandom functions, secret-key encryption and collision-resistant hash functions, all computable in \ACzero{} and secure against every \ACzero{} adversary without assumptions, and Wang and Pan~\cite{AC:WanPan22} added noninteractive zero knowledge. Degwekar, Vaikuntanathan, and Vasudevan also proposed a candidate public-key scheme in \ACzero{} and asked whether any such scheme can be proved secure, a question that Wang and Pan raised again.

\begin{question}[Public-Key Encryption in \texorpdfstring{\ACzero}{AC0}]\label{q:pke}
	Is there a public-key encryption scheme whose key generation, encryption, and decryption are \ACzero{} circuits and which is \INDCPA{}-secure against every \ACzero{} adversary, with no computational assumption?
\end{question}
If the answer is yes, other public-key primitives may follow as well.
\begin{question}[Public-Key Protocols in \texorpdfstring{\ACzero}{AC0}]\label{q:beyond}
	Which other public-key primitives exist unconditionally in the same setting, and in particular, is there two-message oblivious transfer computed by \ACzero{} circuits and secure against \ACzero{} adversaries?
\end{question}

\parhead{Why Public-Key Encryption Is Harder}Symmetric primitives exist unconditionally in this setting, while every earlier public-key scheme against a restricted adversary rests on a computational assumption. For example, under $\NC^1\ne\class{\oplus L/poly}$, Degwekar, Vaikuntanathan, and Vasudevan~\cite{C:DegVaiVas16} built public-key encryption in $\NC^1$ against $\NC^1$ (circuits of polynomial size and logarithmic depth with gates of fan-in two), Egashira, Wang, and Tanaka~\cite{AC:EgaWanTan19} built hash proof systems, chosen-ciphertext secure encryption and trapdoor one-way functions, and Campanelli and Gennaro~\cite{TCC:CamGen18} built fine-grained homomorphic encryption and verifiable computation. In addition, public-key encryption in \ACzero{} against polynomial-time adversaries follows from the exponential hardness of learning noisy parities~\cite{TCC:BogLee16}.

In symmetric constructions, the honest parties share randomness, and it suffices that a function of this randomness is unpredictable for constant-depth circuits. In a public-key scheme, the sender and the receiver share no secret, so key generation must sample, in constant depth, a public instance together with a trapdoor, while every constant-depth circuit given the instance fails to solve it. Such a trapdoor needs more than symmetric primitives used as black boxes, even against polynomial-time adversaries, since these primitives exist relative to a random oracle, while key agreement needs more structure~\cite{STOC:ImpRud89}. Parity is a natural candidate, since it is hard for constant-depth circuits and a constant-depth circuit can sample a uniform string together with its parity~\cite{FOCS:Viola10}, for example as $x_i=r_{i-1}\xor r_i$ for uniform bits $r_0,\ldots,r_n$, whose parity is $r_0\xor r_n$. However, if the sender masks the message with the parity of such a string, the receiver must recover this parity in constant depth, so the secret key has to make the parity of the sender's string easy to compute. Thus, \obstacledef{1} is the need for a hard problem whose instances key generation samples together with a witness in constant depth, where the receiver also uses the witness in constant depth.

Security also needs an average-case lower bound, since every adversary must have negligible advantage on the keys that key generation produces, whereas a worst-case bound says that every small circuit errs on some input. Against polynomial-time adversaries, a bound on a noticeable advantage suffices, since a reduction that runs a weak distinguisher many times and takes a majority vote amplifies its advantage, but \ACzero{} cannot compute the majority of polynomially many bits. This gives \obstacledef{2}, the need to prove an average-case bound with negligible advantage directly.

\subsection{Our Results}\label{sec:main-results}

We answer~\cref{q:pke} affirmatively with two public-key encryption schemes in \ACzero{} that are secure against all \ACzero{} adversaries without computational assumptions, and we give oblivious transfer as a first answer to~\cref{q:beyond}. Both schemes rest on new average-case lower bounds, one for iterated permutation multiplication and one for a labelled problem on graphs made of many disjoint copies of a fixed connected graph of bounded degree.

In iterated permutation multiplication, the input is a tuple $Q=(Q_1,\ldots,Q_{\pathlen})$ of $\pathlen$ permutations of $[\permwidth]=\{1,\ldots,\permwidth\}$, which form the symmetric group $\Sym_{\permwidth}$, and we ask whether the product $Q_{\pathlen}\cdots Q_1$ (which applies $Q_1$ first) sends the point $1$ to itself. We call $Q$ a yes-instance if it does and a no-instance otherwise, and we write $\fix(Q)$ for the answer bit. With polynomially many permutations, this problem is complete for deterministic logarithmic space by the work of Cook and McKenzie~\cite{CM87a}, and in the language of branching programs, $Q$ is a width-$\permwidth$ permutation branching program of length $\pathlen$ whose start state and accept state are both $1$.

\input{figures/layered-graph}

In~\cref{fig:layered-graph}, we picture the tuple as a layered graph with $\pathlen+1$ columns of $\permwidth$ points each and an edge from each point $u$ of column $i-1$ to the point $Q_i(u)$ of column $i$. In this graph, every point has at most one edge in and one edge out, so the graph splits into $\permwidth$ disjoint paths. In particular, the path of $1$ starts at point $1$ of column $0$, the source $s$, and passes through $1,Q_1(1),Q_2Q_1(1),\ldots,Q_{\pathlen}\cdots Q_1(1)$. Viewed this way, the product fixes $1$ if and only if this path ends at point $1$ of the last column, the target $t$, so the problem is $s$--$t$ connectivity in a layered graph.

A circuit seems to need to follow the path of $1$ through all $\pathlen$ layers, which takes depth that grows with $\pathlen$, while depth $\bigO(\log\pathlen)$ suffices to multiply the permutation matrices along a balanced tree. For key generation, we first choose a path from $s$ to $t$ and then sample permutations that contain it, which gives a yes-instance together with the trapdoor for \obstacle{1}.

The length $\pathlen$ must grow with the security parameter $\secparam$, since a constant-depth circuit can multiply a constant number of permutations. With this in mind, we fix a constant $B_0>0$ and take $\pathlen=\ceil{(\log\secparam)^{B_0}}$ and $\permwidth=(\pathlen+1)\secparam$, so the length is polylogarithmic and the width is polynomial. In fact, our lower bound allows every length that tends to infinity more slowly than every power of the width, and with a polylogarithmic length, a constant-depth circuit computes the parity of $\pathlen+1$ bits by~\cref{lem:block-parity}, which our receiver needs. Throughout, we write $\yesdist$ and $\nodist$ for the uniform distributions on yes-instances and on no-instances, defined formally in~\cref{sec:ipm}.

The public key of our encryption scheme is a yes-instance $Q$, and the secret key is the path of $1$. To encrypt a bit, the sender puts uniform labels on the vertices, with label $0$ at the source, and publishes the \XOR{} of the labels at the two ends of every edge together with the message masked by the label of $t$. For decryption, the receiver adds these differences along its path, obtains the label of $t$ and removes the mask. We prove security in the two-stage \INDCPA{} game of~\cref{sec:pke-definition}, where both stages are randomised \ACzero{} circuits and the challenge messages may depend on the public key.

\begin{theorem}[Unconditional Public-Key Encryption]\label{thm:encryption}
	There is a public-key encryption scheme for messages of any polynomial length whose key generation and encryption are randomised \ACzero{} circuits and whose decryption is a deterministic \ACzero{} circuit. The scheme is perfectly correct, it is \INDCPA{}-secure against randomised nonuniform \ACzero{} adversaries with no computational assumption, and the coordinatewise \XOR{} of two independently generated ciphertexts under the same public key is distributed as a fresh encryption of the \XOR{} of the two messages.
\end{theorem}

To the best of our knowledge, this is the first public-key primitive of any kind with \ACzero{} algorithms and unconditional security against all \ACzero{} adversaries. We call the honest public keys injective, since decryption recovers the message under them, and keys whose product moves $1$ lossy, since under a lossy key the path from $s$ misses $t$ and the ciphertext is uniform whatever the message. Moreover, a second \ACzero{} key generator samples lossy keys, and every \ACzero{} circuit tells them apart from injective keys with negligible advantage, so in~\cref{sec:lossy}, we show that the scheme is lossy in the sense of Bellare, Hofheinz, and Yilek~\cite{EC:BelHofYil09}, which means that some keys hide the message statistically and look like honest keys. The same switch of keys shows that ciphertexts are pseudorandom in the sense of von Ahn and Hopper~\cite{EC:vAhHop04}, so they look like uniform strings, even for messages chosen after seeing the key, and that the scheme is key-private in the sense of Bellare, Boldyreva, Desai, and Pointcheval~\cite{AC:BBDP01}, so a ciphertext hides the public key under which it was made. Furthermore, injective keys are themselves pseudorandom tuples of permutations, so anyone can sample a public key obliviously, without learning a secret key.

In $1$-out-of-$m$ oblivious transfer, the sender holds messages $M_1,\ldots,M_m$ and the receiver holds an index $b\in[m]$, and the receiver should learn $M_b$, while the other messages stay hidden from the receiver and $b$ stays hidden from the sender. In our protocol, the receiver redirects its path from $t$ to the vertex $(\pathlen,b)$ of the last column, and the sender masks each $M_j$ with the label of $(\pathlen,j)$. The receiver then uses its path to remove the mask of $M_b$, and the other masks stay uniform.

\begin{theorem}[Unconditional Oblivious Transfer, Informal]\label{thm:intro-ot}
	For every $2\le m\le\permwidth$, there is a perfectly correct two-message $1$-out-of-$m$ oblivious transfer protocol whose algorithms are \ACzero{} circuits. The receiver's choice is hidden from the sender against \ACzero{} distinguishers with no computational assumption, and sender privacy is perfect, even when an unbounded party chooses the receiver's first message.
\end{theorem}

Semi-honest oblivious transfer also follows from lossy encryption, with an injective key in position $b$ and lossy keys elsewhere, but in our protocol of~\cref{sec:oblivious-transfer}, the first message is a single key for every $m$, and sender privacy holds for every first message, whereas a receiver in the generic protocol that sends $m$ injective keys learns all $m$ messages. Building on this, with one oblivious transfer per \AND{} gate in the protocol of Goldreich, Micali, and Wigderson~\cite{STOC:GolMicWig87}, which evaluates a circuit on \XOR{}-shared bits and computes \XOR{} gates locally, two \ACzero{} parties compute every function in $\NC^0$, in which each output bit depends on constantly many input bits, securely against semi-honest \ACzero{} adversaries, who follow the protocol but try to learn more from what they see, as we show in~\cref{sec:2pc}. All these results rest on our main technical contribution, an average-case lower bound that limits the advantage of constant-depth circuits in predicting the bit $\fix(Q)$.

\begin{theorem}[Average-Case Hardness of Iterated Permutation Multiplication]\label{thm:permutation-indistinguishability}
	For all constants $a>0$ and $d\ge1$, there is a constant $c=c(a,d)>0$ with the following property. Let $\pathlen$ and $\permwidth$ be functions of $\secparam$ with $\pathlen\to\infty$ and $\pathlen=\permwidth^{o(1)}$. For all sufficiently large $\secparam$ and every randomised circuit $\Distinguisher$ with at most $\permwidth^a$ gates and depth at most $d$ that receives a tuple in $\Sym_{\permwidth}^{\pathlen}$, as lists or as permutation matrices, and outputs a bit,
	\[
		\abs{\Prob[\Distinguisher(Q)=1]-\Prob[\Distinguisher(Q')=1]}
		\le \permwidth^{-c\pathlen},
	\]
	where $Q\sim\yesdist$ and $Q'\sim\nodist$, and each probability is also over the random coins of $\Distinguisher$.
\end{theorem}

With our parameters, the bound is $2^{-\Omega((\log\secparam)^{B_0+1})}$ for every \ACzero{} family, which is negligible, and we prove it without amplification, overcoming \obstacle{2}. In addition, the bound is tight up to the constant $c$, since a circuit that guesses the secret path and checks the guess has advantage at least $\tfrac12\permwidth^{1-\pathlen}$, and by the block version of this attack in~\cref{sec:sharpness}, $c$ must depend on the size exponent $a$. In circuit complexity, our theorem is an average-case form of the worst-case lower bounds for small-distance connectivity~\cite{CC:BeaImpPit98,STOC:Rossman14}, which asks whether two given vertices are joined by a path of length at most $\pathlen$. \Cref{tab:summary} compares our results with earlier primitives that have \ACzero{} honest algorithms and unconditional security against \ACzero{}.

Our proof extends from paths to hosts built from any connected pattern of bounded degree, in which a copy of the pattern takes the place of the path. Now, let $\pattern$ be a connected graph with $\patternsize$ vertices, which we call colours, and maximum degree at most $\maxdeg$. A pattern host of width $\hostwidth$ has $\hostwidth$ points of each colour and consists of $\hostwidth$ disjoint copies of $\pattern$, which independent uniform permutations place on these points, and as in~\cref{sec:pattern-hosts}, we describe it by the matchings between adjacent colours. Next, we label every vertex with the sum of uniform bits on its edges, so every copy has labels of even parity, since each edge bit counts at both of its ends, and this gives the distribution $\componentdist{0}$. The distribution $\componentdist{1}$ also flips the label of a root vertex $s$, so the two distributions differ in a single bit, the parity of the labels on the copy $C$ of $s$, which the matchings hide among $\hostwidth$ copies.

\begin{theorem}[Hardness of Component Parity]\label{thm:component-parity}
	For all constants $a>0$, $d\ge1$ and $\maxdeg\ge1$, there is a constant $c=c(a,d,\maxdeg)>0$ with the following property. Let $\patternsize$ and $\hostwidth$ be functions of $\secparam$ with $\patternsize\to\infty$ and $\patternsize=\hostwidth^{o(1)}$. For all sufficiently large $\secparam$, every connected pattern $\pattern$ with $\patternsize$ vertices and maximum degree at most $\maxdeg$, and every randomised circuit with at most $\hostwidth^a$ gates and depth at most $d$ that receives the matchings and the labels of a pattern host, the acceptance probabilities under $\componentdist{1}$ and $\componentdist{0}$ differ by at most $\hostwidth^{-c\patternsize}$.
\end{theorem}

From~\cref{thm:component-parity}, we obtain a second encryption scheme, in which, compared with the path scheme, the fresh randomness sits on the edges of the host and the ciphertext on its vertices. Here, the public key is a sample from $\componentdist{1}$, the secret key lists the vertices of the copy $C$, and a bit $\msg$ is encrypted as $\incmat\vec{r}+\msg\vec{b}$, where $\incmat$ is the incidence matrix of the host, $\vec{r}$ is a vector of fresh uniform edge bits and $\vec{b}$ is the vector of labels. The receiver sums the ciphertext over $C$, which removes $\incmat\vec{r}$ and leaves $\msg$.

\begin{theorem}[Encryption from Incidence Matrices]\label{thm:incidence-encryption}
	Fix constants $B_0>0$ and $\maxdeg\ge2$ and a family of connected patterns with $\patternsize=\ceil{(\log\secparam)^{B_0}}$ vertices and maximum degree at most $\maxdeg$. There is a public-key encryption scheme for messages of any polynomial length, with width $\hostwidth=\secparam$, whose key generation and encryption are randomised \ACzero{} circuits and whose decryption is a deterministic \ACzero{} circuit. The scheme is perfectly correct, encryption is homomorphic for \XOR{}, and together with a lossy key generator that is also an \ACzero{} circuit, the scheme is lossy with perfect lossiness. For every randomised nonuniform \ACzero{} adversary, there is a constant $c>0$ such that for all sufficiently large $\secparam$, the \INDCPA{} advantage is at most $\patternsize2^{-\secparam}+\secparam^{-c\patternsize}$ and the gap between injective and lossy keys is at most $2\patternsize2^{-\secparam}+\secparam^{-c\patternsize}$.
\end{theorem}

We view the incidence scheme as a companion to the path scheme, since a single parity gate breaks it, as the parity of all ciphertext bits equals the message, and our claims for it stop at lossiness and \INDCPA{} security. Its interest lies in the choice of pattern, which can be a cycle or a bounded-degree expander, and by~\cref{lem:linear-decoder}, linear decryption must read every vertex of the hidden copy. For paths, the same lower bound also gives average-case hardness for planted $(\pathlen+1)$-XOR and $(\pathlen+1)$-SUM in~\cref{cor:planted}, where a circuit must tell a uniform list from a list in which a hidden subset of $\pathlen+1$ entries has zero \XOR{} or zero sum, and we obtain such lists once we add an edge from $t$ back to $s$ and shuffle the edge differences. In particular, a yes-instance gives a list of length $L$ that is uniform subject to zero \XOR{} on a hidden uniform subset of size $\pathlen+1=\Theta((\log L)^{B_0})$, a no-instance gives a uniform list, and differences modulo a power of two give planted zero sums. Thus, polynomial-size constant-depth circuits have advantage at most $L^{-\Omega(\pathlen)}$ in detecting the planted subset in either problem.

\begin{table}[!htb]
	\centering
	\begin{publicationtable}[\small]
		\begin{tabular}{lll}
			\toprule
			\TableHead{Work}     & \TableHead{Primitive}                & \TableHead{Type} \\
			\midrule
			\cite{C:DegVaiVas16} & \PRG{}, weak \PRF{}, \SKE{}, \CRHF{} & symmetric        \\
			\cite{AC:WanPan22}   & \NIZK{}                              & proof system     \\
			\midrule
			This work            & lossy, key-private \PKE{}            & public-key       \\
			This work            & lossy \PKE{} from incidence matrices & public-key       \\
			This work            & $1$-out-of-$m$ \OT{}                 & public-key       \\
			This work            & 2PC for $\NC^0$ functions            & public-key       \\
			\bottomrule
		\end{tabular}
	\end{publicationtable}
	\caption{Each primitive listed here has \ACzero{} honest algorithms and is secure against every \ACzero{} adversary without computational assumptions. \PRG{}, \PRF{}, \SKE{}, \CRHF{}, \PKE{}, and \OT{} abbreviate pseudorandom generator, pseudorandom function, secret-key encryption, collision-resistant hash function, public-key encryption, and oblivious transfer. We use 2PC to denote two-party computation with security against semi-honest adversaries.}
	\label{tab:summary}
\end{table}

\subsection{Our Techniques}\label{sec:technical-overview}

\parhead{From Hardness to Encryption}Every label in the layered graph is the \XOR{} of the label at the start of its path and the edge differences along that path, and the edge differences and the start labels other than that of $s$ are independent and uniform. Under a lossy key, $t$ lies on a different path from $s$, so its label is masked by a uniform start label that is independent of the edge differences, and the ciphertext is uniform whatever the message, which we draw in panel~(b) of~\cref{fig:key-graphs}.

\input{figures/key-graphs}

To turn an adversary into a distinguisher, we fix a challenge bit and build a circuit that receives a candidate key, runs the first stage of the adversary, encrypts the chosen message and runs the second stage, which is again an \ACzero{} circuit, and we fix its best coins to obtain a deterministic circuit with at least the same advantage. Now, injective keys are statistically close to $\yesdist$, since our \ACzero{} sampler of permutations is close to uniform, while under $\nodist$ the distinguishers for the two challenge bits accept with the same probability, so~\cref{thm:permutation-indistinguishability} bounds the \INDCPA{} advantage. The same switch from injective to lossy keys gives lossiness, pseudorandom ciphertexts, key privacy and oblivious key generation. For the incidence scheme, $\componentdist{0}$ plays the role of the no-instances, since its labels lie in the image of the incidence matrix and a ciphertext is then uniform on that image whatever the message.

In oblivious transfer, the receiver composes the last permutation of an injective key with the transposition of $1$ and $b$, which moves the end of its path to $t_b=(\pathlen,b)$, as in panel~(c) of~\cref{fig:key-graphs}. Hence, every other target lies off the path from the source, so its label is uniform and independent of the edge differences, and sender privacy is perfect for every first message. For receiver privacy, the transposition maps $\yesdist$ to the uniform distribution on tuples whose product sends $1$ to $b$, and by~\cref{thm:permutation-indistinguishability} together with the random self-reduction, deciding where the product sends $1$ is as hard as deciding $\fix$, as we show in~\cref{sec:oblivious-transfer}. In turn, we obtain two-party computation with a constant number of rounds by running this protocol once for every \AND{} gate of an $\NC^0$ circuit.

\parhead{Hardness on Average}A random restriction fixes a random part of the input and leaves the rest free, and the switching lemma of H{\aa}stad~\cite{STOC:Hastad86} shows that a disjunction of short conjunctions then becomes a shallow decision tree with high probability, so restrictions applied layer by layer collapse a small constant-depth circuit. We prove~\cref{thm:permutation-indistinguishability,thm:component-parity} with random restrictions that fix whole copies of the pattern. Specifically, a restriction keeps the same number of free points in every colour, partitions the other points into copies of the pattern and fixes these copies with their labels. Every edge then joins two free points or two fixed points, so the free points form a smaller host of the same kind, and the restriction amounts to fixing a uniform subset of the copies of a uniform host. By contrast, the restrictions of the switching lemma fix single input bits, and fixing single bits of a list breaks the structure of a uniform host.

On the free part of a host, we place the whole difference between the two distributions in the parity of a few bits. For the path, we choose two free points in every column and a selector bit for every layer, which says whether the edges between consecutive pairs run straight or cross. Thus, the path from $s$ reaches $t$ if and only if the selectors have even parity, and the random self-reduction of~\cref{sec:self-reduction}, which renames the points of every column and keeps $s$ and $t$, makes the resulting tuples uniform yes-instances or uniform no-instances. For labelled hosts, the bits are the labels of the hidden copy. In both cases, we treat every input bit as a query that asks for the neighbour of a vertex in an adjacent colour or for its label, and every such query reads at most one of these bits, so a decision tree that leaves one of them unread on every branch accepts with the same probability under both parities.

It remains to show that a small constant-depth circuit collapses to such a tree except with probability $\permwidth^{-\Omega(\pathlen)}$ for paths, or $\hostwidth^{-\Omega(\patternsize)}$ for labelled hosts, and here we follow the multi-switching lemma of H{\aa}stad~\cite{SICOMP:Hastad14b} (see also Impagliazzo, Matthews, and Paturi~\cite{SODA:ImpMatPat12}), which treats all gates at one depth together and fails with probability exponentially small in the height of their common tree. To this end, we keep one common decision tree for all gates at a given depth and, at each of its leaves, a local tree of constant height for each gate, so a gate at the next depth is a disjunction of short conjunctions of query answers. A restriction leaves such a family hard to shorten only if many of its conjunctions stay undetermined on disjoint sets of points, and we bound this probability by a counting argument in the style of Beame, Impagliazzo, and Pitassi~\cite{CC:BeaImpPit98}, adapted to whole copies and to groups of conjunctions, so that we count the choice of a gate once per group. As a result, for $\ell$ disjoint groups, the failure probability is $\permwidth^{-\Omega(\ell)}$ for paths and the common tree grows by $\bigO(\ell)$ queries, so a schedule with $\ell=\Theta(\pathlen)$ at every step keeps the common tree below half the path length and the total failure probability at $\permwidth^{-\Omega(\pathlen)}$.

\subsection{Beyond Our Results}\label{sec:beyond}

\parhead{Stronger Bounds}By the guessing attack of~\cref{sec:sharpness}, our bounds of $2^{-\Omega((\log\secparam)^{B_0+1})}$ are tight up to the constant in the exponent. In particular, a bound of $2^{-\secparam^{\Omega(1)}}$ would need secrets of polynomial size that the receiver still uses in constant depth, while decryption in both schemes computes a parity of polylogarithmically many bits. Larger adversaries raise a related question, since the attack of~\cref{sec:sharpness} along shortest paths from the root breaks the incidence scheme with expander patterns in quasipolynomial size. How far into the quasipolynomial range does either scheme stay secure?

\parhead{Stronger Adversaries}Our reductions compose the adversary with \ACzero{} circuits and fix random coins nonuniformly, so as we explain in~\cref{sec:parity-gates}, they apply to every nonuniform circuit class closed under composition with \ACzero{} circuits. Thus, an analogue of~\cref{thm:permutation-indistinguishability} for circuits with parity gates would answer the following question for the path scheme, while a single parity gate breaks the incidence scheme.
\begin{openproblem}[Security against Parity Gates]
	Is there a public-key encryption scheme with \ACzero{} algorithms that is \INDCPA{}-secure, with no computational assumption, against every adversary in $\class{AC^0[2]}$, the class of constant-depth circuits with parity gates?
\end{openproblem}

\parhead{Planted Subsets}How large must a constant-depth circuit be to detect a planted subset with constant advantage as the size of the subset grows, in analogy with the worst-case dependence on the subset size that Lin~\cite{L26} tracks? We can also ask how close the construction with the closing edge comes to the sparse-secret assumption behind the candidate of Degwekar, Vaikuntanathan, and Vasudevan~\cite{C:DegVaiVas16}. If we keep the closing edge separate, its edge difference is the \XOR{} of a small hidden subset of random columns for a yes-instance and an independent uniform column for a no-instance. Can we use this distribution to prove hardness at the parameters of their candidate?

\parhead{Further Primitives}Unconditional \ACzero{} constructions remain open for non-committing encryption, lossy trapdoor functions and other primitives whose known constructions involve steps that seem to need more than constant depth. For example, the approach of Damg{\aa}rd and Nielsen~\cite{C:DamNie00} to non-committing encryption needs an \ACzero{} algorithm that explains a public key as an output of our oblivious key generator of~\cref{sec:pseudorandom}, and the lossy trapdoor functions of Peikert and Waters~\cite{STOC:PeiWat08} need parities of polynomially many ciphertext bits. Moreover, our protocol of~\cref{sec:2pc} evaluates \AND{} gates of fan-in two, while secure computation of all \ACzero{} functions needs unbounded fan-in. The approach of Bellare, Hofheinz, and Yilek~\cite{EC:BelHofYil09} to selective-opening security needs the reduction to run in constant depth, and chosen-ciphertext security is also open, since the \XOR{} homomorphism makes our scheme malleable.

\subsection{Further Related Work}\label{sec:related-work}

Beame, Impagliazzo, and Pitassi~\cite{CC:BeaImpPit98} proved the first lower bounds for small-distance connectivity against constant-depth circuits, and we adapt their counting to whole copies. Later, Rossman~\cite{STOC:Rossman14} proved a formula lower bound for the same problem, which separates bounded-depth formulas from circuits, and Chen, Oliveira, Servedio, and Tan~\cite{STOC:COST16} proved near-optimal lower bounds for depth-$d$ circuits. These results concern the worst case, although Rossman also proves estimates that hold with high probability over a random graph.

Barrington~\cite{STOC:Barrington86} showed that iterated multiplication in the fixed group $\Sym_5$ is complete for $\NC^1$, and we take the opposite route. Instead, we multiply a slowly growing number $\pathlen$ of permutations of a growing set, whose product is computable in depth $\bigO(\log\pathlen)$, and by~\cref{thm:permutation-indistinguishability}, every constant-depth circuit has negligible advantage in predicting whether this product fixes a point.

In concurrent work, Lin~\cite{L26} proved worst-case \ACzero{} lower bounds for $k$-OV, $k$-XOR, and $k$-SUM by a reduction from coloured subgraph isomorphism, where each vertex of the host graph has a vertex of the pattern as its colour and the question is whether the host contains a copy of the pattern with each vertex on its own colour. For a path with fixed endpoints, the host is a layered graph like ours. Furthermore, Lin tracks how the worst-case size grows with $k$ and obtains size $(L/k)^{\Omega(k)}$ for $k$-XOR and $k$-SUM on lists of length $L$ at every fixed depth and sufficiently large fixed $k$, while we bound the advantage on a planted distribution by $L^{-\Omega(k)}$ for $k$ growing polylogarithmically in $L$. For general algorithms, Agrawal, Saha, Schwartzbach, Vanukuri, and Vasudevan~\cite{C:ASSVV24} study planted $k$-SUM and $k$-XOR, where a random solution is planted in a random list, in the sparse regime.

\subsection{How to Read the Paper}\label{sec:reading-guide}

In~\cref{sec:permutation-products}, we set the conventions for circuits and random coins, show how constant-depth circuits manipulate and sample permutations and compute short parities, and define iterated permutation multiplication, its random self-reduction and pattern hosts. Next, in~\cref{sec:constructions}, we build all our primitives from the two lower bounds, taken as given, so a reader interested in the cryptography can stop there. After that, we prove both lower bounds with whole-copy restrictions in~\cref{sec:lower-bounds}, and in~\cref{sec:consequences}, we derive planted $k$-XOR and $k$-SUM hardness, show that our exponents are tight and that the schemes need constant depth, and discuss parity gates.

%% file: figures/layered-graph.tex
% Two tuples Q = (Q_1, Q_2) of permutations of [3] drawn as layered graphs.
% (a) Q_1 = (1->2, 2->3, 3->1), Q_2 = (1->3, 2->1, 3->2), so Q_2 Q_1 (1) = 1.
% (b) Q_1 as in (a), Q_2 = (1->1, 2->3, 3->2), so Q_2 Q_1 (1) = 3.
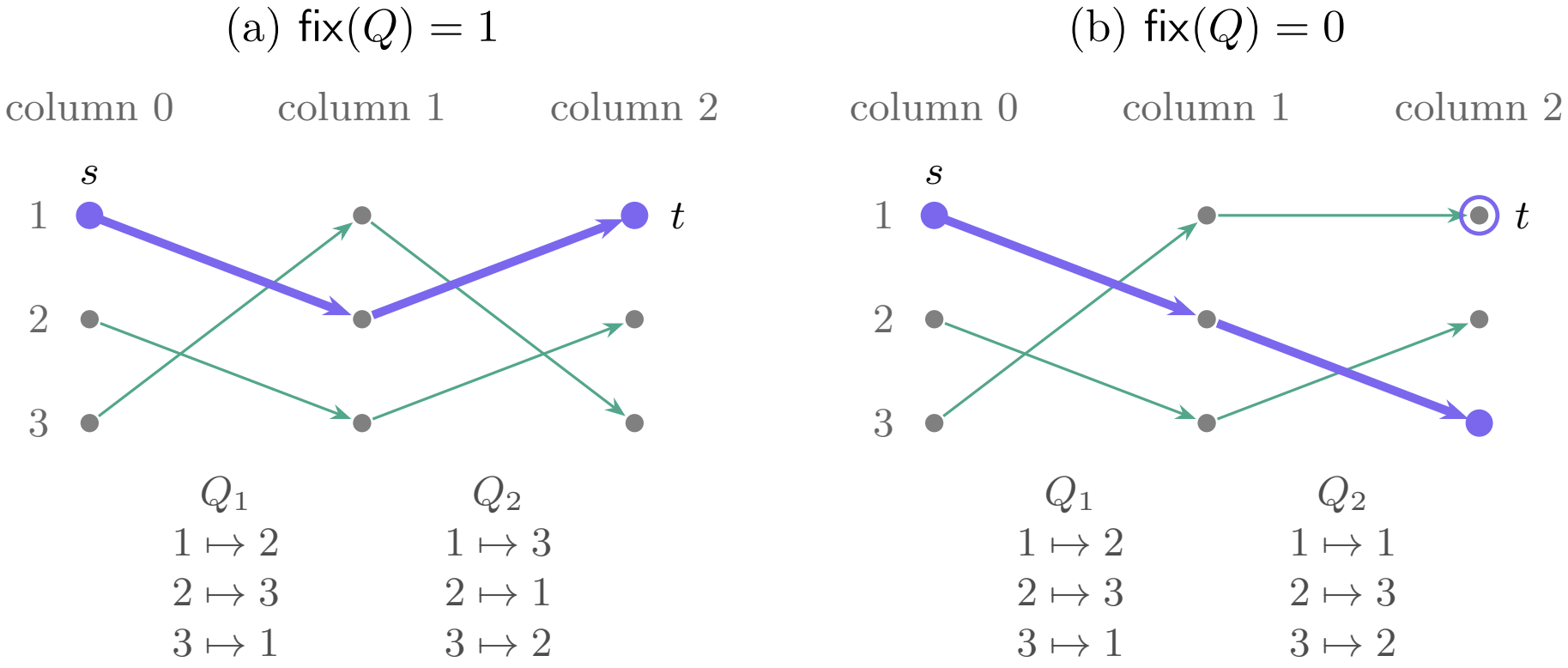
\begin{figure}[!htbp]
	\centering
	\begin{tikzpicture}[
			x=2.1cm,y=.8cm,
			vertex/.style={circle,fill=black!50,inner sep=0pt,minimum size=4pt},
			endpoint/.style={circle,fill=DiagramAccent,inner sep=0pt,minimum size=6pt},
			arrow/.style={DiagramBase!70!black,line width=.6pt,-{Stealth[length=4.5pt]},shorten >=2.5pt,shorten <=2.5pt},
			trail/.style={DiagramAccent,line width=1.9pt,-{Stealth[length=6pt]},shorten >=2.5pt,shorten <=2.5pt},
			lab/.style={font=\footnotesize},
			panel/.style={font=\small,anchor=south},
			perm/.style={font=\footnotesize,anchor=north,align=center,text=black!70},
		]
		\newcommand*{\LayeredGraph}[3]{%
			\foreach \i in {0,1,2} {
					\foreach \u in {1,2,3} {
							\coordinate (#1-\i-\u) at ({#2+\i},{1-\u});
						}
				}
			\edef\LayeredGraphEdges{#3}%
			\foreach \i/\u/\v in \LayeredGraphEdges {
				\pgfmathtruncatemacro{\j}{\i-1}
				\draw[arrow] (#1-\j-\u) -- (#1-\i-\v);
			}
			\foreach \u in {1,2,3} {
					\node[lab,left=5pt,text=black!60] at (#1-0-\u) {$\u$};
				}
			\foreach \i in {0,1,2} {
					\node[lab,text=black!60] at ({#2+\i},1.05) {column $\i$};
				}
		}
		\newcommand*{\Vertices}[1]{%
			\foreach \i in {0,1,2} {
					\foreach \u in {1,2,3} {
							\node[vertex] at (#1-\i-\u) {};
						}
				}
		}

		% (a) The product fixes 1.
		\LayeredGraph{a}{0}{1/1/2,1/2/3,1/3/1,2/1/3,2/2/1,2/3/2}
		\draw[trail] (a-0-1) -- (a-1-2);
		\draw[trail] (a-1-2) -- (a-2-1);
		\Vertices{a}
		\node[endpoint] at (a-0-1) {};
		\node[endpoint] at (a-2-1) {};
		\node[lab,above=3pt] at (a-0-1) {$s$};
		\node[lab,right=4pt] at (a-2-1) {$t$};
		\node[panel] at (1,1.4) {(a) $\fix(Q)=1$};
		\node[perm] at (.5,-2.35) {$Q_1$\\$1\mapsto2$\\$2\mapsto3$\\$3\mapsto1$};
		\node[perm] at (1.5,-2.35) {$Q_2$\\$1\mapsto3$\\$2\mapsto1$\\$3\mapsto2$};

		% (b) The product moves 1.
		\LayeredGraph{b}{3.1}{1/1/2,1/2/3,1/3/1,2/1/1,2/2/3,2/3/2}
		\draw[trail] (b-0-1) -- (b-1-2);
		\draw[trail] (b-1-2) -- (b-2-3);
		\Vertices{b}
		\node[endpoint] at (b-0-1) {};
		\node[endpoint] at (b-2-3) {};
		\node[circle,draw=DiagramAccent,line width=.9pt,inner sep=0pt,minimum size=8pt] at (b-2-1) {};
		\node[lab,above=3pt] at (b-0-1) {$s$};
		\node[lab,right=4pt] at (b-2-1) {$t$};
		\node[panel] at (4.1,1.4) {(b) $\fix(Q)=0$};
		\node[perm] at (3.6,-2.35) {$Q_1$\\$1\mapsto2$\\$2\mapsto3$\\$3\mapsto1$};
		\node[perm] at (4.6,-2.35) {$Q_2$\\$1\mapsto1$\\$2\mapsto3$\\$3\mapsto2$};
	\end{tikzpicture}
	\caption{Two tuples $Q=(Q_1,Q_2)$ of permutations of $[3]$ drawn as layered graphs, with $Q_1$ applied first. For each permutation $Q_i$, we draw one layer of arrows from column $i-1$ to column $i$, and the thick path from the source $s$ is the path of $1$. In~(a), we have $Q_2Q_1(1)=Q_2(2)=1$, so the path of $1$ ends at the target $t$ and $Q$ is a yes-instance. In~(b), we have $Q_2Q_1(1)=Q_2(2)=3$, so the path of $1$ misses $t$ and $Q$ is a no-instance.}
	\label{fig:layered-graph}
\end{figure}

%% file: figures/key-graphs.tex
% Layered graphs for encryption, lossy keys, and oblivious transfer.
% Concrete example with k = 3 layers of permutations of n = 4 points.
% Q_1 = (1->3, 2->1, 3->4, 4->2) and Q_2 = (1->4, 2->1, 3->2, 4->3) in every panel.
% (a) Q_3 = (1->3, 2->1, 3->4, 4->2), whose product fixes 1.
% (b) Q_3 = (1->2, 2->4, 3->1, 4->3), whose product moves 1.
% (c) Q_3 = tau_3 composed with the Q_3 of (a), so the path from s ends at (3,3).
\begin{figure}[!htbp]
	\centering
	\begin{tikzpicture}[
			x=1cm,y=.58cm,
			vertex/.style={circle,fill=black!50,inner sep=0pt,minimum size=3.4pt},
			endpoint/.style={circle,fill=DiagramAccent,inner sep=0pt,minimum size=5pt},
			fresh/.style={circle,draw=DiagramBase!50!black,line width=.9pt,inner sep=0pt,minimum size=8pt},
			edge/.style={DiagramBase!70!black,line width=.45pt},
			secret/.style={DiagramAccent,line width=1.9pt,line cap=round,line join=round},
			other/.style={DiagramBase!50!black,line width=1.3pt,dash pattern=on 3.2pt off 1.8pt,line cap=round},
			lab/.style={font=\footnotesize},
			panel/.style={font=\small,anchor=south},
			note/.style={font=\footnotesize,anchor=north,align=center},
		]
		\newcommand*{\KeyGraph}[3]{%
			\foreach \i in {0,...,3} {
					\foreach \u in {1,...,4} {
							\coordinate (#1-\i-\u) at ({#2+\i},{1-\u});
						}
				}
			\edef\KeyGraphEdges{#3}%
			\foreach \i/\u/\v in \KeyGraphEdges {
				\pgfmathtruncatemacro{\j}{\i-1}
				\draw[edge] (#1-\j-\u) -- (#1-\i-\v);
			}
			\foreach \i in {1,2,3} {
					\node[lab,text=black!60] at ({#2+\i-.5},.75) {$Q_{\i}$};
				}
		}
		\newcommand*{\Vertices}[1]{%
			\foreach \i in {0,...,3} {
					\foreach \u in {1,...,4} {
							\node[vertex] at (#1-\i-\u) {};
						}
				}
		}
		\newcommand*{\FirstLayers}{1/1/3,1/2/1,1/3/4,1/4/2,2/1/4,2/2/1,2/3/2,2/4/3}

		% (a) Injective key.
		\KeyGraph{a}{0}{\FirstLayers,3/1/3,3/2/1,3/3/4,3/4/2}
		\draw[secret] (a-0-1) -- (a-1-3) -- (a-2-2) -- (a-3-1);
		\Vertices{a}
		\node[endpoint] at (a-0-1) {};
		\node[endpoint] at (a-3-1) {};
		\node[lab,left=3pt] at (a-0-1) {$s$};
		\node[lab,right=3pt] at (a-3-1) {$t$};
		\node[panel] at (1.5,1.15) {(a) Injective key};
		\node[note] at (1.5,-3.45) {the differences along the path\\add up to $r_t$, the mask of $\msg$};

		% (b) Lossy key.
		\KeyGraph{b}{4.9}{\FirstLayers,3/1/2,3/2/4,3/3/1,3/4/3}
		\draw[secret] (b-0-1) -- (b-1-3) -- (b-2-2) -- (b-3-4);
		\draw[other] (b-0-3) -- (b-1-4) -- (b-2-3) -- (b-3-1);
		\Vertices{b}
		\node[endpoint] at (b-0-1) {};
		\node[fresh] at (b-0-3) {};
		\node[lab,left=3pt] at (b-0-1) {$s$};
		\node[lab,left=4pt] at (b-0-3) {fresh};
		\node[lab,right=3pt] at (b-3-1) {$t$};
		\node[panel] at (6.4,1.15) {(b) Lossy key};
		\node[note] at (6.4,-3.45) {the path through $t$ starts at a\\fresh label, so $\msg$ stays hidden};

		% (c) Oblivious transfer with choice b = 3.
		\KeyGraph{c}{9.8}{\FirstLayers,3/1/1,3/2/3,3/3/4,3/4/2}
		\draw[other] (c-0-4) -- (c-1-2) -- (c-2-1) -- (c-3-1);
		\draw[other] (c-0-2) -- (c-1-1) -- (c-2-4) -- (c-3-2);
		\draw[secret] (c-0-1) -- (c-1-3) -- (c-2-2) -- (c-3-3);
		\Vertices{c}
		\node[endpoint] at (c-0-1) {};
		\node[endpoint] at (c-3-3) {};
		\node[fresh] at (c-0-2) {};
		\node[fresh] at (c-0-4) {};
		\node[lab,left=3pt] at (c-0-1) {$s$};
		\foreach \j in {1,2,3} {
				\node[lab,right=3pt] at (c-3-\j) {$t_{\j}$};
			}
		\node[panel] at (11.3,1.15) {(c) Oblivious transfer, $b=3$};
		\node[note] at (11.3,-3.45) {the differences determine\\only the mask of $M_3$};
	\end{tikzpicture}
	\caption{Layered graphs of public keys with $\pathlen=3$ layers of permutations of $\permwidth=4$ points, read from left to right. Each edge carries the edge difference of the labels at its ends, and the source $s$ carries the label $0$. In~(a), the secret path joins $s$ to the target $t$, so the receiver adds up the edge differences along it to obtain the mask $r_t$. In~(b), the path through $t$, drawn dashed, starts at a vertex whose label is uniform and independent of all edge differences, so the ciphertext is uniform. In~(c), the receiver's path reaches the target vertex $t_3$, and the paths through $t_1$ and $t_2$ start at such vertices, so the sender's messages $M_1$ and $M_2$ stay perfectly hidden.}
	\label{fig:key-graphs}
\end{figure}
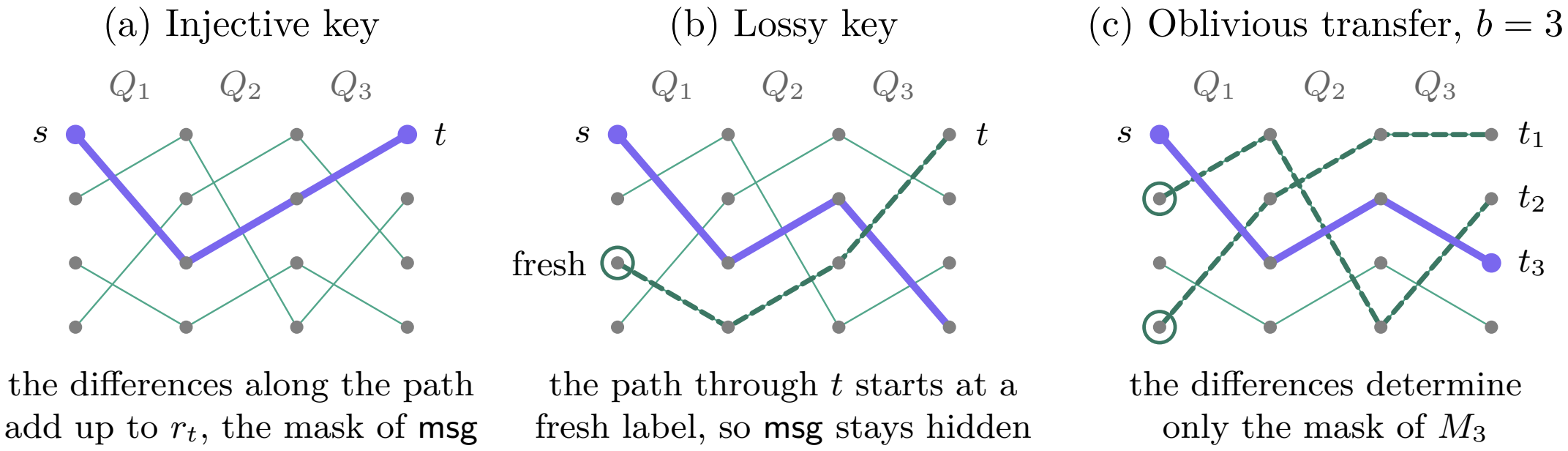

%% file: sections/permutation-products.tex
\section{Preliminaries}\label{sec:permutation-products}

We fix circuit and distance conventions, give a constant-depth parity circuit and fix adversaries' random coins by averaging in~\cref{sec:circuits}. Next, we give two permutation encodings in~\cref{sec:permutation-circuits} and define iterated permutation multiplication and its layered graph in~\cref{sec:ipm}. Finally, we prove random self-reducibility in~\cref{sec:self-reduction} and define pattern hosts, their queries and label distributions in~\cref{sec:pattern-hosts}.

\subsection{Circuits and Distances}\label{sec:circuits}

For integers $a\le b$, we write $[a..b]\cqq\{a,\ldots,b\}$ for the interval from $a$ through $b$ and abbreviate $[n]\cqq[1..n]$. Next, we define \ACzero{} as the class of nonuniform families $C=(C_{\secparam})_{\secparam\ge1}$ of Boolean circuits with \NOT{} gates and unbounded fan-in \AND{} and \OR{} gates. Specifically, for some constants $a$ and $d$, every $C_{\secparam}$ has at most $a\secparam^a$ gates and depth at most $d$.

A randomised circuit receives independent uniform bits alongside its input, and we call these bits its random coins. The honest algorithms have fixed constants $a$ and $d$, while security must hold for arbitrary constants. Recall that a function $\nu\colon\NN\to\RR_{\ge0}$ is negligible if for every positive polynomial $p$ there exists $\secparam_0$ with $\nu(\secparam)<1/p(\secparam)$ for all $\secparam\ge\secparam_0$, and we write $\negl(\secparam)$ for an unspecified negligible function.

For random variables $X$ and $Y$ on a finite set, the statistical distance is the largest difference $\abs{\Prob[X\in S]-\Prob[Y\in S]}$ over subsets $S$. By the data-processing inequality, if a randomised map $T$ uses randomness independent of its input, then $\abs{\Prob[T(X)=1]-\Prob[T(Y)=1]}$ is at most the statistical distance between $X$ and $Y$. Statistical distance is also subadditive, since when $X=(X_1,\ldots,X_q)$ and $Y=(Y_1,\ldots,Y_q)$ each have independent coordinates, we change one coordinate at a time to bound the distance between $X$ and $Y$ by the sum of the distances between $X_j$ and $Y_j$.

We apply circuit lower bounds to deterministic circuits, so we choose a distinguisher's coins to attain at least its average advantage.

\begin{lemma}[Averaging over the Random Coins]\label{lem:fix-coins}
	Let $T$ be a randomised circuit and let $X$ and $Y$ be random inputs independent of its coins $\rho$. Then some fixed value $\rho^*$ of the coins satisfies
	\[
		\abs{\Prob[T(X;\rho^*)=1]-\Prob[T(Y;\rho^*)=1]}
		\ge\abs{\Prob[T(X;\rho)=1]-\Prob[T(Y;\rho)=1]}.
	\]
	The circuit $T(\cdot\,;\rho^*)$ has no more gates and no greater depth than $T$.
\end{lemma}

\begin{proof}
	Since the coins are independent of the input, the difference on the right is the average over $\rho$ of the differences $\Prob[T(X;\rho)=1]-\Prob[T(Y;\rho)=1]$ for fixed $\rho$. The absolute value of that average is at most the largest absolute value of its terms. In addition, we hardwire $\rho^*$ by replacing input wires with constants, so the gate count and depth stay the same.
\end{proof}

In a nonuniform \ACzero{} family, we fix the coins separately for each $\secparam$ to obtain a deterministic \ACzero{} family with the same constants. For decryption in constant depth, we compute parity on polylogarithmically many bits by applying \XOR{} to short blocks in parallel.

\begin{lemma}[Parity of Polylogarithmically Many Bits]\label{lem:block-parity}
	For every constant $B>0$, all sufficiently large $\secparam$, and every $m\le 2\left(\log\secparam\right)^B$, we can compute the parity of $m$ bits by a circuit of depth at most $2\ceil{B}+5$ with at most $4\left(\ceil{B}+2\right)m\secparam\left(\log\secparam+1\right)$ gates. We can include the finitely many smaller $\secparam$ in the \ACzero{} family by enlarging the size constant $a$.
\end{lemma}
\begin{proof}
	We output zero if $m=0$ and otherwise split the input into blocks of at most $\ell=\floor{\log\secparam}\ge 1$ bits. Next, for a block of $r\le\ell$ bits, we compute parity with an \OR{} over odd assignments and its complement with an \OR{} over even assignments, testing each assignment with an \AND{} of $r$ literals. Given both input polarities, each output takes depth two and at most $2^\ell\left(\ell+1\right)\le\secparam\left(\log\secparam+1\right)$ gates. To get both polarities, we negate the inputs in one layer of \NOT{} gates and reuse the complements from each round in the next.

	Starting with $m_0=m$, we replace $m_i$ bits in round $i+1$ by $m_{i+1}=\ceil{m_i/\ell}$ block parities together with their complements. Now, when $m_i>\ell$, we have $m_{i+1}\le m_i/\ell+1<2m_i/\ell$, and for $\secparam\ge 4$ we have $\ell\ge\left(\log\secparam\right)/2$. Thus, as long as every earlier count exceeds $\ell$, we have
	\[
		m_i\le\left(\frac{4}{\log\secparam}\right)^i m
		\le 2\cdot 4^i\left(\log\secparam\right)^{B-i}.
	\]
	In particular, at $i=\ceil{B}+1$, the bound is at most $2\cdot 4^{\ceil{B}+1}/\log\secparam$, which is at most one once $\log\secparam\ge 2\cdot 4^{\ceil{B}+1}$. Thus, after at most $\ceil{B}+1$ rounds, at most $\ell$ bits remain and one more round gives the original parity.

	We use at most $\ceil{B}+2$ rounds of depth two after negating the inputs, so the total depth is at most $2\ceil{B}+5$. As for the size, each round uses at most $m$ blocks, each taking at most $2\secparam\left(\log\secparam+1\right)$ gates for both outputs, and the $m$ input negations bring the total to at most $4\left(\ceil{B}+2\right)m\secparam\left(\log\secparam+1\right)$ gates. Finally, for the finitely many smaller $\secparam$, we use a truth table of depth at most three and increase $a$ to bound the size.
\end{proof}

For decryption and oblivious transfer, we apply~\cref{lem:block-parity} with $B=B_0$, using the path-length exponent $B_0$ of~\cref{sec:ipm}. By contrast, the truth table for parity on $\pathlen+1$ path bits has $2^{\pathlen}$ terms, which is superpolynomial when $\pathlen$ grows faster than $\log\secparam$.

\subsection{Permutations in Constant Depth}\label{sec:permutation-circuits}

We use two encodings of a permutation $\pi\in\Sym_{\permwidth}$, a matrix for analysis and a list for keys. In the permutation matrix $M_\pi\in\bits^{\permwidth\times\permwidth}$, the entry $(M_\pi)_{v,u}$ equals $1$ if and only if $\pi(u)=v$. Equivalently, in terms of the standard basis vectors $\vec{e}_1,\ldots,\vec{e}_{\permwidth}$ of $\bits^{\permwidth}$, the matrix lists the images of the points as its columns,
\[
	M_\pi=\begin{bmatrix}\vec{e}_{\pi(1)}&\vec{e}_{\pi(2)}&\cdots&\vec{e}_{\pi(\permwidth)}\end{bmatrix},
\]
so $M_\pi\vec{e}_u=\vec{e}_{\pi(u)}$ for every $u$. Thus, composition gives $M_{\pi\pi'}=M_\pi M_{\pi'}$, and $\pi(1)=1$ if and only if the top-left entry of $M_\pi$ equals $1$.

The list encoding $(\pi(1),\ldots,\pi(\permwidth))$ uses $\ceil{\log\permwidth}$ bits per entry, and we convert, look up, invert, compose and check encodings in constant depth and size polynomial in $\permwidth$.
\begin{itemize}
	\item \textsc{Conversion.} We compute $(M_\pi)_{v,u}$ by testing whether $\pi(u)$ equals $v$. In the reverse conversion, bit $j$ of $\pi(u)$ is the \OR{} of entries $(M_\pi)_{v,u}$ for $v$ with bit $j$ equal to $1$.
	\item \textsc{Lookup.} Given $u\in[\permwidth]$ in binary and $y\in\bits^{\permwidth}$, the bit $y_u$ equals $\bigvee_{v}\seq{\indicator{u=v}\wedge y_v}$. We can combine this lookup with conversion to compute $y_{\pi(u)}$ from the list of $\pi$.
	\item \textsc{Inversion and Composition.} The matrix of $\pi^{-1}$ is the transpose of $M_\pi$, and the formula $(M_{\pi\pi'})_{v,u}=\bigvee_{x}(M_\pi)_{v,x}\wedge(M_{\pi'})_{x,u}$ has depth two and size $\bigO(\permwidth^3)$.
	\item \textsc{Validity.} A list of $\permwidth$ strings of $\ceil{\log\permwidth}$ bits encodes a permutation if and only if every entry encodes an element of $[\permwidth]$ and no two entries are equal. We can check this with a conjunction of polynomially many comparisons and equality checks.
\end{itemize}
Hence, by composing pairs in constant depth in either encoding, we multiply $\pathlen$ permutations in depth $\bigO(\log\pathlen)$.

Key generation also requires a constant-depth circuit for sampling nearly uniform permutations, and Viola~\cite{FOCS:Viola10} gave such a circuit, building on earlier parallel algorithms for generating random permutations, among them that of Matias and Vishkin~\cite{STOC:MatVis91}.

\begin{fact}[Sampling Permutations~\cite{FOCS:Viola10}]\label{fact:permutation-sampler}
	For every $m$, there is an explicit randomised circuit of size polynomial in $m$ and constant depth with outputs in $[m]^m$. The output distribution of this circuit has statistical distance at most $2^{-m}$ from the uniform distribution on permutations of $[m]$, written as lists of images.
\end{fact}

We use the constant-depth validity check to replace invalid sampler outputs by the identity and keep valid outputs. By the data-processing inequality, the corrected permutation of $[m]$ is within statistical distance $2^{-m}$ of uniform. More generally, for a set $S\subseteq[\permwidth]$ of size $m$, we write $\pi\sample\PermSampler(S)$ for the permutation of $[\permwidth]$ obtained by applying the corrected output on $S$ via the increasing bijection between $[m]$ and $S$ and fixing points outside $S$.

\subsection{Iterated Permutation Multiplication}\label{sec:ipm}

An instance of iterated permutation multiplication has length $\pathlen$ and width $\permwidth$, both determined by the security parameter $\secparam$. Specifically, we fix $B_0>0$ and take $\pathlen=\ceil{\left(\log\secparam\right)^{B_0}}$ and $\permwidth=\left(\pathlen+1\right)\secparam$, with logarithms to base two. The length must grow since polynomial-size constant-depth circuits multiply any constant number of permutations. The lower bound also covers growing lengths $\permwidth^{o(1)}$, while block parity at our polylogarithmic length keeps the honest algorithms in \ACzero{} by~\cref{lem:block-parity}. In addition, we require $\permwidth\ge\secparam$, and our choice gives $\log\permwidth=\Theta\left(\log\secparam\right)$, so the public inputs have polynomial length.

In an instance $Q=(Q_1,\ldots,Q_{\pathlen})\in\Sym_{\permwidth}^{\pathlen}$, we apply the permutations in order, starting with $Q_1$, and write
\[
	\fix(Q)\cqq\indicator{Q_{\pathlen}\cdots Q_1(1)=1}
\]
for the bit that indicates whether the product fixes the point $1$. We call $Q$ a yes-instance if $\fix(Q)=1$ and a no-instance otherwise, with uniform distributions $\yesdist$ and $\nodist$ on the two classes. As a branching program, $Q$ has width $\permwidth$, length $\pathlen$, start state $1$, accept state $1$ and output $\fix(Q)$.

We represent $Q$ by a layered graph $\layeredgraph{Q}$ with vertex set $V=[0..\pathlen]\times[\permwidth]$, where $(i,u)$ denotes point $u$ in column $i$. In this graph, for each layer $i\in[\pathlen]$ and point $u\in[\permwidth]$, we add the directed edge $(i-1,u)\to(i,Q_i(u))$ given by the action of the permutation at that layer. Thus, with source $s=(0,1)$ and target $t=(\pathlen,1)$, we decide $\fix(Q)$ by testing $s$--$t$ connectivity.

\begin{lemma}[Paths of the Layered Graph]\label{lem:key-graph}
	For every $Q\in\Sym_{\permwidth}^{\pathlen}$, the graph $\layeredgraph{Q}$ is the disjoint union of the $\permwidth$ directed paths
	\[
		(0,u)\to(1,Q_1(u))\to(2,Q_2Q_1(u))\to\cdots\to(\pathlen,Q_{\pathlen}\cdots Q_1(u))
		\quad(u\in[\permwidth]),
	\]
	and $s$ and $t$ lie on a common path if and only if $\fix(Q)=1$.
\end{lemma}

\begin{proof}
	Each vertex in column $i<\pathlen$ has one outgoing edge, and bijectivity of $Q_i$ gives each vertex in column $i>0$ one incoming edge. As a result, we trace each path from $(0,u)$, and $(i,v)$ lies on the path from $(0,u)$ for the unique $u=(Q_i\cdots Q_1)^{-1}(v)$. In particular, the path of $s$ runs from $(0,1)$ to $(\pathlen,Q_{\pathlen}\cdots Q_1(1))$, which equals $t$ if and only if $\fix(Q)=1$.
\end{proof}

We call the path from $s$ the path of $1$, with vertices $Q_i\cdots Q_1(1)$ for $i\in[0..\pathlen]$. Hence, given the path of $1$, we decide $\fix(Q)$ by testing the endpoint. Key generation samples a yes-instance together with this path and keeps the path as the secret key.

\subsection{Random Self-Reducibility}\label{sec:self-reduction}

We preserve paths by renaming points separately in each column, a change we use for both key generation and security. To this end, we write $\stabiliser\cqq\{\pi\in\Sym_{\permwidth}\mid\pi(1)=1\}$ for the stabiliser of $1$ and
\[
	\relabelgroup\cqq\stabiliser\times\Sym_{\permwidth}^{\pathlen-1}\times\stabiliser,
\]
with elements $\sigma=(\sigma_0,\ldots,\sigma_{\pathlen})$ satisfying $\sigma_0,\sigma_{\pathlen}\in\stabiliser$ (when $\pathlen=1$, the group is $\stabiliser\times\stabiliser$). In other words, we use one renaming per column and act on $\Sym_{\permwidth}^{\pathlen}$ by
\[
	(\sigma\cdot Q)_i\cqq\sigma_i Q_i \sigma_{i-1}^{-1}
	\quad(i\in[\pathlen]).
\]
Intuitively, we rename the inputs of $Q_i$ by $\sigma_{i-1}$ and its outputs by $\sigma_i$, so outputs of $Q_i$ and inputs of $Q_{i+1}$ receive the same names. Also, since $\sigma_0$ and $\sigma_{\pathlen}$ fix $1$, the source and target keep their names.

The yes-instances and no-instances form separate orbits, so we can sample a uniform instance with the same answer by applying a uniform group element.

\begin{lemma}[Random Self-Reduction]\label{lem:relabel}
	If $\sigma$ is uniform on $\relabelgroup$, then for every $Q\in\Sym_{\permwidth}^{\pathlen}$ the tuple $\sigma\cdot Q$ has distribution $\yesdist$ if $\fix(Q)=1$ and $\nodist$ if $\fix(Q)=0$. For each fixed $\sigma$, a circuit of depth zero, which permutes the input wires, computes the map $Q\mapsto\sigma\cdot Q$ on matrix encodings.
\end{lemma}

\begin{proof}
	To show that the renamings preserve $\fix$, we check that they form a group action and compute their effect on the product. Indeed, for $\sigma,\tau\in\relabelgroup$, we have $(\sigma\cdot(\tau\cdot Q))_i=\sigma_i\tau_iQ_i\tau_{i-1}^{-1}\sigma_{i-1}^{-1}=((\sigma\tau)\cdot Q)_i$, where $\sigma\tau$ is the coordinatewise product. Moreover, the identity of $\relabelgroup$ acts trivially, so we have a group action. Next, the intermediate renamings cancel in the product, giving
	\[
		(\sigma\cdot Q)_{\pathlen}\cdots(\sigma\cdot Q)_1
		=\sigma_{\pathlen}\seq{Q_{\pathlen}\cdots Q_1}\sigma_0^{-1}.
	\]
	In particular, for $P=Q_{\pathlen}\cdots Q_1$, the new product sends $1$ to $\sigma_{\pathlen}(P(1))$ since $\sigma_0^{-1}(1)=1$. By injectivity and the fact that $\sigma_{\pathlen}$ fixes $1$, we have $\sigma_{\pathlen}(P(1))=1$ if and only if $P(1)=1$, so $\fix(\sigma\cdot Q)=\fix(Q)$.

	To prove transitivity on each class, we take two tuples $Q$ and $Q'$ with $\fix(Q)=\fix(Q')$ and with products $P$ and $P'$. First, we choose $\sigma_{\pathlen}\in\stabiliser$ with $\sigma_{\pathlen}(P(1))=P'(1)$, which is possible because both points equal $1$ if $\fix(Q)=1$. On the other hand, if $\fix(Q)=0$, both points lie in $[2..\permwidth]$, where we can still make this choice since $\stabiliser$ acts as the full symmetric group.

	With $\sigma_{\pathlen}$ chosen at the last column, we set $\sigma_0=(P')^{-1}\sigma_{\pathlen}P$ at the first column so that its renaming fixes $1$, since $\sigma_0(1)=(P')^{-1}(P'(1))=1$. In between, we define $\sigma_i=Q'_i\sigma_{i-1}Q_i^{-1}$ recursively for $i\in[\pathlen-1]$, so that the renamed permutation is $\sigma_iQ_i\sigma_{i-1}^{-1}=Q'_i$ for every $i<\pathlen$. It remains to check the last layer, for which we chose $\sigma_{\pathlen}$ in advance. By induction on the recursion, the renaming at the penultimate column is $\sigma_{\pathlen-1}=(Q'_{\pathlen-1}\cdots Q'_1)\sigma_0(Q_{\pathlen-1}\cdots Q_1)^{-1}$. Now, when we substitute $\sigma_0$, the renamed permutation in the last layer is
	\[
		\sigma_{\pathlen}Q_{\pathlen}\sigma_{\pathlen-1}^{-1}
		=\sigma_{\pathlen}Q_{\pathlen}(Q_{\pathlen-1}\cdots Q_1)P^{-1}\sigma_{\pathlen}^{-1}P'(Q'_{\pathlen-1}\cdots Q'_1)^{-1}
		=Q'_{\pathlen},
	\]
	since $Q_{\pathlen}(Q_{\pathlen-1}\cdots Q_1)=P$ and $P'(Q'_{\pathlen-1}\cdots Q'_1)^{-1}=Q'_{\pathlen}$. Thus, $\sigma\cdot Q=Q'$ and the orbit of $Q$ is $\{Q'\mid\fix(Q')=\fix(Q)\}$, the support of $\yesdist$ or $\nodist$ according to the original answer.

	To count the preimages of each orbit point, we write $\Stab(Q)$ for the subgroup of elements of $\relabelgroup$ that fix $Q$. By transitivity, for each $Q'$ in the orbit, we choose $\tau$ with $\tau\cdot Q=Q'$, so the elements that send $Q$ to $Q'$ form the coset $\tau\,\Stab(Q)$. Since these cosets have the same size, every orbit point has the same number of preimages under $\sigma\mapsto\sigma\cdot Q$. Hence, a uniform $\sigma$ gives a uniform point of the orbit, with distribution $\yesdist$ or $\nodist$ according to $\fix(Q)$.

	For the circuit with fixed $\sigma$, we obtain the matrix of $\sigma_iQ_i\sigma_{i-1}^{-1}$ from the matrix of $Q_i$ by permuting rows according to $\sigma_i$ and columns according to $\sigma_{i-1}$.
\end{proof}

\subsection{Pattern Hosts and Queries}\label{sec:pattern-hosts}

Intuitively, the layered graph comes from disjoint copies of a path, and we can replace the path by any connected pattern. Moreover, the copies of each pattern edge together form a matching, since no two copies share a vertex.

\begin{definition}[Pattern Host]\label{def:pattern-host}
	Let $\pattern$ be a connected simple graph with $\patternsize$ vertices, which we call colours, and maximum degree at most $\maxdeg$, and let $\hostwidth$ be a positive integer called the width. The host $G$ has vertex set $V\left(\pattern\right)\times[\hostwidth]$, with vertices $\left(v,x\right)$ of colour $v$ for $x\in[\hostwidth]$. We sample independent uniform permutations $\sigma_v\in\Sym_{\hostwidth}$ for $v\in V\left(\pattern\right)$ and place copy $p\in[\hostwidth]$ on the vertex set
	\[
		\copyset{p}=\left\{\left(v,\sigma_v\left(p\right)\right)\mid v\in V\left(\pattern\right)\right\}.
	\]
	For each edge $vw$ of $\pattern$, we join $\left(v,\sigma_v\left(p\right)\right)$ and $\left(w,\sigma_w\left(p\right)\right)$ in every copy $p$. The $\hostwidth$ copies are disjoint because each $\sigma_v$ is a permutation, and they are the connected components of $G$ because $\pattern$ is connected.
\end{definition}

To publish $G$, we fix a direction for every edge of $\pattern$ and write $vw$ for the edge directed from $v$ to $w$. Next, for each $vw$, we publish the list of $\pi_{vw}=\sigma_w\sigma_v^{-1}$, whose entry at $x$ gives the neighbour of $\left(v,x\right)$ in colour $w$, and keep copy indices $p$ private. In addition, around a cycle of $\pattern$, the matchings compose to the identity when we invert edges traversed against their direction. By contrast, independent uniform matchings need not obey this condition or give disjoint copies of $\pattern$.

For the path with colours $0,\ldots,\pathlen$, we direct edges from $i-1$ to $i$ and use $\hostwidth=\permwidth$ to obtain $Q_i=\sigma_i\sigma_{i-1}^{-1}$. Forgetting the directions, we get the layered graph of~\cref{lem:key-graph} with $\permwidth$ paths. Furthermore, the map from $\left(\sigma_0,\ldots,\sigma_{\pathlen}\right)$ to $\left(\sigma_0,Q_1,\ldots,Q_{\pathlen}\right)$ is bijective, since $\sigma_i=Q_i\cdots Q_1\sigma_0$. By this bijection, uniform $\left(\sigma_0,\ldots,\sigma_{\pathlen}\right)$ makes $Q$ uniform on $\Sym_{\permwidth}^{\pathlen}$ and independent of $\sigma_0$. As before, the source $s=\left(0,1\right)$ and target $t=\left(\pathlen,1\right)$ share a copy if and only if $\fix\left(Q\right)=1$, so $\yesdist$ and $\nodist$ condition on $s$ and $t$ sharing a copy or lying in different copies, respectively.

For a general pattern, we fix a root colour $v_0$ and vertex $s=\left(v_0,1\right)$, then assign a bit to each vertex. The incidence matrix $\incmat$ of $G$ over $\FF_2$ has one row per vertex and one column per edge, with ones at its endpoints. With this in hand, write $\vec{e}_s$ for the unit vector at $s$, and for $j\in\left\{0,1\right\}$ let $\componentdist{j}$ be the distribution of $\left(G,\vec{b}\right)$ with
	\[
		\vec{b}=\incmat\vec{u}+j\vec{e}_s,
	\]
where, conditional on $G$, we draw $\vec{u}$ uniformly from $\FF_2^{E\left(G\right)}$ using fresh independent bits on the edges. Altogether, we publish the matchings of $G$ and the $\patternsize\hostwidth$ label bits $\vec{b}$, one per vertex.

\begin{lemma}[Image of the Incidence Matrix]\label{lem:incidence-image}
	For every graph $G$, the image of its incidence matrix $\incmat$ over $\FF_2$ consists of the vectors whose coordinates sum to zero over every connected component of $G$. The kernel of $\incmat^\top$ is spanned by the indicator vectors of the connected components.
\end{lemma}
\begin{proof}
	Each column of $\incmat$ has two ones in the same component, so sums of columns have even parity on every component. For the reverse inclusion, fix a connected component $C'$ and a vertex $r$ in a spanning tree of $C'$. Now, for each $v\ne r$ of $C'$, summing columns on the tree path from $r$ to $v$ gives $\vec{e}_r+\vec{e}_v$ since interior vertices occur twice and cancel.

	If $\vec{x}$ has even parity on $C'$, sum $\vec{e}_r+\vec{e}_v$ over $v\ne r$ in $C'$ with $x_v=1$. Then the number of summands is even when $x_r=0$ and odd when $x_r=1$, so the sum agrees with $\vec{x}$ at $r$ and every other vertex of $C'$. Putting these together, disjointness of the components makes the image the direct sum of their even-parity subspaces.

	For the kernel, the coordinate of $\incmat^\top\vec{y}$ at an edge $e=\left\{x,y'\right\}$ is $y_x+y_{y'}$, so it vanishes if and only if $\vec{y}$ assigns the same value to the endpoints. In turn, equality at both endpoints of every edge is equivalent to constancy on each connected component, since any two vertices of a component are joined by a path. Thus, every such vector is a linear combination of the component indicators $\vec{1}_{C'}$, with the constant on component $C'$ as its coefficient.
\end{proof}

For fixed $G$, the preimages of a point in the image of $\incmat$ form a kernel coset, so uniform $\vec{u}$ gives a uniform point in the image. Hence, by~\cref{lem:incidence-image}, copies have independent uniform even labels before we add $j\vec{e}_s$. As a result, the copy $C$ containing $s$ has uniform labels of parity $j$, so $\componentdist{1}$ and $\componentdist{0}$ differ only in the parity on $C$.

In the query model, we name a vertex and an adjacent colour in $\pattern$ to obtain its neighbour, or name a vertex to obtain its label. Specifically, each input wire tests a predicate of one answer, covering matching lists, inverse lists, matrices and labels. For example, a matrix bit tests whether a neighbour query returns the vertex named by its row. By De Morgan's rules, we push \NOT{} gates to the inputs with the same depth and at most two polarities per gate, at most doubling the count. Finally, we replace these literals by query predicates at no further cost, so the bounds apply to both encodings of $Q$.

%% file: sections/constructions.tex
\section{Constructions}\label{sec:constructions}

From~\cref{thm:permutation-indistinguishability,thm:component-parity}, we obtain public-key encryption, oblivious transfer and secure computation without further assumptions. First, we define public-key encryption in \ACzero{} in~\cref{sec:pke-definition}, use a yes-instance as the public key and the path of $1$ as the secret key in~\cref{sec:pke-construction} and prove security in~\cref{sec:pke-analysis}. We prove lossiness, key privacy and pseudorandomness of ciphertexts and keys in~\cref{sec:lossy,sec:pseudorandom}. Finally, we vary the path's endpoint for oblivious transfer and secure computation of $\NC^0$ functions in~\cref{sec:oblivious-transfer,sec:2pc} and use a bounded-degree connected pattern for incidence encryption in~\cref{sec:incidence-encryption}.

\subsection{Syntax and Security of Encryption}\label{sec:pke-definition}

We give the \INDCPA{} adversary two randomised constant-depth stages so that its first stage can choose challenge messages using the public key.

\begin{definition}[Public-Key Encryption in \texorpdfstring{\ACzero}{AC0}, adapted from~\cite{C:DegVaiVas16}]\label{def:pke}
	Let $\secparam$ be a positive integer security parameter, and let the message length $\il$, coin length $\rl$, and ciphertext length $\ol$ be polynomially bounded functions of $\secparam$. A \PKE{} scheme consists of three algorithms, each computed by a nonuniform family of polynomial-size constant-depth circuits.
	\begin{itemize}
		\item $(\pk,\sk)\sample\PKEKeyGen(\unary{\secparam})$. On independent uniform random coins, key generation outputs a public key and a secret key of lengths fixed by $\secparam$.
		\item $\ct\gets\PKEEnc(\pk,\msg;r)$. Given a public key, a message $\msg\in\bits^{\il}$, and coins $r\in\bits^{\rl}$, encryption deterministically outputs $\ct\in\bits^{\ol}$. We write $\ct\sample\PKEEnc(\pk,\msg)$ for the output of encryption when the coins $r$ are uniform.
		\item $\msg\gets\PKEDec(\sk,\ct)$. Given a secret key and $\ct\in\bits^{\ol}$, decryption outputs a message in $\bits^{\il}$ or $\bot$.
	\end{itemize}
	\subparhead{Perfect Correctness} For every $\secparam$, every $(\pk,\sk)$ in the support of key generation, every $\msg\in\bits^{\il}$, and all $r\in\bits^{\rl}$,
	\[
		\PKEDec(\sk,\PKEEnc(\pk,\msg;r))=\msg.
	\]

	\subparhead{Indistinguishability} The first adversary stage returns messages $\msg_0,\msg_1\in\bits^{\il}$ and a state $\StateVar$, which can include $\pk$, and the second stage returns a bit. The scheme is \INDCPA{}-secure if, for every pair of randomised nonuniform $\ACzero$ families $\advA_1,\advA_2$,
	\[
		\abs{
			\ProbCond{b'=b}{
				(\pk,\sk)\sample\PKEKeyGen(\unary{\secparam})     \\
				(\msg_0,\msg_1,\StateVar)\sample\advA_1(\pk)      \\
				b\sample\bits,\quad \ct\sample\PKEEnc(\pk,\msg_b) \\
				b'\sample\advA_2(\StateVar,\ct)
			}-\frac12
		}\le\negl(\secparam).
	\]
	In the array, we list the steps in the order of sampling, with fresh independent coins for each randomised call.
\end{definition}

Either stage can encrypt chosen messages with fresh coins and retain constant depth by composing with the encryption circuit.

\subsection{The Path Scheme}\label{sec:pke-construction}

The public key is a yes-instance $Q\in\Sym_{\permwidth}^{\pathlen}$, and the secret key is the path of $1$ in $\layeredgraph{Q}$ from~\cref{sec:ipm}. To sample both, we use the group $\relabelgroup$ of~\cref{sec:self-reduction} to rename the points of the identity tuple $I=(\idperm,\ldots,\idperm)$ by a uniform element $\sigma$. Thus, the public key $\sigma\cdot I$ has entries $\sigma_i\sigma_{i-1}^{-1}$, and the path of $1$ is $\sigma_0(1),\sigma_1(1),\ldots,\sigma_{\pathlen}(1)$, with both endpoints $1$.

\begin{figure}[!htb]
	\centering
	\begin{proofbox}
		\begin{minipage}[t]{0.49\linewidth}
			{\noindent\footnotesize\pctitle{$\PKEKeyGen(\unary{\secparam})$}\par}\smallskip
			\begin{codelines}[1]
				\item $\sigma_0\sample\PermSampler([2..\permwidth])$
				\item $\sigma_{\pathlen}\sample\PermSampler([2..\permwidth])$
				\item \pcfor $i\in[\pathlen-1]$ \pcdo $\sigma_i\sample\PermSampler([\permwidth])$
				\item \pcfor $i\in[\pathlen]$ \pcdo $Q_i\gets\sigma_i\circ\sigma_{i-1}^{-1}$
				\item \pcfor $i\in[0..\pathlen]$ \pcdo $v_i\gets\sigma_i(1)$
				\item \pcreturn $(\pk,\sk)\gets(Q,\vec v)$
			\end{codelines}
		\end{minipage}\hfill
		\begin{minipage}[t]{0.49\linewidth}
			{\noindent\footnotesize\pctitle{$\PKEEnc(Q,\msg;r)$}\par}\smallskip
			\begin{codelines}
				\item \pcfor $i\in[\pathlen],u\in[\permwidth]$ \pcdo \codelinesplus
				\item $c_{i,u}\gets r_{i-1,u}\xor r_{i,Q_i(u)}$ \codelinesminus
				\item $z\gets\msg\xor r_{\pathlen,1}$
				\item \pcreturn $\ct\gets(c,z)$
			\end{codelines}
			\smallskip
			{\noindent\footnotesize\pctitle{$\PKEDec(\vec v,(c,z))$}\par}\smallskip
			\begin{codelines}
				\item \pcreturn $z\xor\bigoplus_{i=1}^{\pathlen}c_{i,v_{i-1}}$
			\end{codelines}
		\end{minipage}
	\end{proofbox}
	\caption{The encryption scheme for one-bit messages $\msg\in\bits$. The coins $r\in\bits^{V\setminus\{s\}}$ are indexed by the vertices of the layered graph other than the source $s$, and we set $r_s=0$. We encrypt longer messages bit by bit with independent coins.}
	\label{fig:pke}
\end{figure}

The sender encrypts a bit by labelling the source $s$ with $0$ and every other vertex with an independent uniform bit. Then, the ciphertext contains the edge differences (the \XOR{} of endpoint labels) and the message masked with the label of $t$. In turn, the receiver sums differences along the secret path to recover the label of $t$ and remove the mask. We give the one-bit algorithms in~\cref{fig:pke} and run them in parallel for $\msg\in\bits^{\il}$ with the same key and independent coins per bit. As a result, the coin and ciphertext lengths are $\rl=\il((\pathlen+1)\permwidth-1)$ and $\ol=\il(\pathlen\permwidth+1)$, respectively. In addition, the binary public and secret key lists have $\pathlen\permwidth\ceil{\log\permwidth}$ and $(\pathlen+1)\ceil{\log\permwidth}$ bits, respectively.

\subsection{Analysis of the Path Scheme}\label{sec:pke-analysis}

We call the public keys output by $\PKEKeyGen$ injective keys, and their distribution is close to $\yesdist$. Each output is well formed, so we can prove correctness directly and replace the key by a sample from $\yesdist$ in the security proof.

\begin{lemma}[Keys]\label{lem:keys}
	For every output $(Q,\vec v)$ of $\PKEKeyGen(\unary{\secparam})$, the tuple $Q$ lies in $\Sym_{\permwidth}^{\pathlen}$ and $\vec v$ is the path of $1$ in $\layeredgraph{Q}$. The path $\vec v$ ends at the target, with $v_0=v_{\pathlen}=1$ and $Q_i(v_{i-1})=v_i$ for every $i\in[\pathlen]$. The distribution of $Q$ has statistical distance at most $(\pathlen+1)2^{-(\permwidth-1)}$ from $\yesdist$.
\end{lemma}

\begin{proof}
	By the construction of $\PermSampler$ in~\cref{sec:permutation-circuits}, each $\sigma_i$ permutes $[\permwidth]$, and $\sigma_0$ and $\sigma_{\pathlen}$ fix $1$. Thus, $\sigma\in\relabelgroup$ and $Q=\sigma\cdot I\in\Sym_{\permwidth}^{\pathlen}$, with endpoints $v_0=\sigma_0(1)=1$ and $v_{\pathlen}=\sigma_{\pathlen}(1)=1$ and consecutive vertices linked by $Q_i(v_{i-1})=\sigma_i\sigma_{i-1}^{-1}\sigma_{i-1}(1)=\sigma_i(1)=v_i$.

	In the ideal sample, $\sigma^*$ is uniform on $\relabelgroup$, with independent coordinates uniform on $\stabiliser$ or $\Sym_{\permwidth}$. Recall that the group $\stabiliser$ permutes the $\permwidth-1$ points of $[2..\permwidth]$. Now, by~\cref{fact:permutation-sampler}, each $\sigma_i$ is within statistical distance $2^{-(\permwidth-1)}$ of the corresponding coordinate of $\sigma^*$. By independence, $\sigma$ is within statistical distance $(\pathlen+1)2^{-(\permwidth-1)}$ of $\sigma^*$.

	The same bound holds for the distance between $Q=\sigma\cdot I$ and $\sigma^*\cdot I$, since we apply the same map to both samples. Moreover, the identity tuple satisfies $\fix(I)=1$, so by~\cref{lem:relabel}, the tuple $\sigma^*\cdot I$ has distribution $\yesdist$.
\end{proof}

The parity of the edge differences on the secret path removes the mask, and the operations of~\cref{sec:permutation-circuits} let us compute every algorithm with circuits of constant depth.

\begin{lemma}[Correctness and Efficiency]\label{lem:pke-correctness}
	The scheme is perfectly correct, and circuits of constant depth and size polynomial in $\secparam$ compute its three algorithms.
\end{lemma}

\begin{proof}
	For a one-bit message, we have $Q_i(v_{i-1})=v_i$ by~\cref{lem:keys}, so the $i$th term of the decryption sum is $c_{i,v_{i-1}}=r_{i-1,v_{i-1}}\xor r_{i,v_i}$. Hence, each interior label $r_{i,v_i}$ with $0<i<\pathlen$ appears in two consecutive terms and cancels, leaving $r_{0,v_0}\xor r_{\pathlen,v_{\pathlen}}=r_s\xor r_t=r_{\pathlen,1}$. It follows that the \XOR{} with $z$ removes the mask for every choice of coins, giving $\msg$. In addition, the receiver applies this calculation separately to each bit of a message of length $\il$.

	Key generation has polynomial size since $\permwidth=(\pathlen+1)\secparam\le\secparam^2$ for large $\secparam$ and each of its operations has size polynomial in $\permwidth$. Specifically, we sample $\sigma_i$ in parallel with $\pathlen+1$ samplers from~\cref{fact:permutation-sampler}, compute each $Q_i$ by inversion and composition and take $v_i=\sigma_i(1)$ from the list. For encryption, we look up $r_{i,Q_i(u)}$ and then take the \XOR{} of two bits to compute each edge difference.

	For decryption, we perform $\pathlen$ lookups in parallel and then compute the parity of the resulting bits together with $z$. Since $\pathlen+1\le2(\log\secparam)^{B_0}$ for large $\secparam$, we compute this parity in constant depth and polynomial size by applying~\cref{lem:block-parity} with $B=B_0$. For key generation, encryption and the decryption lookups, we use the constant-depth circuits of polynomial size from~\cref{sec:permutation-circuits}. The $\il$ copies run in parallel, so the depth stays the same and the size grows by a factor of $\il$.
\end{proof}

Our circuits accept strings of the lengths above, and even on malformed permutations they output strings of these lengths, while correctness and security apply to valid keys. For a fixed key, linearity in the message and coins gives the homomorphism of~\cref{thm:encryption}.

\begin{lemma}[\texorpdfstring{\XOR}{XOR} Homomorphism]\label{lem:homomorphism}
	For every public key $\pk$, all messages $\msg,\msg'\in\bits^{\il}$, and all coins $r,r'\in\bits^{\rl}$,
	\[
		\PKEEnc(\pk,\msg;r)\xor\PKEEnc(\pk,\msg';r')
		=\PKEEnc(\pk,\msg\xor\msg';r\xor r').
	\]
	In particular, the coordinatewise \XOR{} of two independent encryptions under $\pk$ has the distribution of a fresh encryption of $\msg\xor\msg'$ under $\pk$.
\end{lemma}

\begin{proof}
	For a fixed key, each output is the \XOR{} of fixed coin bits with a message bit or zero, so encryption is linear over $\FF_2$ in $(\msg,r)$. Also, with independent uniform $r$ and $r'$, the sum $r\xor r'$ is uniform.
\end{proof}

With a layer of fan-in-two \XOR{} gates we combine two ciphertexts, and we can combine any constant number in constant depth. By contrast, the same operation on polynomially many ciphertexts requires parity on polynomially many bits, which is impossible in \ACzero{} (Bogdanov and Lee~\cite{TCC:BogLee16} give more general depth bounds for homomorphic evaluation). Intuitively, the edge differences determine a target label if its path has a fixed starting label, and leave it uniform otherwise.

\begin{lemma}[Labels off the Path of $1$]\label{lem:labels}
	Let $Q\in\Sym_{\permwidth}^{\pathlen}$ with product $P=Q_{\pathlen}\cdots Q_1$, let $r_s=0$, let the labels of all other vertices be independent and uniform, and let $c=(c_{i,u})$ be the edge differences $c_{i,u}=r_{i-1,u}\xor r_{i,Q_i(u)}$. The vector $c$ is uniform, and conditioned on $c$, the label $r_{\pathlen,P(1)}$ is a fixed function of $c$. Conditioned on $c$, the remaining labels $r_{\pathlen,j}$ with $j\ne P(1)$ are independent uniform bits.
\end{lemma}

\begin{proof}
	By~\cref{lem:key-graph}, each vertex of $\layeredgraph{Q}$ lies on a unique path from some $(0,u)$, and its label is the \XOR{} of $r_{0,u}$ and the differences along the path from $(0,u)$. Thus, $c$ and start labels $(r_{0,u})_{u\in[2..\permwidth]}$ recover all labels since $r_{0,1}=r_s=0$. Furthermore, both representations have $(\pathlen+1)\permwidth-1$ bits, so the map is bijective and uniform labels give independent uniform $c$ and start labels.

	At the end of the path, the vertex $(\pathlen,j)$ has start vertex $(0,P^{-1}(j))$, so $r_{\pathlen,j}=r_{0,P^{-1}(j)}\xor h_j(c)$ for a fixed function $h_j$ that depends on $Q$. In particular, for $j=P(1)$, the start label is $r_s=0$, so the final label is fixed once we condition on $c$. On the other hand, for $j\ne P(1)$, the start points $P^{-1}(j)$ are distinct and different from $1$. Thus, their start labels are independent uniform bits even after we condition on $c$.
\end{proof}

Under a no-instance, target $t=(\pathlen,1)$ is outside the path of $1$ and its label remains uniform given the edge differences by~\cref{lem:labels}, hiding the message perfectly.

\begin{lemma}[Uniform Ciphertexts]\label{lem:fake-key}
	If $Q\in\Sym_{\permwidth}^{\pathlen}$ satisfies $\fix(Q)=0$, then for every $\msg\in\bits^{\il}$ the ciphertext $\PKEEnc(Q,\msg)$ with uniform coins is uniform on $\bits^{\ol}$.
\end{lemma}

\begin{proof}
	In the one-bit ciphertext $(c,\msg\xor r_t)$, the edge differences $c$ are uniform by~\cref{lem:labels}. Moreover, the target label $r_t=r_{\pathlen,1}$ is uniform independently of $c$, since $\fix(Q)=0$ implies $P(1)\ne1$. Thus, the ciphertext is uniform on $\bits^{\pathlen\permwidth+1}$ for every choice of message $\msg\in\bits$. To encrypt $\il$-bit messages, the parts use independent coins, so the ciphertext is uniform on $\bits^{\ol}$.
\end{proof}

By~\cref{lem:fake-key}, ciphertexts hide the message perfectly under a no-instance, so we compare the public-key distribution $\keydist$ of $\PKEKeyGen(\unary{\secparam})$ with the no-instance distribution. To proceed, for a randomised circuit $T$ and distribution $\testdist$ on $\Sym_{\permwidth}^{\pathlen}$, write $T(\testdist)$ for the probability that $T(Q)=1$ when $Q\sim\testdist$ is independent of the coins of $T$. With this notation, we bound the acceptance gap with the sampling term $\eta\cqq(\pathlen+1)2^{-(\permwidth-1)}$ from~\cref{lem:keys} and the circuit bound $\delta$ from~\cref{thm:permutation-indistinguishability}.

A randomised \ACzero{} family of depth at most $d\ge1$ and size at most $a\secparam^a$ for constant $a>0$ has at most $\permwidth^{a+1}$ gates for large $\secparam$ since $\permwidth\ge\secparam$. Next, we set $\delta\cqq\permwidth^{-c\pathlen}$ with $c=c(a+1,d)$, allowing $c$ to vary by reduction, and take the largest bound as $\delta$ when several families occur. Since $\permwidth\ge\secparam$ and $\pathlen\ge(\log\secparam)^{B_0}$, the exponent $c\pathlen\log\permwidth$ is $\Omega((\log\secparam)^{B_0+1})$, so every such $\delta$ is $2^{-\Omega((\log\secparam)^{B_0+1})}$.

\begin{lemma}[Switching to No-Instances]\label{lem:key-switching}
	For every randomised nonuniform \ACzero{} family $T$ that receives a tuple in $\Sym_{\permwidth}^{\pathlen}$ and all sufficiently large $\secparam$, with $\delta$ taken for the family $T$, we have
	\[
		\abs{T(\keydist)-T(\nodist)}\le\eta+\delta.
	\]
\end{lemma}

\begin{proof}
	By~\cref{lem:keys} and the data-processing inequality of~\cref{sec:circuits}, we bound the effect of replacing an injective key by a uniform yes-instance by $\abs{T(\keydist)-T(\yesdist)}\le\eta$. Then, for all sufficiently large $\secparam$, we apply~\cref{thm:permutation-indistinguishability} to $T$ with size exponent $a+1$ and depth bound $d$ to obtain $\abs{T(\yesdist)-T(\nodist)}\le\delta$. Putting these together with the triangle inequality, we obtain $\abs{T(\keydist)-T(\nodist)}\le\eta+\delta$ for all sufficiently large $\secparam$.
\end{proof}

We compare the adversary's two conditional acceptance probabilities by replacing the key with a no-instance, under which they agree.

\begin{proof}[Proof of~\cref{thm:encryption}]
	By~\cref{lem:pke-correctness}, the scheme is perfectly correct and its algorithms are \ACzero{} circuits, and in~\cref{lem:homomorphism} we proved homomorphism. For security, we fix randomised \ACzero{} adversary stages $\advA_1$ and $\advA_2$. Now, for $\beta\in\bits$, we let $T_\beta$ compute $(\msg_0,\msg_1,\StateVar)\sample\advA_1(Q)$ on $Q$, sample $\ct\sample\PKEEnc(Q,\msg_\beta)$ and return $\advA_2(\StateVar,\ct)$ with independent coins for the three calls. The depths and sizes add, so $(T_\beta)$ is a randomised \ACzero{} family.

	Conditioned on $b=\beta$, the security game runs $T_\beta$ on a key drawn from $\keydist$ and takes its output as $b'$. Since $b$ is uniform and independent of the rest, we have
	\[
		\Prob[b'=b]=\tfrac12 T_1(\keydist)+\tfrac12\seq{1-T_0(\keydist)},
		\qquad
		\abs{\Prob[b'=b]-\tfrac12}=\tfrac12\abs{T_1(\keydist)-T_0(\keydist)}.
	\]
	By~\cref{lem:key-switching}, each $T_\beta(\keydist)$ is within $\eta+\delta$ of $T_\beta(\nodist)$ for all sufficiently large $\secparam$. Next, to compare $T_1(\nodist)$ with $T_0(\nodist)$, we fix $Q$ in the support of $\nodist$ and the coins of $\advA_1$, thereby fixing $(\msg_0,\msg_1,\StateVar)$. At this point, by~\cref{lem:fake-key}, the ciphertext is uniform on $\bits^{\ol}$ for both values of $\beta$ and independent of the coins of $\advA_2$. Thus, the conditional acceptance probability of $T_\beta$ is the same for both values of $\beta$. This equality persists when we average over $Q$ and the coins of $\advA_1$. By the triangle inequality, we obtain
	\[
		\abs{\Prob[b'=b]-\tfrac12}
		\le\eta+\delta
	\]
	for sufficiently large $\secparam$. Since $\permwidth\ge\secparam$ and $\pathlen\ge(\log\secparam)^{B_0}$, both $\eta$ and $\delta$ are $2^{-\Omega((\log\secparam)^{B_0+1})}$, giving negligible advantage with an adversary-dependent constant in the exponent.
\end{proof}

\subsection{Lossy Encryption}\label{sec:lossy}

In the proof of~\cref{thm:encryption}, we switched to no-instances, under which ciphertexts are independent of the message. Bellare, Hofheinz, and Yilek~\cite{EC:BelHofYil09} call such keys lossy and require an efficient sampler for them. We adopt their definition with \ACzero{} circuits for the honest algorithms and the adversaries.

\begin{definition}[Lossy Encryption, adapted from~\cite{EC:BelHofYil09}]\label{def:lossy}
	Suppose that $\PKEKeyGen$, $\PKEEnc$, and $\PKEDec$ form a perfectly correct \PKE{} scheme as in~\cref{def:pke}. The scheme is lossy if there is a randomised \ACzero{} family $\PKELossyKeyGen$, called lossy key generation, that satisfies key indistinguishability and lossiness.
	\begin{itemize}
		\item $\pk\sample\PKELossyKeyGen(\unary{\secparam})$. On independent uniform random coins, lossy key generation outputs a public key of the length fixed by $\secparam$.
	\end{itemize}
	\subparhead{Key Indistinguishability} For a randomised nonuniform \ACzero{} family $\Distinguisher$, let $p_1$ be the probability that $\Distinguisher(\pk)=1$ for $(\pk,\sk)\sample\PKEKeyGen(\unary{\secparam})$, where the probability also includes the coins of $\Distinguisher$. For the same family, let $p_0$ be the probability that $\Distinguisher(\pk)=1$ for $\pk\sample\PKELossyKeyGen(\unary{\secparam})$, again including the coins of $\Distinguisher$. We require that every such family satisfies
	\[
		\abs{p_1-p_0}\le\negl(\secparam).
	\]

	\subparhead{Lossiness} For every $\pk$ in the support of $\PKELossyKeyGen(\unary{\secparam})$ and all messages $\msg_0,\msg_1\in\bits^{\il}$, the statistical distance between $\PKEEnc(\pk,\msg_0)$ and $\PKEEnc(\pk,\msg_1)$ with uniform coins is at most $\negl(\secparam)$.
\end{definition}

To sample lossy keys, we apply the same group action as for injective keys to a fixed no-instance. Specifically, let $\tau$ transpose $1$ and $2$, and let $\PKELossyKeyGen(\unary{\secparam})$ sample $\sigma_0,\ldots,\sigma_{\pathlen}$ as before. It sets $Q_i\gets\sigma_i\circ\sigma_{i-1}^{-1}$ for $i\in[\pathlen-1]$ and $Q_{\pathlen}\gets\sigma_{\pathlen}\circ\tau\circ\sigma_{\pathlen-1}^{-1}$ and returns $\pk=Q$. In other words, the result is $\sigma\cdot I'$ for the tuple $I'=(\idperm,\ldots,\idperm,\tau)$, whose product $\tau$ moves $1$.

\begin{theorem}[Lossy Encryption]\label{thm:lossy}
	The scheme of~\cref{fig:pke}, together with $\PKELossyKeyGen$, is a lossy encryption scheme in the sense of~\cref{def:lossy}. Its lossiness is perfect, and for every randomised nonuniform \ACzero{} family $\Distinguisher$ and all sufficiently large $\secparam$, the difference $\abs{p_1-p_0}$ is at most $2\eta+\delta$.
\end{theorem}

\begin{proof}
	We add one row permutation from $\tau$ to injective key generation, keeping lossy key generation in randomised \ACzero{}. Next, we use~\cref{lem:fake-key} for the ciphertext distribution under each output and~\cref{lem:key-switching} to compare the key distribution with $\nodist$.

	Fix an output $Q=\sigma\cdot I'$ of lossy key generation and apply the product computation from the proof of~\cref{lem:relabel}. In particular, the product is $\sigma_{\pathlen}\tau\sigma_0^{-1}$, which sends $1$ to $\sigma_{\pathlen}(\tau(1))=\sigma_{\pathlen}(2)$, and this point differs from $1$, because $\sigma_{\pathlen}$ fixes $1$ and is injective, so $\fix(Q)=0$. By~\cref{lem:fake-key}, the ciphertext $\PKEEnc(Q,\msg)$ is then uniform on $\bits^{\ol}$ for every message $\msg$. Hence, any two messages give the same ciphertext distribution, so the statistical distance in~\cref{def:lossy} is $0$.

	For key indistinguishability, we bound the statistical error from the samplers by repeating the argument of~\cref{lem:keys} with $I'$ in place of the identity tuple. For uniform $\sigma^*\in\relabelgroup$, the tuple $\sigma^*\cdot I'$ has distribution $\nodist$ by~\cref{lem:relabel}. Thus, the sampling bound places lossy keys within statistical distance $\eta$ of $\nodist$. By the data-processing inequality, the acceptance probability $p_0$ is within $\eta$ of $\Distinguisher(\nodist)$. In addition, by~\cref{lem:key-switching}, $p_1=\Distinguisher(\keydist)$ is within $\eta+\delta$ of $\Distinguisher(\nodist)$ for all sufficiently large $\secparam$. We combine the two bounds by the triangle inequality to obtain $\abs{p_1-p_0}\le2\eta+\delta$.
\end{proof}

We used lossiness and key indistinguishability for \INDCPA{} security in~\cref{thm:encryption}, and Bellare, Hofheinz, and Yilek~\cite{EC:BelHofYil09} showed that these two properties also give selective-opening security against polynomial-time adversaries. However, whether their reduction gives selective-opening security against \ACzero{} adversaries in constant depth remains open.

\subsection{Pseudorandom Ciphertexts and Public Keys}\label{sec:pseudorandom}

Uniform ciphertexts under lossy keys let us replace injective-key ciphertexts by uniform strings, even when \ACzero{} adversaries choose messages after receiving the key. Von Ahn and Hopper~\cite{EC:vAhHop04} introduced public-key encryption with pseudorandom ciphertexts for steganography, and Bellare et al.~\cite{AC:BBDP01} introduced key privacy to hide the receiver's identity from someone given the ciphertext. We use both notions with \ACzero{} adversaries, comparing ciphertexts under either candidate key with uniform strings.

\begin{definition}[Pseudorandom Ciphertexts~\cite{EC:vAhHop04}]\label{def:pseudorandom}
	Suppose that $\PKEKeyGen$, $\PKEEnc$, and $\PKEDec$ form a \PKE{} scheme as in~\cref{def:pke}, and let $\advA_1$ and $\advA_2$ be randomised nonuniform \ACzero{} families. We consider the experiment in which the first stage chooses a message after seeing the public key,
	\[
		(\pk,\sk)\sample\PKEKeyGen(\unary{\secparam}),\qquad
		(\msg,\StateVar)\sample\advA_1(\pk),\qquad
		\ct\sample\PKEEnc(\pk,\msg),
	\]
	where $\msg\in\bits^{\il}$. We let $p_1$ be the probability that $\advA_2(\StateVar,\ct)=1$, and $p_0$ the same probability when we replace $\ct$ by a uniform string in $\bits^{\ol}$. The scheme has pseudorandom ciphertexts if $\abs{p_1-p_0}\le\negl(\secparam)$ holds for all such pairs of families $\advA_1,\advA_2$.
\end{definition}

\begin{definition}[Key Privacy~\cite{AC:BBDP01}]\label{def:key-privacy}
	Suppose that $\PKEKeyGen$, $\PKEEnc$, and $\PKEDec$ form a \PKE{} scheme as in~\cref{def:pke}, and let $\advA_1$ and $\advA_2$ be randomised nonuniform \ACzero{} families. We sample two independent key pairs and consider the experiment
	\[
		(\msg,\StateVar)\sample\advA_1(\pk_0,\pk_1),\qquad
		b\sample\bits,\qquad
		\ct\sample\PKEEnc(\pk_b,\msg),\qquad
		b'\sample\advA_2(\StateVar,\ct),
	\]
	where $\PKEKeyGen(\unary{\secparam})$ samples $(\pk_0,\sk_0)$ and $(\pk_1,\sk_1)$ independently. The scheme is key-private if $\abs{\Prob[b'=b]-\tfrac12}\le\negl(\secparam)$ holds for all such pairs of families $\advA_1,\advA_2$.
\end{definition}

\begin{theorem}[Pseudorandom Ciphertexts and Key Privacy]\label{thm:pseudorandom-ciphertexts}
	The scheme of~\cref{fig:pke} has pseudorandom ciphertexts in the sense of~\cref{def:pseudorandom} and is key-private in the sense of~\cref{def:key-privacy}. More specifically, for all randomised nonuniform \ACzero{} families $\advA_1,\advA_2$ and all sufficiently large $\secparam$, both $\abs{p_1-p_0}$ and $\abs{\Prob[b'=b]-\tfrac12}$ are at most $\varepsilon_{\secparam}=2\eta+2\delta$.
\end{theorem}

\begin{proof}
	The ciphertext is uniform under $\nodist$, so we compare real and uniform ciphertexts by switching each experiment from $\keydist$ to that key distribution. Key privacy then follows, because encryptions under either key are indistinguishable from the same uniform string.

	For pseudorandom ciphertexts, construct one distinguisher for real ciphertexts and one for uniform strings. For $\gamma\in\bits$, let $T_\gamma$ compute $(\msg,\StateVar)\sample\advA_1(Q)$ on $Q$ and return $\advA_2(\StateVar,\ct)$, taking $\ct\sample\PKEEnc(Q,\msg)$ if $\gamma=1$ and sampling $\ct$ uniformly if $\gamma=0$. Both values of $\gamma$ give randomised \ACzero{} families with acceptance $p_\gamma=T_\gamma(\keydist)$ under injective keys.

	By~\cref{lem:key-switching}, $T_\gamma(\keydist)$ is within $\eta+\delta$ of $T_\gamma(\nodist)$ for sufficiently large $\secparam$. Furthermore, the switched experiments satisfy $T_1(\nodist)=T_0(\nodist)$ since for every $Q$ in the support of $\nodist$ and all coins of $\advA_1$, the ciphertext is uniform by~\cref{lem:fake-key}. Thus, the triangle inequality bounds the acceptance gap by $\abs{p_1-p_0}\le2\eta+2\delta=\varepsilon_{\secparam}$.

	For key privacy, fix $(\advA_1,\advA_2)$ and let $q_\beta$ denote the probability that $b'=1$ conditioned on $b=\beta$. The challenge bit is uniform, so the advantage is $\abs{\Prob[b'=b]-\tfrac12}=\tfrac12\abs{q_1-q_0}$. Now, for each $\beta\in\bits$, we build an adversary $(\advA'_1,\advA'_2)$ in the pseudorandom-ciphertext experiment. Specifically, on $\pk$, its first stage samples $(\pk',\sk')\sample\PKEKeyGen(\unary{\secparam})$, sets $\pk_\beta=\pk$ and $\pk_{1-\beta}=\pk'$ and runs $\advA_1(\pk_0,\pk_1)$, while its second stage runs $\advA_2$. Hence, both stages are randomised \ACzero{} families.

	With a real ciphertext, the pseudorandomness adversary accepts with probability $q_\beta$ because the ciphertext encrypts under $\pk_\beta$. With a uniform ciphertext, the adversary accepts with a probability $r$ that is the same for both values of $\beta$. In either order, $(\pk_0,\pk_1)$ consists of two independent injective keys, and the uniform ciphertext is independent of both. Putting these together, the pseudorandomness bound gives $\abs{q_\beta-r}\le\varepsilon_{\secparam}$ for both values of $\beta$, so $\tfrac12\abs{q_1-q_0}\le\varepsilon_{\secparam}$.
\end{proof}

To sample a public key without a secret key, we use $\PKEObvKeyGen(\unary{\secparam})$ to draw a tuple $Q$, sampling each entry independently as $Q_i\sample\PermSampler([\permwidth])$. The resulting keys are indistinguishable from injective keys to any adversary whose circuits belong to \ACzero{}.

\begin{theorem}[Pseudorandom Public Keys]\label{thm:pseudorandom-keys}
	For every randomised nonuniform \ACzero{} family $\Distinguisher$ and all sufficiently large $\secparam$, the acceptance probabilities of $\Distinguisher$ on a public key from $\PKEKeyGen(\unary{\secparam})$ and on a public key from $\PKEObvKeyGen(\unary{\secparam})$ differ by at most $(2\pathlen+1)2^{-(\permwidth-1)}+\delta$. A key from $\PKEObvKeyGen(\unary{\secparam})$ is a no-instance, which makes it lossy, with probability at least $1-1/\permwidth-\pathlen2^{-\permwidth}$.
\end{theorem}

\begin{proof}
	To compare both key distributions, we use the uniform distribution $\uniformdist$ on $\Sym_{\permwidth}^{\pathlen}$, under which the last permutation is uniform and independent of the others. As a result, the product sends $1$ to a uniform point, so the distribution is the mixture
	\[
		\uniformdist=\tfrac{1}{\permwidth}\yesdist+\seq{1-\tfrac{1}{\permwidth}}\nodist.
	\]
	It follows that acceptance of $\Distinguisher$ under $\uniformdist$ differs from acceptance under $\yesdist$ by $(1-\tfrac1\permwidth)$ times the gap between $\yesdist$ and $\nodist$. Moreover, by~\cref{thm:permutation-indistinguishability}, the gap is at most $\delta$ for sufficiently large $\secparam$. In addition, injective keys are within distance $(\pathlen+1)2^{-(\permwidth-1)}$ of $\yesdist$ by~\cref{lem:keys}, and oblivious keys within $\pathlen2^{-\permwidth}\le\pathlen2^{-(\permwidth-1)}$ of $\uniformdist$ by~\cref{fact:permutation-sampler} and the subadditivity of statistical distance from~\cref{sec:circuits}. Finally, the triangle inequality gives the first claim.

	A tuple from $\uniformdist$ is a yes-instance with probability $1/\permwidth$, which changes by at most $\pathlen2^{-\permwidth}$ for oblivious keys. Since each no-instance is lossy by~\cref{lem:fake-key}, this gives the second claim.
\end{proof}

We can sample keys and ciphertexts obliviously, two of the three ingredients Damg{\aa}rd and Nielsen~\cite{C:DamNie00} use for non-committing encryption, which Canetti et al.~\cite{STOC:CFGN96} introduced for adaptive security. Indeed, by~\cref{thm:pseudorandom-ciphertexts}, anyone can sample uniform ciphertexts and use the identity map to explain them, and by~\cref{thm:pseudorandom-keys}, anyone can sample keys with $\PKEObvKeyGen$. The third ingredient is a constant-depth algorithm that takes an injective key and returns coins on which $\PKEObvKeyGen$ gives that key. However, since the sampler of~\cref{fact:permutation-sampler} reads canonical cycle notation, the algorithm would need to compute the cycle structure, a connectivity problem that seems to need more than constant depth.

\subsection{Oblivious Transfer}\label{sec:oblivious-transfer}

For oblivious transfer, we designate $m$ targets in the last column and let the receiver choose where its secret path ends. Then, we mask all $m$ messages with labels from the same graph, since by~\cref{lem:labels} every unchosen target label remains uniform given the edge differences. Overall, the two-message protocol uses the keys of~\cref{sec:pke-construction} and perfectly hides all but at most one message, even from an unbounded receiver.

\begin{definition}[Two-Message $1$-out-of-$m$ Oblivious Transfer, adapted from~\cite{C:BraCreRob86}]\label{def:oblivious-transfer}
	Let $m\ge 2$ and $\il\ge 1$ be polynomially bounded functions of the security parameter $\secparam$. The sender holds $\vec{M}=(M_1,\ldots,M_m)\in(\bits^{\il})^m$, and the receiver holds an index $b\in[m]$ encoded in binary. A two-message protocol has no setup and consists of three algorithms, each of which is an \ACzero{} family.
	\begin{itemize}
		\item $(Q,\StateVar)\sample\OTChoose(\unary{\secparam},b)$. The receiver sends $Q$ and keeps $\StateVar$, and $\secparam$ determines the lengths of both strings.
		\item $\ct\sample\OTReply(\vec{M},Q)$. The sender replies with $\ct\in\bits^{\ol}$ for a polynomially bounded reply length $\ol$.
		\item $\widehat M\gets\OTRecover(\StateVar,\ct)$. The receiver outputs the recovered message $\widehat M\in\bits^{\il}\cup\{\bot\}$, and the sender produces no output in the protocol.
	\end{itemize}
	The first two algorithms use uniform, independent random coins $r_R$ and $r_S$, respectively, and the third algorithm is deterministic.

	\subparhead{Perfect Correctness} For every $\secparam$, every input pair $(\vec{M},b)$, and every choice of the two coin strings, the receiver outputs $M_b$.

	\subparhead{Semi-Honest Security} For fixed inputs, let $\View_S=(\vec{M},r_S,Q)$ and $\View_R=(b,r_R,\ct)$ be the parties' views in an execution of the protocol. A view determines the party's local computation, including any message it sends and any output it produces. There must be randomised nonuniform \ACzero{} simulators with outputs
	\[
		\widehat{\View}_S\sample\Simulator_S(\unary{\secparam},\vec{M}),
		\qquad
		\widehat{\View}_R\sample\Simulator_R(\unary{\secparam},b,M_b).
	\]
	For each $P\in\{S,R\}$, every randomised nonuniform \ACzero{} distinguisher $\Distinguisher$, and every sequence of input pairs, $\abs{\Prob[\Distinguisher(\View_P)=1]-\Prob[\Distinguisher(\widehat{\View}_P)=1]}\le\negl(\secparam)$. In each probability, we use fresh independent coins for the execution or simulation and for the distinguisher.
\end{definition}

The guarantees of~\cref{def:oblivious-transfer} extend to arbitrary strategies of the other party, giving perfect sender privacy for every first message and receiver privacy for every sender strategy.

\begin{theorem}[Unconditional Oblivious Transfer]\label{thm:oblivious-transfer}
	For every $2\le m\le\permwidth$ and every polynomially bounded message length $\il$, there is a perfectly correct two-message protocol satisfying~\cref{def:oblivious-transfer}, and the following hold.
	\begin{enumerate}[label=(\alph*)]
		\item\label{thm:ot-a} For every sender input and pair of receiver choices, the acceptance probabilities of any randomised \ACzero{} distinguisher on the two sender views differ by at most $2\eta+2\delta$ for all sufficiently large $\secparam$, with $\eta$ and $\delta$ as in~\cref{sec:pke-analysis}. Since the receiver computes the first message on its own, receiver privacy holds for every sender strategy.
		\item\label{thm:ot-b} For every first message $Q$, including one chosen by an unbounded receiver, there is a set $J(Q)\subseteq[m]$ of size at most one such that any two sender inputs agreeing on the coordinates in $J(Q)$ induce identical reply distributions.
	\end{enumerate}
\end{theorem}

\begin{figure}[!htb]
	\centering
	\begin{proofbox}
		\begin{minipage}[t]{0.49\linewidth}
			{\noindent\footnotesize\pctitle{$\OTChoose(\unary{\secparam},b)$}\par}\smallskip
			\begin{codelines}[1]
				\item $(\pk,\vec v)\sample\PKEKeyGen(\unary{\secparam})$
				\item $Q\gets(\pk_1,\ldots,\pk_{\pathlen-1},\tau_b\circ\pk_{\pathlen})$
				\item \pcreturn $\left(Q,(b,v_0,\ldots,v_{\pathlen-1})\right)$
			\end{codelines}
			\smallskip
			{\noindent\footnotesize\pctitle{$\OTRecover(\StateVar,\ct)$}\par}\smallskip
			\begin{codelines}
				\item \pcreturn $z_b\xor\bigoplus_{i=1}^{\pathlen}c_{i,v_{i-1}}$
			\end{codelines}
		\end{minipage}\hfill
		\begin{minipage}[t]{0.49\linewidth}
			{\noindent\footnotesize\pctitle{$\OTReply(\vec{M},Q)$}\par}\smallskip
			\begin{codelines}
				\item \pcif $Q\notin\Sym_{\permwidth}^{\pathlen}$ \pcthen \pcreturn $0^{\pathlen\permwidth+m}$
				\item $r\sample\bits^{V\setminus\{s\}}$, $r_s\gets0$
				\item \pcfor $i\in[\pathlen],u\in[\permwidth]$ \pcdo \codelinesplus
				\item $c_{i,u}\gets r_{i-1,u}\xor r_{i,Q_i(u)}$ \codelinesminus
				\item \pcfor $j\in[m]$ \pcdo $z_j\gets M_j\xor r_{\pathlen,j}$
				\item \pcreturn $\ct\gets(c,z)$
			\end{codelines}
		\end{minipage}
	\end{proofbox}
	\caption{Oblivious transfer for one bit per sender message. The receiver sends $Q$, the sender replies with $\ct=(c,z)$, and the receiver computes $\widehat M$ locally.}
	\label{fig:oblivious-transfer}
\end{figure}

In~\cref{fig:oblivious-transfer}, we use the graph $\layeredgraph{Q}$ of~\cref{sec:ipm} with source $s=(0,1)$ and targets $t_j=(\pathlen,j)$ for $j\in[m]$. For $b\in[\permwidth]$, write $\tau_b$ for the transposition of $1$ and $b$ (the identity if $b=1$). With this notation, the receiver generates an encryption key and postcomposes the last permutation with $\tau_b$, keeping the first $\pathlen$ vertices $v_0,\ldots,v_{\pathlen-1}$ and moving the endpoint from $t_1$ to $t_b$ since $\tau_b(1)=b$. In turn, the sender labels $s$ with $0$, assigns independent uniform bits elsewhere, publishes differences $c_{i,u}$ and masks each $M_j$ with the label of $t_j$. For longer messages of $\il$ bits, the sender uses fresh labels per bit and the receiver reuses its state.

For $b\in[\permwidth]$, let $\targetdist{b}$ be uniform over tuples whose product sends $1$ to $b$, so $\targetdist{1}=\yesdist$. Next, we compare each $\targetdist{b}$ with the uniform distribution $\uniformdist$ on $\Sym_{\permwidth}^{\pathlen}$ to get a bound for every pair of choices.

\begin{lemma}[Receiver Privacy]\label{lem:hiding-terminal}
	Let $\Distinguisher$ be a randomised \ACzero{} family on $\Sym_{\permwidth}^{\pathlen}$ and let $b=b(\secparam)\in[\permwidth]$ be arbitrary. For all sufficiently large $\secparam$, the acceptance probabilities of $\Distinguisher$ under $\targetdist{b}$ and under $\uniformdist$ differ by at most $\delta$, with $\delta$ as in~\cref{sec:pke-analysis}.
\end{lemma}

\begin{proof}
	Postcomposition of the last permutation with $\tau_b$ is a bijection of $\Sym_{\permwidth}^{\pathlen}$ that sends a tuple with product $P$ to one with product $\tau_bP$. Since $\tau_bP(1)=b$ if and only if $P(1)=1$, the bijection maps $\yesdist$ to $\targetdist{b}$ and $\nodist$ to the uniform distribution $\mathcal{D}_{1\not\to b}$ on tuples whose product does not send $1$ to $b$.

	If we apply the bijection before $\Distinguisher$, we obtain a randomised \ACzero{} family, since postcomposition with a hardwired $\tau_b$ permutes the rows of the last matrix. Thus, by~\cref{thm:permutation-indistinguishability}, the acceptance probabilities $\alpha_b$ and $\alpha_{\not\to b}$ of $\Distinguisher$ under $\targetdist{b}$ and $\mathcal{D}_{1\not\to b}$ differ by at most $\delta$ for sufficiently large $\secparam$.

	Under $\uniformdist$, the last permutation is uniform and independent of the others, so the product sends $1$ to a uniform point and
	\[
		\uniformdist=\tfrac{1}{\permwidth}\targetdist{b}+\seq{1-\tfrac{1}{\permwidth}}\mathcal{D}_{1\not\to b}.
	\]
	The acceptance probability under $\uniformdist$ is then the weighted average $\tfrac1\permwidth\alpha_b+(1-\tfrac1\permwidth)\alpha_{\not\to b}$, which differs from $\alpha_b$ by $(1-\tfrac1\permwidth)\abs{\alpha_b-\alpha_{\not\to b}}\le\delta$.
\end{proof}

\begin{proof}[Proof of~\cref{thm:oblivious-transfer}]
	The receiver removes its mask along one path as in encryption, while the simulators use~\cref{lem:hiding-terminal} and the conditional uniformity from~\cref{lem:labels}.

	For the receiver's message $Q$, the path of $1$ agrees with the path in the original public key up to the last layer and ends at the chosen target. Indeed, by~\cref{lem:keys}, the key satisfies $\pk_i(v_{i-1})=v_i$ with $v_0=v_{\pathlen}=1$, so $Q_i(v_{i-1})=v_i$ for $i<\pathlen$ and $Q_{\pathlen}(v_{\pathlen-1})=\tau_b(1)=b$. Hence, each interior label occurs twice along the path $(0,v_0),\ldots,(\pathlen-1,v_{\pathlen-1}),(\pathlen,b)$, so the \XOR{} of its edge differences is $r_s\xor r_{\pathlen,b}=r_{\pathlen,b}$. This cancels the mask in $z_b$ for every choice of vertex labels.

	The receiver generates a key and compares $b$ with constants $j\in[\permwidth]$, then uses multiplexers to postcompose with $\tau_b$. For each bit, it looks up $z_b$ and the $\pathlen$ path differences and takes the parity of these $\pathlen+1$ bits in constant depth and polynomial size by~\cref{lem:block-parity} with $B=B_0$. On the other hand, the sender applies the validity check of~\cref{sec:permutation-circuits} to each layer and uses the constant-depth, polynomial-size lookups from~\cref{sec:permutation-circuits} and \XOR{} for encryption. In total, for $\il$-bit messages, the sender uses $\il((\pathlen+1)\permwidth-1)$ random bits and sends $\ol=\il(\pathlen\permwidth+m)$ bits.

	The sender's view is $(\vec{M},r_S,Q)$, with coins $r_S$ independent of $Q$ under every strategy. Now, fix a randomised \ACzero{} distinguisher $\Distinguisher$ on views and choices $b_0,b_1\in[m]$. First, by~\cref{lem:fix-coins}, we fix the coins of $\Distinguisher$ and $r_S$ to obtain a deterministic distinguisher on $Q$ with $\vec{M}$ hardwired and advantage at least that of $\Distinguisher$. Next, for each choice $b\in\{b_0,b_1\}$, we apply the bijection of~\cref{lem:hiding-terminal} to the public key. Then, by~\cref{lem:keys}, the first message is within distance $\eta$ of $\targetdist{b}$. In addition, we compare $\targetdist{b_0}$ and $\targetdist{b_1}$ to $\uniformdist$ by~\cref{lem:hiding-terminal}. Putting these together, the triangle inequality bounds the advantage by the negligible quantity $2\eta+2\delta$ for sufficiently large $\secparam$, proving~\cref{thm:ot-a} of~\cref{thm:oblivious-transfer}.

	The simulator $\Simulator_S(\unary{\secparam},\vec{M})$ runs $\OTChoose(\unary{\secparam},1)$ to obtain $Q$ for a fixed choice and samples independent coins $r_S$. It returns $(\vec{M},r_S,Q)$, and receiver privacy bounds the advantage of every randomised \ACzero{} distinguisher between real and simulated views.

	For an invalid first message $Q$, the sender returns a fixed string independent of its input, so take $J(Q)=\emptyset$. By contrast, for valid $Q$, write $P=Q_{\pathlen}\cdots Q_1$ and let $J(Q)=\{P(1)\}\cap[m]$ index any target on the path of $1$. By~\cref{lem:labels}, at each bit position the differences $c$ are uniform and $r_{\pathlen,P(1)}$ is determined by $c$. Moreover, given $c$, labels $r_{\pathlen,j}$ with $j\ne P(1)$ are independent and uniform. Thus, $z_j=M_j\xor r_{\pathlen,j}$ depends on $M_j$ and $c$ for $j\in J(Q)$, and $z_j$ for $j\in[m]\setminus J(Q)$ are independent uniform bits given $c$. In other words, the dependence of the reply $(c,z)$ on $\vec{M}$ is confined to the coordinates indexed by $J(Q)$. Likewise, independent bit positions give the same conclusion at length $\il$ with the same $J(Q)$, proving~\cref{thm:ot-b} of~\cref{thm:oblivious-transfer}.

	For an honest receiver, the product sends $1$ to $b$, so $J(Q)=\{b\}$ for all coins. With this in hand, simulator $\Simulator_R(\unary{\secparam},b,M_b)$ samples $r_R$ to compute $Q$, then samples a reply to $Q$ with $M_b$ in position $b$ and zeros elsewhere. It outputs $(b,r_R,\ct)$ using the honest circuits and parallel equality checks to place $M_b$, so it is an \ACzero{} family. As a result, sender privacy makes the reply distributions agree for each choice of receiver coins and so gives identical view distributions.
\end{proof}

Aiello, Ishai, and Reingold~\cite{EC:AieIshRei01} and Naor and Pinkas~\cite{SODA:NaoPin01} give this game-based notion of two-message oblivious transfer with statistical sender privacy against malicious parties. By comparison, our protocol gives perfect sender privacy and receiver privacy against \ACzero{} distinguishers. Alternatively, the generic protocol from~\cref{thm:lossy} sends an injective key in position $b$ and lossy keys elsewhere, satisfying~\cref{def:oblivious-transfer} and the analogue of~\cref{thm:ot-a}. However, it uses $m$ keys to our one and fails~\cref{thm:ot-b} because a receiver that sends $m$ injective keys learns all $m$ messages.

\subsection{Two-Party Computation of \texorpdfstring{$\NC^0$}{NC0} Functions}\label{sec:2pc}

Kilian~\cite{STOC:Kilian88} proved that oblivious transfer is complete for secure two-party computation, and Goldreich, Micali, and Wigderson~\cite{STOC:GolMicWig87} evaluate circuits gate by gate, using one transfer per \AND{} gate~\cite{STOC:GolMicWig87,Goldreich04}. The round count grows with depth, so we use constant-depth, fan-in-two circuits in \ACzero{} to compute $\NC^0$ functions, each output depending on constantly many inputs. Throughout, we use Goldreich's semi-honest definition~\cite{Goldreich04} with \ACzero{} parties, simulators and distinguishers.

\begin{definition}[Semi-Honest Two-Party Computation~\cite{Goldreich04}]\label{def:2pc}
	Let $f=(f_{\secparam})$ be a family of functions $f_{\secparam}\colon\bits^{\il_1}\times\bits^{\il_2}\to\bits^{\il_3}$ with polynomially bounded lengths. A protocol for $f$ has two parties $P_1$ and $P_2$ with inputs $x_1$ and $x_2$ and runs for a constant number of rounds, where in each round both parties may send a message. The next-message and output functions of both parties are randomised \ACzero{} families. For $j\in\{1,2\}$, the view $\View_j$ of $P_j$ consists of $x_j$, the coins of $P_j$, and the messages that $P_j$ receives.

	\subparhead{Perfect Correctness} For every $\secparam$, every input pair, and all coins, both parties output $f_{\secparam}(x_1,x_2)$.

	\subparhead{Semi-Honest Security} For each $j\in\{1,2\}$, there is a randomised nonuniform \ACzero{} simulator $\Simulator_j$ such that, for every randomised nonuniform \ACzero{} distinguisher $\Distinguisher$ and every sequence of input pairs, the acceptance probabilities of $\Distinguisher$ on $\View_j$ and on $\Simulator_j(\unary{\secparam},x_j,f_{\secparam}(x_1,x_2))$ differ by at most $\negl(\secparam)$.
\end{definition}

Let $\Gamma_{\secparam}$ have polynomial size and depth at most a constant $d$ and compute $f_{\secparam}$. Its layers consist of fan-in-two \XOR{} and \AND{} gates and \NOT{} gates. In the protocol, the parties keep an \XOR{}-sharing $(a_e,b_e)$ of each wire value, with $P_1$ holding $a_e$ and $P_2$ holding $b_e$. Moreover, the oblivious transfers use $m=4$, requiring $\permwidth\ge4$, which holds for $\secparam\ge2$. For $\secparam=1$, the parties exchange their inputs, which affects no asymptotic statement.
\begin{itemize}
	\item \textsc{Input Sharing.} Party $P_1$ samples a uniform $\rho_1\in\bits^{\il_1}$ and sends $\rho_1$ to $P_2$ to share its input. Its own shares are $x_1\xor\rho_1$ on the wires of $x_1$, while $P_2$ uses $\rho_1$. Party $P_2$ shares $x_2$ in the same way with a uniform $\rho_2$.
	\item \textsc{Local Gates.} For an \XOR{} gate with input wires $u$ and $v$, each party takes the \XOR{} of its two shares, and for a \NOT{} gate, $P_1$ flips its share.
	\item \textsc{And Gates.} For an \AND{} gate $g$ with input wires $u$ and $v$, party $P_1$ samples a uniform bit $s_g$ to mask its messages. Party $P_1$ acts as the sender in the oblivious transfer of~\cref{thm:oblivious-transfer} with $m=4$ and one-bit messages $M_{\beta}=s_g\xor(a_u\xor\beta_1)(a_v\xor\beta_2)$ for $\beta=(\beta_1,\beta_2)\in\bits^2$, identified with $[4]$. Party $P_2$ acts as the receiver and uses its two input shares $(b_u,b_v)$ as its choice. For the output shares, $P_1$ keeps $s_g$ and $P_2$ uses the recovered message. The parties run the oblivious transfers for all \AND{} gates in each layer in parallel.
	\item \textsc{Output.} The parties exchange their shares of the output wires, and each outputs the \XOR{} of the two shares.
\end{itemize}

\begin{theorem}[Two-Party Computation of $\NC^0$ Functions]\label{thm:2pc}
	For every family $f$ computed by circuits of polynomial size and constant depth with gates of fan-in at most two, the protocol is a perfectly correct protocol for $f$ in the sense of~\cref{def:2pc}, with at most $2d+2$ rounds. The protocol is semi-honest secure with no computational assumption, and we simulate the view of $P_2$ perfectly. For all sufficiently large $\secparam$, the simulation of the view of $P_1$ has error at most $s_{\secparam}\varepsilon'_{\secparam}$, where $s_{\secparam}$ is the number of \AND{} gates of $\Gamma_{\secparam}$ and $\varepsilon'_{\secparam}=2\eta+2\delta$ is the bound for one oblivious transfer.
\end{theorem}

\begin{proof}
	Each oblivious transfer gives correct shares and uses a fresh mask to keep the recovered message uniform for $P_2$. Since $P_1$ chooses the mask for each message $P_2$ recovers, we simulate that view perfectly. Besides $\rho_2$ and output shares, $P_1$ receives first messages that hide the choices of $P_2$ by~\cref{thm:oblivious-transfer}.

	We show by induction over the circuit layers that $a_e\xor b_e$ is the value on $e$ for every wire. Input sharing establishes the invariant, and each party's local gates preserve it. At an \AND{} gate, perfect transfer correctness gives $b_g=M_{(b_u,b_v)}=s_g\xor(a_u\xor b_u)(a_v\xor b_v)$, so $a_g\xor b_g$ is the product of the values on $u$ and $v$.

	In each of $d$ layers, the parties perform constantly many \XOR{} operations per gate and run~\cref{thm:oblivious-transfer} with $m=4\le\permwidth$ in parallel. Since $d$ is constant, the next-message and output functions are \ACzero{} families. In addition, input sharing and output exchange take one round each, and a layer of \AND{} gates takes two, for at most $2d+2$ rounds.

	For party $P_2$, simulator $\Simulator_2(\unary{\secparam},x_2,y)$ samples coins for $P_2$ and a uniform $\rho_1$ and runs $P_2$ layer by layer. Then, at each \AND{} gate $g$ it computes $P_2$'s message $Q_g$ and choice $c_g=(b_u,b_v)$ from the current view. It samples a reply to $Q_g$ using a message vector with a fresh uniform bit in position $c_g$ and zeros elsewhere. Finally, it sets the output shares of $P_1$ to the \XOR{} of $y$ and the output shares of $P_2$. Also, the honest circuits and \XOR{} operations keep $\Simulator_2$ an \ACzero{} family.

	Before any gate is evaluated, $\rho_1$ is uniform and independent of $x_1$ in both the real execution and the simulation. Next, conditioned on the view of $P_2$ before gate $g$, the message $M_{c_g}=s_g\xor(a_u\xor b_u)(a_v\xor b_v)$ is a uniform bit, because $s_g$ is a fresh bit of $P_1$. Since $J(Q_g)=\{c_g\}$, the reply to the honest message $Q_g$ depends on the four messages only through $M_{c_g}$ by~\cref{thm:oblivious-transfer}. Thus, the reply has the same conditional distribution as in the simulation, and correctness determines the output shares of $P_1$. By induction over the gates, the real and the simulated views of $P_2$ are identically distributed.

	For party $P_1$, simulator $\Simulator_1(\unary{\secparam},x_1,y)$ samples coins for $P_1$ and uniform received shares $\rho_2$. It uses $Q_g\sample\OTChoose(\unary{\secparam},1)$ for each \AND{} gate $g$ and sets the output shares of $P_2$ to the \XOR{} of $y$ and the output shares of $P_1$, all in an \ACzero{} family. The real first messages use choices $c_g$ of $P_2$, and the simulation uses choice $1$. In both cases, correctness gives the same output shares of $P_2$, so we compare the first messages.

	Order the \AND{} gates $g_1,\ldots,g_{s_{\secparam}}$ by layer and let $\Hyb_j$ use simulated first messages for $g_1,\ldots,g_j$ and real messages afterwards. In all hybrids, set the shares of $P_2$ to $b_g=s_g\xor(a_u\xor b_u)(a_v\xor b_v)$. Then $\Hyb_0$ is the real view and $\Hyb_{s_{\secparam}}$ is the simulated view.

	To compare $\Hyb_{j-1}$ and $\Hyb_j$, we fix a distinguisher $\Distinguisher$ and use it to compare the first messages at one gate. Specifically, the new distinguisher samples all hybrid values except the first message of $g_j$ and runs $\Distinguisher$ on the resulting view with that message as input. Furthermore, the sampling coins determine the choice $c_{g_j}$ and are independent of the receiver's coins for the first message of $g_j$. First messages for $c_{g_j}$ give views from $\Hyb_{j-1}$, and first messages for choice $1$ give views from $\Hyb_j$. The gap averages over sampling coins, so by~\cref{lem:fix-coins} we fix those coins, and with them $c_{g_j}$, to obtain a deterministic \ACzero{} distinguisher with at least the original advantage.

	For each $\secparam$, we pick the index $j$ with the largest difference in acceptance probabilities between $\Hyb_{j-1}$ and $\Hyb_j$. The chosen distinguishers form a single \ACzero{} family whose constants are the same for every $j$. In particular, the family compares first messages for a fixed choice with first messages for choice $1$. Hence, by the proof of receiver privacy in~\cref{thm:oblivious-transfer}, the largest difference is at most $\varepsilon'_{\secparam}$ for large $\secparam$. Finally, when we sum over the $s_{\secparam}$ adjacent pairs of hybrids, we bound the total advantage by $s_{\secparam}(2\eta+2\delta)$, which is $2^{-\Omega((\log\secparam)^{B_0+1})}$ since $s_{\secparam}$ is polynomially bounded.
\end{proof}

Our protocol keeps the fan-in of \AND{} gates at two, because a gate of fan-in $q$ would need a transfer among $2^q$ messages, which gives a superpolynomial reply when $q=\omega(\log\secparam)$, or the parity of $q$ shares, which for $q=\secparam^{\Omega(1)}$ lies outside polynomial-size constant depth. More generally, whether every \ACzero{} function has secure two-party computation by \ACzero{} parties unconditionally against \ACzero{} adversaries remains open.

\subsection{The Incidence Scheme}\label{sec:incidence-encryption}

In the incidence scheme, the labels $\incmat\vec{u}$ have even parity on every copy, and as in~\cref{sec:pattern-hosts}, adding the unit vector at $s$ flips the parity of the copy $C$ through $s$. Therefore, a receiver who knows $C$ can decrypt by summing the ciphertext over $C$. For security we use~\cref{thm:component-parity} for connected bounded-degree patterns, including paths, cycles and bounded-degree expanders. To this end, we fix constants $B_0>0$ and $\maxdeg\ge2$ and a family of connected patterns $\pattern$ with $\patternsize=\ceil{(\log\secparam)^{B_0}}$ vertices and maximum degree at most $\maxdeg$. The host has root colour $v_0$, root $s=(v_0,1)$ and width $\hostwidth=\secparam$. We can hardwire $\pattern$ in nonuniform circuits and use uniform circuits for paths or cycles.

For edge $vw$ of $\pattern$ and point $x\in[\hostwidth]$, name the host edge from $(v,x)$ to $(w,\pi_{vw}(x))$ by $(vw,x)$. The names $E$ are independent of the key, and the one-bit ciphertext uses one bit per host vertex, for $\patternsize\hostwidth$ bits. In addition, the secret key lists one vertex of the root copy $C$ per colour using lookups in the sampled permutations. In~\cref{fig:incidence-pke}, we give four algorithms for $\msg\in\bits^{\il}$, with independent coins per bit under the same key.

\begin{figure}[!htb]
	\centering
	\begin{proofbox}
		\begin{minipage}[t]{0.49\linewidth}
			{\noindent\footnotesize\pctitle{$\IPKEKeyGen(\unary{\secparam})$}\par}\smallskip
			\begin{codelines}[1]
				\item \pcfor $v\in V(\pattern)$ \pcdo $\sigma_v\sample\PermSampler([\hostwidth])$
				\item \pcfor $vw\in E(\pattern)$ \pcdo $\pi_{vw}\gets\sigma_w\circ\sigma_v^{-1}$
				\item $\vec{u}\sample\FF_2^{E}$, \quad $\vec{b}\gets\incmat\vec{u}+\vec{e}_s$
				\item $p\gets\sigma_{v_0}^{-1}(1)$
				\item \pcfor $v\in V(\pattern)$ \pcdo $x_v\gets\sigma_v(p)$
				\item \pcreturn $(\pk,\sk)\gets((\pi,\vec{b}),\vec{x})$
			\end{codelines}
			\smallskip
			{\noindent\footnotesize\pctitle{$\IPKELossyKeyGen(\unary{\secparam})$}\par}\smallskip
			\begin{codelines}
				\item \pcfor $v\in V(\pattern)$ \pcdo $\sigma_v\sample\PermSampler([\hostwidth])$
				\item \pcfor $vw\in E(\pattern)$ \pcdo $\pi_{vw}\gets\sigma_w\circ\sigma_v^{-1}$
				\item $\vec{u}\sample\FF_2^{E}$, \quad $\vec{b}\gets\incmat\vec{u}$
				\item \pcreturn $\pk\gets(\pi,\vec{b})$
			\end{codelines}
		\end{minipage}\hfill
		\begin{minipage}[t]{0.49\linewidth}
			{\noindent\footnotesize\pctitle{$\IPKEEnc((\pi,\vec{b}),\msg)$}\par}\smallskip
			\begin{codelines}
				\item \pcfor $i\in[\il]$ \pcdo \codelinesplus
				\item $\vec{r}_i\sample\FF_2^{E}$
				\item $\vec{c}_i\gets\incmat\vec{r}_i+\msg_i\vec{b}$ \codelinesminus
				\item \pcreturn $\ct\gets(\vec{c}_1,\ldots,\vec{c}_{\il})$
			\end{codelines}
			\smallskip
			{\noindent\footnotesize\pctitle{$\IPKEDec(\vec{x},\ct)$}\par}\smallskip
			\begin{codelines}
				\item \pcfor $i\in[\il]$ \pcdo $\msg_i\gets\bigoplus_{v\in V(\pattern)}(\vec{c}_i)_{(v,x_v)}$
				\item \pcreturn $\msg$
			\end{codelines}
		\end{minipage}
	\end{proofbox}
	\caption{The incidence scheme for messages $\msg\in\bits^{\il}$. The public key is a pattern host, given by its matchings $\pi_{vw}$, together with vertex labels $\vec{b}$ that sum to one on the copy $C$ of the root $s=(v_0,1)$ and to zero on every other copy, or to zero on every copy for a lossy key. The secret key lists the vertices $(v,x_v)$ of $C$, and a ciphertext of a bit $\msg_i$ is a uniform vector of the image of $\incmat$ plus $\msg_i\vec{b}$. The matrix $\incmat$ is the incidence matrix of the host that the matchings describe.}
	\label{fig:incidence-pke}
\end{figure}

In key generation, copy $p$ meets colour $v$ at $(v,\sigma_v(p))$, so the root copy has index $p=\sigma_{v_0}^{-1}(1)$. For messages of length $\il$, encryption uses $\il\abs{E(\pattern)}\hostwidth$ random bits and outputs $\ol=\il\patternsize\hostwidth$. Similarly, the public key has $\abs{E(\pattern)}$ lists of binary images and $\patternsize\hostwidth$ label bits, and the secret key has $\patternsize\ceil{\log\hostwidth}$ bits. Furthermore, the secret copy indicator is orthogonal to each incidence column, so parity on the copy recovers the message bit. With bounded pattern degree, we compute labels at constant depth and polynomial size.

\begin{lemma}[Correctness and Efficiency]\label{lem:incidence-correctness}
	The scheme of~\cref{fig:incidence-pke} is perfectly correct, and circuits of constant depth and polynomial size compute its four algorithms.
\end{lemma}

\begin{proof}
	The corrected sampler of~\cref{sec:permutation-circuits} always outputs permutations, so every public key describes a pattern host $G$ whose copies are its connected components. In particular, the secret key lists the copy $C$ of index $p=\sigma_{v_0}^{-1}(1)$, which contains $(v_0,\sigma_{v_0}(p))=s$. Now, by~\cref{lem:incidence-image}, the indicator vector $\vec{1}_C$ lies in the kernel of $\incmat^\top$, so $\vec{1}_C^\top\incmat=0$. Since the copy contains the root, we also have $\vec{1}_C^\top\vec{e}_s=1$. Hence, for every output of key generation, all coins and every $i\in[\il]$, we have
	\[
		\vec{1}_C^\top\vec{c}_i
		=\vec{1}_C^\top\incmat\vec{r}_i+\msg_i\seq{\vec{1}_C^\top\incmat\vec{u}+\vec{1}_C^\top\vec{e}_s}
		=\msg_i,
	\]
	and the left-hand side is the sum that decryption computes.

	To compute $\incmat\vec{r}$ at $(w,y)$, we take the \XOR{} of one bit per incident pattern edge, at most $\maxdeg$ edges at $w$. For edge $wv$, the edge at $(w,y)$ is $(wv,y)$ with bit $r_{(wv,y)}$. By contrast, for edge $vw$, the edge at $(w,y)$ is $(vw,\pi_{vw}^{-1}(y))$ and we compute its bit as $\bigvee_{x}\seq{\indicator{\pi_{vw}(x)=y}\wedge r_{(vw,x)}}$.

	Parity on at most $\maxdeg$ bits has constant size, so we compute $\incmat\vec{r}$ and $\incmat\vec{u}$ in constant depth and polynomial size. Similarly, key generation runs $\patternsize$ samplers, inversions and compositions from~\cref{sec:permutation-circuits} and $\patternsize+1$ lookups. In addition, decryption uses $\patternsize$ lookups and parity on $\patternsize\le2(\log\secparam)^{B_0}$ bits, using~\cref{lem:block-parity} with $B=B_0$ for constant depth and polynomial size at sufficiently large $\secparam$. For messages of length $\il$, encryption and decryption each run $\il$ copies in parallel.
\end{proof}

Under a lossy key, the labels lie in the image of $\incmat$, so adding them preserves uniformity there, while for every key, linearity in coins and messages makes sums of ciphertexts encrypt sums of messages.

\begin{lemma}[Lossiness and Homomorphism]\label{lem:incidence-lossy}
	For every message $\msg\in\bits^{\il}$ and every public key $\pk$ that $\IPKELossyKeyGen(\unary{\secparam})$ outputs, the ciphertext $\IPKEEnc(\pk,\msg)$ is uniform on $(\Image\incmat)^{\il}$, so encryptions of any two messages have the same distribution. For every public key and all $\msg,\msg'\in\bits^{\il}$, the coordinatewise \XOR{} of independent encryptions of $\msg$ and $\msg'$ has the distribution of an encryption of $\msg\xor\msg'$.
\end{lemma}

\begin{proof}
	For a lossy key, the labels are $\vec{b}=\incmat\vec{u}$ for key edge bits $\vec{u}$, so the ciphertext coordinate is $\vec{c}_i=\incmat\seq{\vec{r}_i+\msg_i\vec{u}}$. Now, for fixed $\vec{u}$, the vector $\vec{r}_i+\msg_i\vec{u}$ is uniform on $\FF_2^E$. Moreover, a linear map sends uniform inputs to uniform points in its image, so $\vec{c}_i$ is uniform on the image of $\incmat$, independently per coordinate. Adding two ciphertext coordinates gives $\incmat\seq{\vec{r}_i+\vec{r}'_i}+(\msg_i\xor\msg'_i)\vec{b}$, where $\vec{r}_i+\vec{r}'_i$ is uniform on $\FF_2^E$ independently over $i$.
\end{proof}

We use $\eta_I\cqq\patternsize2^{-\hostwidth}$ to bound the statistical distance in either case when we replace the permutation samplers by uniform draws to obtain $\componentdist{1}$ and $\componentdist{0}$ of~\cref{sec:pattern-hosts}.

\begin{lemma}[Sampling Error]\label{lem:incidence-keys}
	The public key of $\IPKEKeyGen(\unary{\secparam})$ has statistical distance at most $\eta_I$ from $\componentdist{1}$, and the public key of $\IPKELossyKeyGen(\unary{\secparam})$ has statistical distance at most $\eta_I$ from $\componentdist{0}$.
\end{lemma}

\begin{proof}
	The public key is a deterministic function of $\sigma_v$ and edge bits $\vec{u}$, so we compare the permutation samples before forming the key. Recall that independent uniform permutations give a uniform host with labels $\vec{b}=\incmat\vec{u}+j\vec{e}_s$ for $j=1$ or $j=0$ as in~\cref{sec:pattern-hosts}, giving key distribution $\componentdist{j}$.

	By~\cref{fact:permutation-sampler}, each of $\patternsize$ samplers is within distance $2^{-\hostwidth}$ of uniform permutations, and replacing invalid outputs by the identity preserves the bound. Then, subadditivity bounds the joint distance by $\patternsize2^{-\hostwidth}$, and the data-processing inequality carries this bound to the key.
\end{proof}

As in the proof of~\cref{thm:encryption}, we switch key distributions, using~\cref{thm:component-parity} in place of~\cref{thm:permutation-indistinguishability}. Again, a randomised \ACzero{} family of depth at most $d$ and size at most $a\secparam^a$ has at most $\hostwidth^{a+1}$ gates for sufficiently large $\secparam$ since $\hostwidth=\secparam$. Next, set $\delta_I\cqq\hostwidth^{-c\patternsize}$ with $c=c(a+1,d,\maxdeg)$ from~\cref{thm:component-parity}. The family determines $\delta_I$, and each bound is $2^{-\Omega((\log\secparam)^{B_0+1})}$.

\begin{proof}[Proof of~\cref{thm:incidence-encryption}]
	By~\cref{lem:incidence-correctness} we have perfect correctness and \ACzero{} algorithms, and by~\cref{lem:incidence-lossy} we have perfect lossiness and \XOR{} homomorphism. Since $\patternsize\to\infty$ and $\patternsize=\hostwidth^{o(1)}$, we use~\cref{thm:component-parity} to bound both the adversary's advantage and the acceptance gap between key distributions.

	Fix the randomised \ACzero{} adversary stages $\advA_1$ and $\advA_2$. Now, for $\beta\in\bits$, let $T_\beta$ compute $(\msg_0,\msg_1,\StateVar)\sample\advA_1(\pk)$ on $\pk$, sample $\ct\sample\IPKEEnc(\pk,\msg_\beta)$ and return $\advA_2(\StateVar,\ct)$ using independent coins for each call. As before, the sums of depths and sizes make $(T_\beta)$ a randomised \ACzero{} family on key matchings and labels, for which we take $\delta_I$.

	We write $\mathcal{K}_1$ and $\mathcal{K}_0$ for the public-key distributions of $\IPKEKeyGen$ and $\IPKELossyKeyGen$, respectively. As in the proof of~\cref{thm:encryption}, the challenge bit is uniform and independent of the rest, so
	\[
		\abs{\Prob[b'=b]-\tfrac12}=\tfrac12\abs{T_1(\mathcal{K}_1)-T_0(\mathcal{K}_1)}.
	\]
	Next, for each $\beta$, $T_\beta(\mathcal{K}_1)$ is within $\eta_I$ of $T_\beta(\componentdist{1})$ by~\cref{lem:incidence-keys} and the data-processing inequality, and by~\cref{thm:component-parity} the latter probability is within $\delta_I$ of $T_\beta(\componentdist{0})$ for sufficiently large $\secparam$. Moreover, under $\componentdist{0}$, labels lie in the image of $\incmat$ by~\cref{lem:incidence-image}, so by~\cref{lem:incidence-lossy} both messages from $\advA_1$ give the same ciphertext distribution independently of the coins of $\advA_2$. Thus, $T_1(\componentdist{0})=T_0(\componentdist{0})$ and the triangle inequality gives
	\[
		\abs{\Prob[b'=b]-\tfrac12}\le\tfrac12\seq{2\eta_I+2\delta_I}=\eta_I+\delta_I.
	\]

	For key indistinguishability, fix a randomised \ACzero{} family $\Distinguisher$ and take $\delta_I$ for it. Then, by~\cref{lem:incidence-keys} and~\cref{thm:component-parity}, acceptance probabilities $p_1=\Distinguisher(\mathcal{K}_1)$ and $p_0=\Distinguisher(\mathcal{K}_0)$ satisfy $\abs{p_1-p_0}\le\eta_I+\delta_I+\eta_I=2\eta_I+\delta_I$ for sufficiently large $\secparam$. In addition, both bounds are $2^{-\Omega((\log\secparam)^{B_0+1})}$ since $\eta_I=\patternsize2^{-\secparam}$ and $\delta_I=2^{-c\patternsize\log\secparam}$ with $\patternsize\ge(\log\secparam)^{B_0}$. Besides that, whole-message lossiness covers every polynomial message length without a hybrid over bits.
\end{proof}

In the path scheme, decryption follows a path of $\pathlen$ edges, while in the incidence scheme, linear decryption needs every vertex of the secret copy.

\begin{lemma}[Linear Decryption Needs the Whole Copy]\label{lem:linear-decoder}
	Fix an injective public key $(G,\vec{b})$ with secret copy $C$ and a vector $\vec{y}\in\FF_2^{V(G)}$. If $\vec{y}^\top\seq{\incmat\vec{r}+\msg\vec{b}}=\msg$ for all $\vec{r}\in\FF_2^E$ and $\msg\in\bits$, then $\vec{y}$ equals one on every vertex of $C$, so $\vec{y}$ has at least $\patternsize$ ones, and the indicator vector $\vec{y}=\vec{1}_C$ of the secret copy satisfies the hypothesis.
\end{lemma}

\begin{proof}
	For $\msg=0$, the hypothesis gives $\vec{y}^\top\incmat\vec{r}=0$ for every $\vec{r}$, so $\incmat^\top\vec{y}=0$. Thus, by~\cref{lem:incidence-image}, the vector $\vec{y}$ is constant on every connected component of $G$. Next, for $\msg=1$ and $\vec{r}=0$, the hypothesis gives $1=\vec{y}^\top\vec{b}=\vec{y}^\top\incmat\vec{u}+y_s=y_s$, where $\vec{y}^\top\incmat=0$. Hence, $\vec{y}$ is one on the component $C$ of $s$, which has $\patternsize$ vertices. Finally, the vector $\vec{1}_C$ satisfies the hypothesis by the computation in the proof of~\cref{lem:incidence-correctness}.
\end{proof}

A short path inside $C$ cannot serve as a linear decryption witness in the incidence scheme, where we use~\cref{thm:component-parity} against \ACzero{} distinguishers. Moreover, lossy ciphertexts are uniform on the image of $\incmat$, a subspace of codimension $\hostwidth$, so for this scheme we claim lossiness and \INDCPA{} security only, while pseudorandom ciphertexts, key privacy, oblivious key generation and oblivious transfer stay open. Indeed, a parity test separates incidence ciphertexts from uniform strings since each column of $\incmat$ has two ones, so under an injective key the sum of the bits of $\vec{c}_i$ equals $\msg_i$. No \ACzero{} circuit computes this sum, and whether the ciphertexts are pseudorandom against \ACzero{} remains open.

%% file: sections/lower-bounds.tex
\section{Lower Bounds}\label{sec:lower-bounds}

We use $\hostwidth$ for the initial width and $\hardparam$ for the number of bits whose parity determines the answer. For paths, we take $\hostwidth=\permwidth$ and $\hardparam=\pathlen$ with degree bound $\maxdeg=2$, while for labelled hosts we take $\hardparam=\patternsize$ and keep the given degree bound $\maxdeg$. Intuitively, once we fix whole copies, we complete the free vertices so that each query tests at most one of the $\hardparam$ bits. These bits determine matchings between marked pairs or labels on the specified copy. As a result, trees with fewer than $\hardparam$ queries per branch have zero advantage between the two parities, and we bound the probability of failing to obtain such a tree by $\hostwidth^{-\Omega(\hardparam)}$. Thus, the proof has four steps, in which we define whole-copy restrictions and sample them by marking copies of a uniform host, show that shallow trees have no advantage, count the restrictions that leave many disjoint terms undetermined, and combine these counts over the depths of the circuit.

As in the multi-switching lemmas of Impagliazzo, Matthews, and Paturi~\cite{SODA:ImpMatPat12} and of H{\aa}stad~\cite{SICOMP:Hastad14b}, we use a common tree at each depth and a constant-height local tree per gate at each leaf. Beame, Impagliazzo, and Pitassi~\cite{CC:BeaImpPit98} count restrictions that retain terms for small-distance connectivity. Here, we count whole-copy restrictions and group terms so that the formula index contributes one factor per group. In addition, we use the hosts and queries of~\cref{sec:pattern-hosts} and push negations in the \ACzero{} circuit to the inputs as there, at the same depth and with at most twice as many gates above the inputs. Finally, after we fix the coins by~\cref{lem:fix-coins}, we call the deterministic circuit $A$ and absorb the factor of two into the size exponent $a$.

\subsection{Restricting Whole Copies}\label{sec:restrictions}

We leave equally many vertices free in each colour to complete them with whole copies, and fix all answers at the other vertices, including labels.

\begin{definition}[Whole-Copy Restriction]\label{def:restriction}
	For a host of width $W$, we sample a restriction $\restr$ to width $W'\le W$ by choosing in each colour $v$ an independent uniform $W'$-set $S_v$ of vertices to keep free. The other vertices are partitioned uniformly into $W-W'$ copies of $\pattern$, with one vertex of each colour in every copy and all the pattern edges present. We fix these copies and, in a labelled host, give each fixed copy an independent uniform even label string.

	To complete $\restr$, we partition the free vertices into $W'$ copies with one vertex of each colour and, when applicable, assign arbitrary labels to their vertices. Either parity is allowed on a free copy, and the resulting host has no edge from a free vertex to a fixed vertex.
\end{definition}

We successively restrict the free vertices to the widths in a deterministic sequence $\hostwidth=W_0>W_1>\cdots>W_T\ge2$ and call the composition a restriction from $\hostwidth$ to $W_T$. In the query model, a decision tree branches on the full answer to one query at each internal node. Its height is the largest number of queries on any of its branches. Furthermore, the tree computes $A$ under $\restr$ if it agrees with $A$ on every completion of $\restr$. In such a tree we skip queries whose answers $\restr$ already fixes.

We can mark a uniform subset of the copies of a uniform host to obtain independent free sets in each colour and describe their conditional completion.

\begin{lemma}[Equivalent Sampling]\label{lem:restriction-sampling}
	Let $G$ be a uniform host of width $\hostwidth$, with independent uniform even label strings if labels are present. We independently choose nested uniform subsets $P_T\subseteq\cdots\subseteq P_1$ of its copies, where $P_i$ has size $W_i$ and is uniform among the $W_i$-subsets of the preceding set, starting with all copies. When we erase the edges and labels on $P_T$ and fix the other copies, we obtain a restriction with the same distribution as when we iterate~\cref{def:restriction} along the widths. Conditional on the restriction, the free copies of $G$ form a uniform completion with independent uniform even labels.
\end{lemma}

\begin{proof}
	We represent the partition using independent uniform bijections $\sigma_v$ from indices to vertices of colour $v$. Moreover, every partition has $\hostwidth!$ representations because every naming determines $\sigma_v$ in each colour. Thus, the partition is uniform and a uniform index set marks a uniform set of copies.

	At width $W$, we choose a uniform $W'$-set $P$ independently of the bijections and leave $\sigma_v(P)$ free. Now, given $P$, independence and uniformity of the bijections make these sets independent uniform $W'$-subsets. In addition, given $P$ and the free sets, each $\sigma_v$ restricts to independent uniform bijections on $P$ and its complement. Hence, independence across colours makes the fixed and free partitions independent and uniform, with the same conditional distribution for every $P$.

	Likewise, independence of labels from the bijections and marking leaves independent uniform even labels on the free copies given the fixed labels. We repeat the argument within the free part, keeping $P_i$ at width $W_i$, to obtain the restriction and conditional completion at width $W_T$.
\end{proof}

\subsection{Shallow Trees Have No Advantage}\label{sec:shallow-trees}

When the specified vertices stay free, the input distributions differ in the parity of $\hardparam$ bits, and a branch that leaves a bit unqueried has equal probability under both parities.

\begin{lemma}[Advantage Under a Restriction]\label{lem:shallow-trees}
	Let $\restr$ be a random restriction from $\hostwidth$ to $W_T$, and let $\pfail$ be the probability that no decision tree of height less than $\hardparam$ computes $A$ under $\restr$. In the path case, the gap satisfies
	\[
		\abs{\Prob_{\yesdist}[A=1]-\Prob_{\nodist}[A=1]}
		\le \left(\frac{\hostwidth}{W_T}\right)^2\pfail,
	\]
	and in the labelled case, it satisfies
	\[
		\abs{\Prob_{\componentdist{1}}[A=1]-\Prob_{\componentdist{0}}[A=1]}
		\le \frac{\hostwidth}{W_T}\pfail.
	\]
\end{lemma}

\begin{proof}
	In the path case, we condition on the event $\mathcal{S}$ that the two specified endpoints, $s=(0,1)$ and $t=(\pathlen,1)$, both stay free. Here, successive uniform subsets give a uniform final $W_T$-subset in each colour, and the endpoint colours have independent free sets, so $\Prob[\mathcal{S}]=(W_T/\hostwidth)^2$. By~\cref{sec:pattern-hosts}, the matchings of a uniform path host are uniform, and $\yesdist$ and $\nodist$ condition on whether $s$ and $t$ share a copy.

	Given $\restr$ on $\mathcal{S}$, we choose an ordered pair $(a_i,b_i)$ of distinct free vertices in each colour $i$, uniformly and independently subject to $a_0=s$ and $a_{\pathlen}=t$. Next, we draw $z\in\bits^{\pathlen}$ uniformly with the prescribed parity to choose the matching between each pair of consecutive colours. In detail, between colours $i-1$ and $i$, we match the pairs in order if $z_i=0$ and in reverse order if $z_i=1$, and match the remaining $W_T-2$ vertices by an independent uniform bijection at each boundary. In this way, each reversal switches the position of the path from $s$, so it reaches $t$ if $z$ has even parity and the other vertex of the last pair otherwise. Thus, $\fix(Q)=\indicator{\bigoplus_{i\in[\pathlen]}z_i=0}$ for the resulting tuple $Q$.

	For either parity, the action of $\relabelgroup$ preserves the uniform free sets and fixed copies, the event $\mathcal{S}$, the endpoint pair conditions and the uniform remaining matchings. Now, let $X$ be the resulting tuple and let $\sigma$ be independent and uniform on $\relabelgroup$. Then, invariance gives $\sigma\cdot X$ the distribution of $X$, and by~\cref{lem:relabel} it is uniform on the prescribed class. Thus, we obtain $\yesdist$ for even $z$ and $\nodist$ for odd $z$.

	Once we fix $\restr$ on $\mathcal{S}$, the pairs and the remaining matchings, the randomness lies in $z$, with pair queries across adjacent colours depending on the boundary bit $z_i$ and every other answer fixed. As a result, in a tree of height less than $\pathlen$ computing $A$ under $\restr$, leaf $\lambda$ constrains coordinates $I_\lambda$ with $\abs{I_\lambda}<\pathlen$. Next, we flip an unqueried coordinate outside $I_\lambda$ to pair the leaf's even and odd strings. Moreover, each parity has $2^{\pathlen-1}$ equally likely strings, so both parities give every leaf the same probability and $A$ the same acceptance probability. To proceed, we write $\FailEvent$ for the event that no such tree exists, so $\Prob[\FailEvent]=\pfail$. On the other hand, the gap on $\FailEvent$ is at most one, so the path gap is at most $\Prob[\FailEvent\mid \mathcal{S}]\le \pfail/\Prob[\mathcal{S}]=(\hostwidth/W_T)^2\pfail$.

	In the labelled case, we choose a uniform graph $G$ and mark copies as in~\cref{lem:restriction-sampling}, conditioning on the event $\mathcal{S}_s$ that copy $C$ through $s=(v_0,1)$ stays free. Now, given $G$, the marked copies form a uniform $W_T$-subset, so retaining $C$ has probability $\Prob[\mathcal{S}_s\mid G]=W_T/\hostwidth$. Thus, $\Prob[\mathcal{S}_s]=W_T/\hostwidth$, and the graph stays uniform given $\mathcal{S}_s$.

	We give copies outside $C$ independent uniform even strings and draw a uniform string of parity $j$ for $C$, independently of the marking given $G$. By~\cref{lem:incidence-image}, the host has distribution $\componentdist{j}$ with labels $\incmat u+j e_s$ for uniform edge bits $u$, before and after conditioning on $\mathcal{S}_s$. Moreover, on $\mathcal{S}_s$, the fixed labels are even strings and we obtain the restriction distribution in~\cref{lem:restriction-sampling} conditional on $\mathcal{S}_s$. In addition, the free graph is uniform given the restriction since $\mathcal{S}_s$ holds whenever $s$ is free. With this in hand, we average acceptance under $\componentdist{j}$ over restrictions on $\mathcal{S}_s$ and their completions.

	Once we fix the restriction, the completion graph and labels outside $C$, parity affects the answers to label queries in $C$ and leaves all other answers unchanged. As before, in a tree of height less than $\patternsize$, each reachable leaf $\lambda$ prescribes labels on $I_\lambda$ with $\abs{I_\lambda}<\patternsize$. Hence, flipping a label outside $I_\lambda$ pairs the parities, so $2^{\patternsize-\abs{I_\lambda}-1}$ of the $2^{\patternsize-1}$ strings of each parity reach $\lambda$ with probability $2^{-\abs{I_\lambda}}$. Thus, the gap is zero when such a tree computes $A$ and at most one otherwise. Finally, averaging conditional on $\mathcal{S}_s$ bounds it by $\pfail/\Prob[\mathcal{S}_s]=(\hostwidth/W_T)\pfail$.
\end{proof}

\subsection{Packing Disjoint Terms}\label{sec:packing}

We express gates as disjunctions of short conjunctions of query answers and count restrictions that leave many conjunctions undetermined on disjoint sets of vertices. An atom asserts either that an edge $\{x,y\}$ between specified vertices of adjacent colours is present or that a specified vertex carries a specified label. A term is a conjunction of atoms, and a disjunctive normal form of width $r$, or $r$-DNF, is a disjunction of terms with at most $r$ atoms each. A term is consistent if it holds on some host of the current width with some labels, and we discard inconsistent terms whenever we form a DNF. In a consistent term, each connected piece of edge atoms lies in one copy and meets each colour at most once.

Under a restriction, an edge atom is true if its endpoints lie in the same fixed copy, false if they lie in different fixed copies or if one endpoint is free and the other fixed, and undetermined if both endpoints are free. Similarly, label atoms are evaluated at fixed vertices and stay undetermined at free vertices. Next, we discard each term with a false atom and delete the true atoms from every other term, which leaves its residual term on the endpoints of its edge atoms and the vertices of its label atoms. In particular, a DNF with an empty residual term is already true under the restriction, so we set it aside. To bound the chance that many residual terms remain on disjoint vertices, we complete the restriction and encode the free copies that such terms meet, with one formula index per group.

\begin{lemma}[Packing Disjoint Terms]\label{lem:packing}
	Let $r\ge1$ and let $\mathcal F$ be a family of at most $W^\alpha$ $r$-DNFs at width $W$, where $r<\patternsize$ if the host carries labels. For integers $g,\ell\ge1$ with $2rg\ell\le W'$, consider the event under a random restriction from $W$ to $W'$ that we can choose $\ell$ groups of $g$ nonempty residual terms each. Each group comes from one DNF that we have not set aside, which may contribute more than one group, and all $g\ell$ terms are pairwise vertex-disjoint. The probability of this event is at most
	\[
		\left(\frac{r2^r W^{\alpha/g} {W'}^{2r+1}}{W}\right)^{g\ell}.
	\]
\end{lemma}

\begin{proof}
	For each restriction in the packing event, fix a packing of $u=g\ell$ residual terms and their original terms, and let $p$ be the event's probability. Next, we complete the free part uniformly with independent uniform even labels when present. By~\cref{lem:restriction-sampling}, the completed host $G$ is uniform with independent uniform even labels and an independent uniform marked $W'$-subset of its $W$ copies. We call the pair good if it has a chosen packing, its terms hold in $G$ and each free copy meets at most one chosen residual term. Now, we bound the probability of this event $\mathcal{E}$ by prescribing vertex names for the terms.

	For the lower bound on good pairs, we name the free vertices of each colour by an independent uniform bijection with $[W']$, so vertices of the same name form one copy. Here, each chosen residual term splits into connected pieces of its edge atoms, with a singleton piece for each vertex of a label atom that lies on no edge atom. In total, the pieces contain at most $2ru\le W'$ vertices, so we can prescribe a distinct name for each piece. By consistency each piece meets each colour at most once, so no colour needs to use a name twice.

	In colour $v$, the prescriptions give distinct names to distinct vertices since the pieces partition vertex-disjoint terms. Hence, with $m_v$ prescriptions, the bijection meets them with probability $1/\left(W'(W'-1)\cdots(W'-m_v+1)\right)\ge {W'}^{-m_v}$ or with probability one if $m_v=0$. Over all colours, independence and $\sum_v m_v\le2ru$ give probability at least ${W'}^{-2ru}$ for all prescriptions.

	When the names agree, each piece lies in one free copy and distinct terms use disjoint copies, so the residual edge atoms hold and the fixed atoms already hold under $\restr$. Moreover, each free copy has at most one piece and at most $r<\patternsize$ label atoms. Its prescribed coordinates are independent uniform bits since fewer than $\patternsize$ coordinates leave a bit to set the parity. Labels are independent across copies, so all prescribed label atoms hold with probability at least $2^{-ru}$ over at most $ru$ atoms. For unlabelled hosts the names suffice, so the factor $2^{-ru}$ still applies. Finally, we combine it with the probability of the name prescriptions to get
	\[
		\Prob[\mathcal{E}]\ge p\,{W'}^{-2ru}2^{-ru}.
	\]

	For the upper bound, fix the labelled completion $G$ so the free copies are a uniform $W'$-subset of the $W$ copies. In fixed DNF and term order, an encoding lists the $\ell$ group DNF indices (allowing repeats) and $u$ atom positions in $[r]$. As a result, there are at most $W^{\alpha\ell}$ index choices and $r^u$ position choices.

	To produce the positions, we start with an empty set $D$ of deleted copies and repeat the same rule $u$ times. At each step, we take the first original term among the listed DNFs that holds in $G$ and avoids $D$. It has no false atom under $\restr$ since $G$ completes $\restr$, and its DNF was not set aside, so its residual term is nonempty. Next, we add the position of an undetermined atom to the encoding and add its copy in $G$ to $D$. That copy is free since a present edge with free endpoints lies in one free copy and an undetermined label lies at a free vertex. Since the term avoids $D$, each step adds a new free copy.

	Each deletion removes at most one chosen term, since a vertex in a free copy belongs to the residual term and the good pair condition forbids that copy from meeting two such terms. It follows that after $m$ deletions at least $u-m$ chosen terms avoid $D$ and all hold in $G$, so we can take all $u$ steps.

	Given $G$ and the encoding, we find each term using $G$, $D$ and the formula indices, then find the deleted copy from the atom position. In this way, every encoding from a good pair specifies $u$ distinct copies that must be free. For a fixed set of copies this has probability
	\[
		\frac{\binom{W-u}{W'-u}}{\binom{W}{W'}}
		=\prod_{i=0}^{u-1}\frac{W'-i}{W-i}
		\le \left(\frac{W'}{W}\right)^u,
	\]
	since $W'\le W$ and $u\le W'$. Hence, a union bound over the encodings gives $\Prob[\mathcal{E}\mid G]\le W^{\alpha\ell}r^u(W'/W)^u$ for every $G$. To conclude, we average over $G$ and compare with the lower bound, using $\alpha\ell=(\alpha/g)u$ to get
	\[
		p\le W^{\alpha\ell}r^u2^{ru}{W'}^{2ru}\left(\frac{W'}{W}\right)^u
		=\left(\frac{r2^r W^{\alpha/g}{W'}^{2r+1}}{W}\right)^u.
	\]
\end{proof}

\subsection{Common and Local Decision Trees}\label{sec:common-trees}

At each common leaf, we keep a constant-height local tree per processed gate and use these trees to express the next gates as short DNFs. Specifically, when few disjoint groups remain after the restriction, we query their vertices in common, then query a few more vertices per formula to shorten the remaining terms. Finally, we obtain the circuit value by evaluating the local tree for the output gate.

\begin{lemma}[One Restriction Step]\label{lem:one-step}
	Let $K=2(\maxdeg+1)$, let $\mathcal F$ be a family of $r$-DNFs at width $W$, and let $\restr$ be a restriction to width $W'$ for which the packing event of~\cref{lem:packing} fails. There is a set of at most $Krg\ell$ common queries and, for each $\phi\in\mathcal F$, a set of at most $Krg$ further queries local to $\phi$, all at free vertices. For every sequence of answers to the common queries and the queries local to $\phi$, substitution gives an $(r-1)$-DNF $\phi'$ that agrees with $\phi$ on every completion consistent with the answers.
\end{lemma}

\begin{proof}
	Choose a maximal collection of vertex-disjoint groups of residual terms as in~\cref{lem:packing} and keep each set-aside DNF true. Hence, there are fewer than $\ell$ groups and $g\ell$ terms, with at most $2rg\ell$ vertices. Query every adjacent colour and, when present, the label, for at most $\maxdeg+1$ queries per vertex and $Krg\ell$ common queries.

	For a formula $\phi$ that we have not set aside, we take a maximal pairwise vertex-disjoint family of its nonempty residual terms avoiding the vertices of the common collection. This family has fewer than $g$ terms, since $g$ would give another group disjoint from the common collection. Its terms contain at most $2rg$ vertices, where we ask the same queries as before, for a total of at most $Krg$ local queries. By maximality, each residual term of $\phi$ meets either a vertex queried in common or a vertex queried locally.

	At each selected vertex, we queried every adjacent colour to decide all its edge atoms and, when present, queried the label to decide its label atoms. Thus, the answers either falsify a residual term or let us remove at least one of its atoms, giving an $(r-1)$-DNF once we discard inconsistent terms. Moreover, each substituted atom has the value used in the substitution on completions consistent with the answers, so the new formula agrees with the original there. For a formula already set aside, we retain the constant true without any local queries.
\end{proof}

Given the common answers, we retain the shortened formula $\phi'_\tau$ for every answer sequence $\tau$ local to $\phi$. Now, each free vertex query has at most $W'$ answers ($W'$ neighbours in one colour or two labels), so at most $W^\alpha$ formulas give at most $W^\alpha {W'}^{Krg}$ shortened formulas per common branch. We treat each formula as defined on the free host and use it on completions consistent with its branch. Moreover, we retain all local branches so that the next common queries and restriction are independent of answers, and apply the restriction across common branches. Throughout, we follow fixed answers and discard incompatible branches, including branches that join a free vertex to a fixed one. This can shorten the trees, and every completion still follows a consistent branch with correct substitutions.

At a common leaf, suppose each input of a gate at the next depth has a local tree of height at most $r$. Inputs are earlier gates, literals testing one query answer, or constants requiring no queries. For an \OR{} gate, we disjoin the accepting paths of its inputs, each a conjunction of at most $r$ atoms testing edges or labels. For an \AND{} gate, we disjoin the rejecting paths to compute the complement.

We apply~\cref{lem:one-step} with a fresh restriction at each decrease in width until the formulas are constant. Then, at a common leaf we ask local queries in step order, following the retained formulas for the answers. In the end, we return the resulting value for an \OR{} gate and its complement for an \AND{} gate. Also, the total local query bound is constant for constant term widths and group sizes, and earlier local trees shorten when restrictions fix answers. Since $A$ has at most $\hostwidth^a$ gates, that bound also applies to the number of new formulas at each depth.

\subsection{Depth Reduction under Whole-Copy Restrictions}\label{sec:whole-copy-proof}

At each step we round down a fixed power of the old width so that the family remains polynomial in the new width, and use the group count to control failure across preceding common branches. Specifically, for a family of size at most $W^\alpha$ and term width $r$, we choose the group size $g$, the new width $W'$ and the number $\ell$ of groups by
\[
	g=\ceil{4(\alpha+1)},\qquad W'=\floor{W^{1/(4(2r+1))}},\qquad
	\ell=\ceil{\xi\hardparam},
\]
where $\xi>0$ is a constant for the step and the first step uses $W=\hostwidth$, $\alpha=a$ and $r=1$. In the new width, the bound on the family size at each common branch is
\[
	W^\alpha {W'}^{Krg}\le {W'}^{8(2r+1)\alpha+Krg},
\]
since $W<(W'+1)^{4(2r+1)}\le {W'}^{8(2r+1)}$ for $W'\ge2$. Thus, the new size exponent and the local bound $Krg$ depend only on the old constants and $K$.

For sufficiently large $W$, we have $W'\ge W^{1/(8(2r+1))}$, so after a bounded number of steps the width is at least $\hostwidth^\beta$ for some constant $\beta>0$. The next depth then starts with at most $\hostwidth^a$ formulas, bounded by $W^{a/\beta}$. In addition, we take $r$ to be the maximum of one and the earlier local heights.

By induction over at most $d$ depths, the step count $T$, exponents $\alpha_i$, term widths $r_i$, group sizes $g_i$ and $K$ depend only on $a,d,\maxdeg$. The bounds include depths with no gates, so choose one $\mu>0$ depending only on $a,d,\maxdeg$ such that every width is at least $\hostwidth^\mu$ for sufficiently large $\hostwidth$, and these constants are independent of every $\xi_i$.

For each fixed positive $\xi_i$, we have $2rg\ell\le W'$ at its step for all sufficiently large $\hostwidth$, since $\hardparam=\hostwidth^{o(1)}$ and $W'\ge\hostwidth^\mu$. Moreover, in labelled hosts we have $r<\patternsize$ since $\patternsize=\hardparam$ tends to infinity. Since $\alpha/g\le1/4$ and ${W'}^{2r+1}\le W^{1/4}$, the base in~\cref{lem:packing} is at most $r2^r W^{-1/2}\le W^{-1/3}$ for all sufficiently large $\hostwidth$. For a fixed family, we then bound the packing probability at step $i$ by
\[
	W^{-g_i\ell/3}\le\hostwidth^{-\mu g_i\xi_i\hardparam/3}
	=\hostwidth^{-c_i\xi_i\hardparam},
	\qquad c_i=\mu g_i/3.
\]
Outside the packing event, each branch gains at most $Kr_i g_i\ell\le \gamma_i\xi_i\hardparam$ common queries, where $\gamma_i=2Kr_i g_i$ and $\xi_i\hardparam\ge1$, and the constants $c_i$ and $\gamma_i$ are independent of the $\xi_j$.

We choose the constants to bound the total height increase and to keep the preceding increase small relative to each step's failure exponent, requiring
\[
	\sum_{i=1}^T \gamma_i\xi_i<\tfrac12,\qquad
	\sum_{j<i}\gamma_j\xi_j<c_i\xi_i/2,
\]
where the second must hold at every step $i\in[T]$.
To this end, with $\gamma_{\max}=\max_i \gamma_i$ and $c_{\min}=\min_i c_i$, we choose the geometric ratio $0<\nu<1$ so that $\gamma_{\max}\nu/(1-\nu)<c_{\min}/2$. We then set $\xi_i=\zeta\nu^{T-i}$, choosing the scale $\zeta>0$ small enough that $\zeta \gamma_{\max}/(1-\nu)<1/2$. Indeed, the first bound follows by summing the geometric series, and the second follows from $\sum_{j<i}\gamma_j\xi_j\le \xi_i \gamma_{\max}\nu/(1-\nu)$.

Given earlier successful restrictions, the families at the common leaves are fixed and the new restriction is independent of them. Moreover, each query has at most $\hostwidth$ answers, so before step $i$ there are at most $\hostwidth^{\hardparam\sum_{j<i}\gamma_j\xi_j}$ leaves. Hence, a union bound gives conditional failure probability at most
\[
	\hostwidth^{\hardparam\sum_{j<i}\gamma_j\xi_j}\hostwidth^{-c_i\xi_i\hardparam}
	\le \hostwidth^{-c_i\xi_i\hardparam/2}.
\]
We then sum over the first step that fails to bound the total failure probability by $T\hostwidth^{-c'\hardparam}$, with $c'=\min_i c_i\xi_i/2>0$ depending only on $a,d,\maxdeg$.

If every step succeeds, the common height is at most $\hardparam\sum_i \gamma_i\xi_i<\hardparam/2$ and the output local height is at most $R=\bigO(1)$. Furthermore, for sufficiently large $\hardparam$, we have $\hardparam/2+R<\hardparam$, so appending the local trees computes $A$ under the restriction at height less than $\hardparam$. Recall that we sampled the restriction by iterating~\cref{def:restriction}, so $\pfail\le T\hostwidth^{-c'\hardparam}$.

With $W_T\ge\hostwidth^\mu$, we apply~\cref{lem:shallow-trees} and bound both conditioning factors by $\hostwidth^2$ to obtain a gap of at most
\[
	\hostwidth^2 T\hostwidth^{-c'\hardparam}\le \hostwidth^{-c'\hardparam/2}
\]
for all sufficiently large $\hostwidth$, since $\hardparam$ tends to infinity. In particular, with $\hostwidth=\permwidth$, $\hardparam=\pathlen$ and $\maxdeg=2$, we prove~\cref{thm:permutation-indistinguishability} with $c=c'/2$ depending only on the size exponent and depth bound. Similarly, with $\hardparam=\patternsize$, we prove~\cref{thm:component-parity} with a constant uniform over the connected patterns of maximum degree at most $\maxdeg$. The circuit model covers the list and matrix encodings, and we apply~\cref{lem:fix-coins} to extend the bounds to randomised circuits.

%% file: sections/consequences.tex
\section{Consequences and Limits}\label{sec:consequences}

We derive two corollaries of~\cref{thm:permutation-indistinguishability} and then compare our bounds with attacks that use more size, more depth or parity gates.

\subsection{Majorities and Planted Subsets}\label{sec:majority-planted}

Majority amplification fails in \ACzero{}, and even the majority of polynomially many constant-depth circuits differs from $\fix$ on some input.

\begin{corollary}[No Majority of Constant-Depth Distinguishers]\label{cor:majority}
	Let $a$ and $d$ be constants, and let $m$ be a polynomially bounded function. For all sufficiently large $\secparam$, no collection of circuits $\Distinguisher_1,\ldots,\Distinguisher_m$ on $\Sym_{\permwidth}^{\pathlen}$, each with at most $\secparam^a$ gates and depth at most $d$, has unweighted majority equal to $\fix$ on every input.
\end{corollary}

\begin{proof}
	Suppose that such circuits exist for infinitely many $\secparam$, and write $\lambda$ for the threshold of the majority, so that $\sum_j\Distinguisher_j(Q)\ge\lambda$ whenever $\fix(Q)=1$ and $\sum_j\Distinguisher_j(Q)\le\lambda-1$ whenever $\fix(Q)=0$. Now, when we take expectations under $\yesdist$ and $\nodist$, we find that the advantages of the $m$ circuits sum to at least $1$, so some $\Distinguisher_{j}$ has advantage at least $1/m$. Hence, if we choose such a $j=j(\secparam)$ for each of these $\secparam$, we obtain an \ACzero{} family with advantage at least $1/m(\secparam)$ infinitely often. Its circuits have at most $\permwidth^{a}$ gates since $\permwidth\ge\secparam$, so~\cref{thm:permutation-indistinguishability} bounds its advantage by $\permwidth^{-c\pathlen}$ for a constant $c>0$, and this bound is smaller than $1/m(\secparam)$ for large $\secparam$ because $\pathlen$ tends to infinity.
\end{proof}

The same bound gives hardness for planted subset problems, since if we add an edge from the target back to the source, the path of $1$ closes into a cycle if and only if the tuple is a yes-instance, and the label differences around this cycle sum to zero.

\begin{corollary}[Planted \texorpdfstring{$(\pathlen+1)$}{(k+1)}-XOR and \texorpdfstring{$(\pathlen+1)$}{(k+1)}-SUM]\label{cor:planted}
	Let $\pathlen$ and $\permwidth$ be functions of $\secparam$ with $\pathlen\to\infty$, $\pathlen=\permwidth^{o(1)}$ and $\secparam\le\permwidth\le\secparam^{b}$ for a constant $b$. Let $q=q(\secparam)\ge1$ be polynomially bounded, let $\mathbb{G}$ be either $\bits^q$ under \XOR{} or $\mathbb{Z}_{2^q}$ under addition, and let $L=\pathlen\permwidth+1$. In the planted distribution on $\mathbb{G}^L$, we choose a uniform set $S\subseteq[L]$ of size $\pathlen+1$ and then a uniform list $(d_1,\ldots,d_L)\in\mathbb{G}^L$ subject to $\sum_{e\in S}d_e=0$. For every randomised nonuniform \ACzero{} family $\Distinguisher$ that receives a list in $\mathbb{G}^L$ and outputs a bit, there is a constant $c>0$ such that the acceptance probabilities of $\Distinguisher$ under the planted distribution and under the uniform distribution on $\mathbb{G}^L$ differ by at most $\permwidth^{-c\pathlen}+2^{1-L}\le L^{-c\pathlen/2}$ for all sufficiently large $\secparam$.
\end{corollary}

\begin{proof}
	We turn a tuple into a list with a randomised \ACzero{} family $R$, and the corollary follows when we apply~\cref{thm:permutation-indistinguishability} to the composition of $\Distinguisher$ with $R$. Specifically, given $Q\in\Sym_{\permwidth}^{\pathlen}$, the family $R$ gives every vertex $v$ of $\layeredgraph{Q}$ an independent uniform label $r_v\in\mathbb{G}$, including the source. For each edge $e$ from $v$ to $v'$, it then sets $d_e=r_{v'}-r_v$ (the \XOR{} $r_{v'}\xor r_v$ in $\bits^q$). The family $R$ also adds one more edge $e^*$ from the target $t=(\pathlen,1)$ to the source $s=(0,1)$ with $d_{e^*}=r_s-r_t$. Next, we index the $\pathlen\permwidth+1=L$ edges of the resulting graph $H$ by $[L]$ in an order independent of $Q$, so that the edge that leaves $(i-1,u)$ gets the index of $(i,u)$ and $e^*$ gets the last index. After that, the family $R$ samples a permutation $\pi$ of $[L]$ with the corrected sampler of~\cref{fact:permutation-sampler} for $m=L$ and outputs the list whose entry at position $\pi(e)$ is $d_e$. We perform all lookups in constant depth and polynomial size using the circuits of~\cref{sec:permutation-circuits}. For example, to compute the entry at position $j$, we take the bitwise \OR{} over all edges $e$ of $[\pi(e)=j]\wedge d_e$. Similarly, to subtract two $q$-bit numbers modulo $2^q$, we add the two's complement using carry-lookahead addition in constant depth and polynomial size. These operations, together with the sampler, make $R$ a randomised \ACzero{} family.

	The map from the labels to the edge differences is a homomorphism from $\mathbb{G}^{V}$ to $\mathbb{G}^{L}$, where $V$ is the set of vertices of $H$. Under uniform vertex labels, the edge differences are uniform on the image of the homomorphism. Recall that, by~\cref{lem:key-graph}, the layered graph of the input tuple $Q$ is a disjoint union of $\permwidth$ paths. On each path, we can realise any list of differences by fixing the first vertex label and using the differences to determine the remaining labels. Now, if $\fix(Q)=0$, the edge $e^*$ joins the end $t$ of one path to the start $s$ of a different path, so $H$ is still a disjoint union of paths. Hence, we can realise any edge differences on $H$, so the image is all of $\mathbb{G}^L$.

	If $\fix(Q)=1$, the edge $e^*$ closes the path of $1$ into a cycle $C$ with $\pathlen+1$ edges. As a result, the differences around $C$ telescope to $0$, so every list in the image satisfies $\sum_{e\in C}d_e=0$. To realise any list with this zero sum, we determine the labels along the path of $1$ from the label of $s$ and the edge differences. Indeed, the zero sum makes the resulting label of $t$ consistent with the prescribed difference $d_{e^*}$.

	If $\pi$ were a uniform permutation independent of the labels, the output of $R$ on a no-instance would be uniform on $\mathbb{G}^L$. On a yes-instance, the set $\pi(C)$ would be a uniform subset of $[L]$ of size $\pathlen+1$. Moreover, given $\pi(C)$, the output would be uniform subject to a zero sum on $\pi(C)$, as in the planted distribution. However, the sampler is within statistical distance $2^{-L}$ of uniform, so by the data-processing inequality, $R(\yesdist)$ and $R(\nodist)$ are within $2^{-L}$ of the planted and of the uniform distribution, respectively. In addition, the composition $\Distinguisher\circ R$ is a randomised \ACzero{} family whose circuits have at most $\permwidth^{a'}$ gates and depth at most $d'$ for constants $a'$ and $d'$, since $\permwidth\ge\secparam$. With this in hand, when we apply~\cref{thm:permutation-indistinguishability} to this family, we obtain a constant $c>0$ such that $R(\yesdist)$ and $R(\nodist)$ give acceptance probabilities within $\permwidth^{-c\pathlen}$ of each other, and the triangle inequality gives the bound $\permwidth^{-c\pathlen}+2^{1-L}$. Furthermore, since $\pathlen=\permwidth^{o(1)}$, we have $\log L=(1+o(1))\log\permwidth$, so $\permwidth^{-c\pathlen}\le L^{-2c\pathlen/3}$, and $2^{1-L}$ is far smaller than $L^{-2c\pathlen/3}$, which gives the bound $L^{-c\pathlen/2}$ for all sufficiently large $\secparam$.
\end{proof}
In particular, with our parameters $\pathlen=\ceil{(\log\secparam)^{B_0}}$ and $\permwidth=(\pathlen+1)\secparam$, the list has length $L=\pathlen(\pathlen+1)\secparam+1$, so $\log L=\Theta(\log\secparam)$ and the planted set has size $\pathlen+1=\Theta((\log L)^{B_0})$. As a result, a circuit that tries every subset of this size has superpolynomial size $L^{\Theta(\pathlen)}$.

The corollary has content when $2^q$ is large compared with $\tbinom{L}{\pathlen+1}$, since for smaller $q$, a uniform list already contains many subsets of size $\pathlen+1$ with zero sum. Indeed, the indicators of zero sums for distinct subsets are pairwise independent, so the statistical distance between the two distributions is at most $(2^q/\tbinom{L}{\pathlen+1})^{1/2}$. For $q\ge L$, by contrast, a uniform list contains such a subset with probability at most $L^{\pathlen+1}2^{-L}$, so a circuit that tries every subset of size $\pathlen+1$ tells the two distributions apart.

\subsection{Sharpness and Larger Circuits}\label{sec:sharpness}

Our bounds are exponentially small in $\pathlen\log\permwidth$ and in $\patternsize\log\hostwidth$, and a guessing attack shows that these exponents are tight up to constant factors. The attack guesses the secret, checks the guess against the public key with a few lookups, and decrypts when the check passes.

\begin{proposition}[Guessing the Secret]\label{prop:guessing}
	For one-bit messages, there is a nonuniform family of constant-depth polynomial-size circuits whose \INDCPA{} advantage for the messages $0$ and $1$ under keys from key generation is at least $\tfrac12\permwidth^{1-\pathlen}$ for the path scheme of~\cref{sec:pke-construction}. For the incidence scheme of~\cref{sec:incidence-encryption}, there is such a family with advantage at least $\tfrac12\hostwidth^{1-\patternsize}$.
\end{proposition}

\begin{proof}
	For the path scheme, the secret path is determined by its interior points $x_1,\ldots,x_{\pathlen-1}$, one in each interior column, so there are at most $\permwidth^{\pathlen-1}$ candidates. Now, the circuit hardwires a candidate that is most likely under key generation, which is the secret path with probability at least $\permwidth^{1-\pathlen}$. Next, with $\pathlen$ parallel lookups, the circuit checks that $Q_1(1)=x_1$, that $Q_i(x_{i-1})=x_i$ for $2\le i\le\pathlen-1$ and that $Q_{\pathlen}(x_{\pathlen-1})=1$. Every vertex of the layered graph has one outgoing edge, so a passing check means that the candidate is the path of $1$, and the circuit then decrypts along it with~\cref{lem:block-parity}, while after a failed check it outputs a uniform bit. For the analysis, we write $\mathcal{S}$ for the event that the check passes, which is a function of the public key and has $\Prob[\mathcal{S}]\ge\permwidth^{1-\pathlen}$, so the circuit guesses the challenge bit with probability $\tfrac12+\tfrac12\Prob[\mathcal{S}]$.

	For the incidence scheme, the copy of the root is determined by its $\patternsize-1$ vertices outside colour $v_0$, so there are at most $\hostwidth^{\patternsize-1}$ candidates, and the circuit hardwires a most likely one, $(x_v)_{v\in V(\pattern)}$ with $x_{v_0}=1$. Next, for every edge $vw$ of $\pattern$, the circuit checks that $\pi_{vw}(x_v)=x_w$ with one lookup. If all checks pass, the candidate vertices are joined by host edges along every pattern edge, so they form a connected set with one vertex in each colour that contains $s$, and since $\pattern$ is connected, this set is the copy $C$ of $s$. The circuit then decrypts by~\cref{lem:block-parity} over the candidate, outputs a uniform bit when a check fails, and the same calculation as for the path scheme gives the bound.
\end{proof}

With $\pathlen=\patternsize=\ceil{(\log\secparam)^{B_0}}$ and widths polynomial in $\secparam$, both advantages are $2^{-\bigO((\log\secparam)^{B_0+1})}$, which matches our security bounds up to the constant in the exponent and rules out a bound of the form $2^{-\secparam^{\Omega(1)}}$ for either scheme.

The constant $c$ in~\cref{thm:permutation-indistinguishability} must depend on the size exponent $a$, as a block version of the guessing attack shows. Specifically, we split the $\pathlen$ layers into $b_0=\ceil{\pathlen/r}$ consecutive blocks of length at most $r$. For each block, an \OR{} over the at most $\permwidth^{r-1}$ choices of its interior points of an \AND{} of at most $r$ equalities checks that the block product fixes $1$, and an \AND{} over the blocks checks all of them at once. In the query model, every equality is the predicate of one query, so this circuit has depth three and size $\bigO(\pathlen\permwidth^{r-1})$. Under independent uniform permutations, the block products are independent and uniform, so all of them fix $1$ with probability $\permwidth^{-b_0}$, and this event implies that the whole product fixes $1$. Hence, it has probability $\permwidth^{1-b_0}$ under $\yesdist$ and probability $0$ under $\nodist$, so the circuit has advantage $\permwidth^{1-\ceil{\pathlen/r}}$. Its circuits have at most $\permwidth^{r}$ gates for large $\secparam$, so for $d\ge3$ the constant $c(a,d)$ is at most about $1/a$, and in particular it tends to zero as $a$ grows. Over the list encoding, each equality is an \AND{} of literals, which merges into the next layer.

\Cref{thm:permutation-indistinguishability} also requires a bound on the depth. Indeed, if we multiply the $\pathlen$ permutation matrices along a balanced binary tree, we compute $\fix$ with a circuit of depth $2\ceil{\log\pathlen}+\bigO(1)$ and size $\bigO(\pathlen\permwidth^3)$, and with $\pathlen=\ceil{(\log\secparam)^{B_0}}$ this depth is $\bigO(\log\log\secparam)$. In fact, an adversary of this depth can even compute all prefix products in parallel, recover the secret path and break the scheme. With depth four, size $\permwidth^{\bigO(\sqrt{\pathlen})}$ suffices, since we split the layers into at most $\ceil{\sqrt{\pathlen}}+1$ blocks of length at most $\ceil{\sqrt{\pathlen}}$, tabulate the endpoint relation of each block by enumerating its interior points, and enumerate the points between consecutive blocks. This size is superpolynomial for our length but far below the size $\permwidth^{\pathlen-1}$ of a circuit that enumerates every candidate path.

A similar attack applies to the incidence scheme, with the eccentricity of the root colour in the pattern in place of the length of the path. Specifically, let $\rho$ be the largest distance in $\pattern$ from the root colour $v_0$ to another colour, and fix for every colour $w$ a shortest path from $v_0$ to $w$ in $\pattern$. For each colour, the circuit enumerates the at most $\hostwidth^{\rho}$ sequences of indices along this path, tests their edges with neighbour queries and reads the label of the last vertex, which gives the label of the vertex of $C$ in colour $w$ in depth two. Block parity over the $\patternsize$ colours then decides whether the key is injective or lossy, and under an injective key the same sum over a ciphertext gives the message. This attack has constant depth and size $\hostwidth^{\bigO(\rho)}$, so its exponent is the radius of the pattern. For bounded-degree expanders, we have $\rho=\bigO(\log\patternsize)$, and the attack has quasipolynomial size $\hostwidth^{\bigO(\log\log\secparam)}$, so the incidence scheme with expanders falls to circuits of quasipolynomial size.

\subsection{Parity Gates and Larger Classes}\label{sec:parity-gates}

A single parity gate breaks the incidence scheme, because every column of $\incmat$ has two ones and so $\vec{1}^\top\incmat=0$. As a result, the sum of all labels of a public key equals $\vec{1}^\top\vec{b}=j$, which reveals whether the key is injective, and the sum of all bits of a ciphertext equals $\vec{1}^\top\vec{c}_i=\msg_i j$, which reveals the message under an injective key. Thus, the incidence scheme is insecure against $\class{AC^0[2]}$, the class of constant-depth circuits with parity gates, while for the path scheme the question is open.

Unconditional security against a class of circuits always needs a lower bound against that class, and for our reductions, this lower bound suffices. Indeed, our reductions from encryption and oblivious transfer to~\cref{thm:permutation-indistinguishability} compose the adversary with \ACzero{} circuits and fix random coins nonuniformly, so they apply to every nonuniform class of circuits that is closed under composition with \ACzero{} circuits. Thus, if~\cref{thm:permutation-indistinguishability} held for a larger class, such as $\class{AC^0[2]}$, our path scheme would be secure against that class with the same \ACzero{} algorithms.

%% file: sections/acknowledgments.tex
\begin{acknowledgements}
We thank Matteo Campanelli and Lawrence Roy for their detailed comments, which greatly improved the presentation of this paper. We are especially grateful to Haoxing Lin for many discussions on this work and for sharing with us a detailed written proof of the bound by whole-copy restrictions, on which our proof in~\cref{sec:lower-bounds} builds. He also pointed out that our lower bound gives average-case hardness for planted $k$-XOR and $k$-SUM, which we prove in~\cref{cor:planted}, and he suggested the questions on planted subsets that we raise in~\cref{sec:beyond}.
\end{acknowledgements}

%% file: sections/ai-disclosure.tex
\begin{aidisclosure}
	We developed the research question, the central approach, and the constructions, including the incidence scheme of~\cref{thm:incidence-encryption} and the approach to~\cref{thm:permutation-indistinguishability,thm:component-parity} through whole-copy restrictions. We proved~\cref{thm:encryption} and the results on lossiness, pseudorandomness, oblivious transfer, and two-party computation without the use of AI tools, and we verified these proofs ourselves. We subsequently used AI tools to prepare diagrams (including all TikZ figures in the paper), check the literature for potentially missing references, assist with \LaTeX{} typesetting (particularly tables and boxes describing our constructions), and revise the prose of the whole paper for grammar, readability, and clarity of exposition. In addition, AI tools drafted the proof of a supplementary result, the corollary on planted $k$-XOR and $k$-SUM in~\cref{cor:planted}, whose statement Haoxing Lin suggested to us, and an AI tool checked this proof independently, but our main results are independent of this corollary. We take full responsibility for the manuscript and all its claims; any remaining errors are our own.

	\begin{center}
		\begin{publicationtable}
			\begin{tabular}{lc}
				\toprule
				\TableAlternateRow \TableHead{Activity}                  & \TableHead{AI Used} \\
				\midrule
				\TableAlternateRow Asking the original research question & No                  \\
				\TableAlternateRow Coming up with the central approach   & No                  \\
				\TableAlternateRow Writing the full formal proofs        & Partially           \\
				\TableAlternateRow Writing and exposition                & Yes                 \\
				\TableAlternateRow Checking for errors                   & Yes                 \\
				\TableAlternateRow Other supporting tasks                & Yes                 \\
				\bottomrule
			\end{tabular}
		\end{publicationtable}
	\end{center}
\end{aidisclosure}

%% file: main.bbl
\newcommand{\etalchar}[1]{$^{#1}$}
\begin{thebibliography}{HMO{\etalchar{+}}19}

\bibitem[AIR01]{EC:AieIshRei01}
William Aiello, Yuval Ishai, and Omer Reingold.
\newblock Priced oblivious transfer: How to sell digital goods.
\newblock In Birgit Pfitzmann, editor, {\em Advances in Cryptology --
  {EUROCRYPT}~2001}, volume 2045 of {\em Lecture Notes in Computer Science},
  pages 119--135, Innsbruck, Austria, May~6--10, 2001. Springer Berlin
  Heidelberg, Germany.
\newblock \href {https://doi.org/10.1007/3-540-44987-6_8}
  {\path{doi:10.1007/3-540-44987-6_8}}.

\bibitem[Ajt83]{A83a}
Mikl{\'{o}}s Ajtai.
\newblock {$\Sigma^1_1$-Formulae on Finite Structures}.
\newblock {\em Annals of Pure and Applied Logic}, 24(1):1--48, 1983.
\newblock \href {https://doi.org/10.1016/0168-0072(83)90038-6}
  {\path{doi:10.1016/0168-0072(83)90038-6}}.

\bibitem[ASS{\etalchar{+}}24]{C:ASSVV24}
Shweta Agrawal, Sagnik Saha, Nikolaj~I. Schwartzbach, Akhil Vanukuri, and
  Prashant~Nalini Vasudevan.
\newblock k-{SUM} in the sparse regime: Complexity and applications.
\newblock In Leonid Reyzin and Douglas Stebila, editors, {\em Advances in
  Cryptology -- {CRYPTO}~2024, Part~II}, volume 14921 of {\em Lecture Notes in
  Computer Science}, pages 315--351, Santa Barbara, CA, USA, August~18--22,
  2024. Springer, Cham, Switzerland.
\newblock \href {https://doi.org/10.1007/978-3-031-68379-4_10}
  {\path{doi:10.1007/978-3-031-68379-4_10}}.

\bibitem[Bar86]{STOC:Barrington86}
David A.~Mix Barrington.
\newblock Bounded-width polynomial-size branching programs recognize exactly
  those languages in {$\text{NC}^1$}.
\newblock In {\em 18th Annual {ACM} Symposium on Theory of Computing}, pages
  1--5, Berkeley, CA, USA, May~28--30, 1986. {ACM} Press.
\newblock \href {https://doi.org/10.1145/12130.12131}
  {\path{doi:10.1145/12130.12131}}.

\bibitem[BBDP01]{AC:BBDP01}
Mihir Bellare, Alexandra Boldyreva, Anand Desai, and David Pointcheval.
\newblock Key-privacy in public-key encryption.
\newblock In Colin Boyd, editor, {\em Advances in Cryptology --
  {ASIACRYPT}~2001}, volume 2248 of {\em Lecture Notes in Computer Science},
  pages 566--582, Gold Coast, Australia, December~9--13, 2001. Springer Berlin
  Heidelberg, Germany.
\newblock \href {https://doi.org/10.1007/3-540-45682-1_33}
  {\path{doi:10.1007/3-540-45682-1_33}}.

\bibitem[BCR87]{C:BraCreRob86}
Gilles Brassard, Claude Cr{\'e}peau, and Jean-Marc Robert.
\newblock All-or-nothing disclosure of secrets.
\newblock In Andrew~M. Odlyzko, editor, {\em Advances in Cryptology --
  {CRYPTO}'86}, volume 263 of {\em Lecture Notes in Computer Science}, pages
  234--238, Santa Barbara, CA, USA, August 1987. Springer Berlin Heidelberg,
  Germany.
\newblock \href {https://doi.org/10.1007/3-540-47721-7_17}
  {\path{doi:10.1007/3-540-47721-7_17}}.

\bibitem[BGI08]{TCC:BihGorIsh08}
Eli Biham, Yaron~J. Goren, and Yuval Ishai.
\newblock Basing weak public-key cryptography on strong one-way functions.
\newblock In Ran Canetti, editor, {\em TCC~2008: 5th Theory of Cryptography
  Conference}, volume 4948 of {\em Lecture Notes in Computer Science}, pages
  55--72, San Francisco, CA, USA, March~19--21, 2008. Springer Berlin
  Heidelberg, Germany.
\newblock \href {https://doi.org/10.1007/978-3-540-78524-8_4}
  {\path{doi:10.1007/978-3-540-78524-8_4}}.

\bibitem[BHY09]{EC:BelHofYil09}
Mihir Bellare, Dennis Hofheinz, and Scott Yilek.
\newblock Possibility and impossibility results for encryption and commitment
  secure under selective opening.
\newblock In Antoine Joux, editor, {\em Advances in Cryptology --
  {EUROCRYPT}~2009}, volume 5479 of {\em Lecture Notes in Computer Science},
  pages 1--35, Cologne, Germany, April~26--30, 2009. Springer Berlin
  Heidelberg, Germany.
\newblock \href {https://doi.org/10.1007/978-3-642-01001-9_1}
  {\path{doi:10.1007/978-3-642-01001-9_1}}.

\bibitem[BIP98]{CC:BeaImpPit98}
Paul Beame, Russell Impagliazzo, and Toniann Pitassi.
\newblock Improved depth lower bounds for small distance connectivity.
\newblock {\em Computational Complexity}, 7(4):325--345, 1998.
\newblock \href {https://doi.org/10.1007/s000370050014}
  {\path{doi:10.1007/s000370050014}}.

\bibitem[BL16]{TCC:BogLee16}
Andrej Bogdanov and Chin~Ho Lee.
\newblock Homomorphic evaluation requires depth.
\newblock In Eyal Kushilevitz and Tal Malkin, editors, {\em TCC~2016-A: 13th
  Theory of Cryptography Conference, Part~I}, volume 9562 of {\em Lecture Notes
  in Computer Science}, pages 365--371, Tel Aviv, Israel, January~10--13, 2016.
  Springer Berlin Heidelberg, Germany.
\newblock \href {https://doi.org/10.1007/978-3-662-49096-9_15}
  {\path{doi:10.1007/978-3-662-49096-9_15}}.

\bibitem[BM09]{C:BarMah09}
Boaz Barak and Mohammad {Mahmoody-Ghidary}.
\newblock {Merkle} puzzles are optimal - an {$O(n^2)$}-query attack on any key
  exchange from a random oracle.
\newblock In Shai Halevi, editor, {\em Advances in Cryptology --
  {CRYPTO}~2009}, volume 5677 of {\em Lecture Notes in Computer Science}, pages
  374--390, Santa Barbara, CA, USA, August~16--20, 2009. Springer Berlin
  Heidelberg, Germany.
\newblock \href {https://doi.org/10.1007/978-3-642-03356-8_22}
  {\path{doi:10.1007/978-3-642-03356-8_22}}.

\bibitem[BRSV17]{STOC:BRSV17}
Marshall Ball, Alon Rosen, Manuel Sabin, and Prashant~Nalini Vasudevan.
\newblock Average-case fine-grained hardness.
\newblock In Hamed Hatami, Pierre McKenzie, and Valerie King, editors, {\em
  49th Annual {ACM} Symposium on Theory of Computing}, pages 483--496,
  Montreal, QC, Canada, June~19--23, 2017. {ACM} Press.
\newblock \href {https://doi.org/10.1145/3055399.3055466}
  {\path{doi:10.1145/3055399.3055466}}.

\bibitem[BRSV18]{C:BRSV18}
Marshall Ball, Alon Rosen, Manuel Sabin, and Prashant~Nalini Vasudevan.
\newblock Proofs of work from worst-case assumptions.
\newblock In Hovav Shacham and Alexandra Boldyreva, editors, {\em Advances in
  Cryptology -- {CRYPTO}~2018, Part~I}, volume 10991 of {\em Lecture Notes in
  Computer Science}, pages 789--819, Santa Barbara, CA, USA, August~19--23,
  2018. Springer, Cham, Switzerland.
\newblock \href {https://doi.org/10.1007/978-3-319-96884-1_26}
  {\path{doi:10.1007/978-3-319-96884-1_26}}.

\bibitem[CFGN96]{STOC:CFGN96}
Ran Canetti, Uriel Feige, Oded Goldreich, and Moni Naor.
\newblock Adaptively secure multi-party computation.
\newblock In {\em 28th Annual {ACM} Symposium on Theory of Computing}, pages
  639--648, Philadephia, PA, USA, May~22--24, 1996. {ACM} Press.
\newblock \href {https://doi.org/10.1145/237814.238015}
  {\path{doi:10.1145/237814.238015}}.

\bibitem[CG18]{TCC:CamGen18}
Matteo Campanelli and Rosario Gennaro.
\newblock Fine-grained secure computation.
\newblock In Amos Beimel and Stefan Dziembowski, editors, {\em TCC~2018: 16th
  Theory of Cryptography Conference, Part~II}, volume 11240 of {\em Lecture
  Notes in Computer Science}, pages 66--97, Panaji, India, November~11--14,
  2018. Springer, Cham, Switzerland.
\newblock \href {https://doi.org/10.1007/978-3-030-03810-6_3}
  {\path{doi:10.1007/978-3-030-03810-6_3}}.

\bibitem[CGH98]{STOC:CanGolHal98}
Ran Canetti, Oded Goldreich, and Shai Halevi.
\newblock The random oracle methodology, revisited (preliminary version).
\newblock In {\em 30th Annual {ACM} Symposium on Theory of Computing}, pages
  209--218, Dallas, TX, USA, May~23--26, 1998. {ACM} Press.
\newblock \href {https://doi.org/10.1145/276698.276741}
  {\path{doi:10.1145/276698.276741}}.

\bibitem[{Cla}26]{CA26}
{Claude (Anthropic)}.
\newblock A {$2^{o(n)}$} time algorithm for {$3$-SAT}.
\newblock Research manuscript and Lean formalization, October 2026.
\newblock Accessed October 29, 2026.
\newblock URL:
  \url{https://github.com/anthropics/formal-math/blob/main/eth/paper.pdf}.

\bibitem[CM87]{CM87a}
Stephen~A. Cook and Pierre McKenzie.
\newblock Problems complete for deterministic logarithmic space.
\newblock {\em Journal of Algorithms}, 8(3):385--394, 1987.
\newblock \href {https://doi.org/10.1016/0196-6774(87)90018-6}
  {\path{doi:10.1016/0196-6774(87)90018-6}}.

\bibitem[CM97]{C:CacMau97}
Christian Cachin and Ueli~M. Maurer.
\newblock Unconditional security against memory-bounded adversaries.
\newblock In Burton~S. Kaliski, Jr., editor, {\em Advances in Cryptology --
  {CRYPTO}'97}, volume 1294 of {\em Lecture Notes in Computer Science}, pages
  292--306, Santa Barbara, CA, USA, August~17--21, 1997. Springer Berlin
  Heidelberg, Germany.
\newblock \href {https://doi.org/10.1007/BFb0052243}
  {\path{doi:10.1007/BFb0052243}}.

\bibitem[COST16]{STOC:COST16}
Xi~Chen, Igor~Carboni Oliveira, Rocco~A. Servedio, and Li-Yang Tan.
\newblock Near-optimal small-depth lower bounds for small distance
  connectivity.
\newblock In Daniel Wichs and Yishay Mansour, editors, {\em 48th Annual {ACM}
  Symposium on Theory of Computing}, pages 612--625, Cambridge, MA, USA,
  June~18--21, 2016. {ACM} Press.
\newblock \href {https://doi.org/10.1145/2897518.2897534}
  {\path{doi:10.1145/2897518.2897534}}.

\bibitem[DN00]{C:DamNie00}
Ivan Damg{\aa}rd and Jesper~Buus Nielsen.
\newblock Improved non-committing encryption schemes based on a general
  complexity assumption.
\newblock In Mihir Bellare, editor, {\em Advances in Cryptology --
  {CRYPTO}~2000}, volume 1880 of {\em Lecture Notes in Computer Science}, pages
  432--450, Santa Barbara, CA, USA, August~20--24, 2000. Springer Berlin
  Heidelberg, Germany.
\newblock \href {https://doi.org/10.1007/3-540-44598-6_27}
  {\path{doi:10.1007/3-540-44598-6_27}}.

\bibitem[DVV16]{C:DegVaiVas16}
Akshay Degwekar, Vinod Vaikuntanathan, and Prashant~Nalini Vasudevan.
\newblock Fine-grained cryptography.
\newblock In Matthew Robshaw and Jonathan Katz, editors, {\em Advances in
  Cryptology -- {CRYPTO}~2016, Part~III}, volume 9816 of {\em Lecture Notes in
  Computer Science}, pages 533--562, Santa Barbara, CA, USA, August~14--18,
  2016. Springer Berlin Heidelberg, Germany.
\newblock \href {https://doi.org/10.1007/978-3-662-53015-3_19}
  {\path{doi:10.1007/978-3-662-53015-3_19}}.

\bibitem[EWT19]{AC:EgaWanTan19}
Shohei Egashira, Yuyu Wang, and Keisuke Tanaka.
\newblock Fine-grained cryptography revisited.
\newblock In Steven~D. Galbraith and Shiho Moriai, editors, {\em Advances in
  Cryptology -- {ASIACRYPT}~2019, Part~III}, volume 11923 of {\em Lecture Notes
  in Computer Science}, pages 637--666, Kobe, Japan, December~8--12, 2019.
  Springer, Cham, Switzerland.
\newblock \href {https://doi.org/10.1007/978-3-030-34618-8_22}
  {\path{doi:10.1007/978-3-030-34618-8_22}}.

\bibitem[FSS81]{FOCS:FurSaxSip81}
Merrick~L. Furst, James~B. Saxe, and Michael Sipser.
\newblock Parity, circuits, and the polynomial-time hierarchy.
\newblock In {\em 22nd Annual Symposium on Foundations of Computer Science},
  pages 260--270, Nashville, TN, USA, October~28--30, 1981. {IEEE} Computer
  Society Press.
\newblock \href {https://doi.org/10.1109/SFCS.1981.35}
  {\path{doi:10.1109/SFCS.1981.35}}.

\bibitem[GHH26]{GHH26}
Yiming Gao, Xuyuan Han, and Honggang Hu.
\newblock Provable subexponential algorithms for {NIST} third-round lattice
  families.
\newblock arXiv preprint arXiv:2610.11254, October 2026.
\newblock Version 1, October 8, 2026.
\newblock URL: \url{https://arxiv.org/abs/2610.11254v1}.

\bibitem[GMW87]{STOC:GolMicWig87}
Oded Goldreich, Silvio Micali, and Avi Wigderson.
\newblock How to play any mental game or {A} completeness theorem for protocols
  with honest majority.
\newblock In Alfred Aho, editor, {\em 19th Annual {ACM} Symposium on Theory of
  Computing}, pages 218--229, New York City, NY, USA, May~25--27, 1987. {ACM}
  Press.
\newblock \href {https://doi.org/10.1145/28395.28420}
  {\path{doi:10.1145/28395.28420}}.

\bibitem[Gol04]{Goldreich04}
Oded Goldreich.
\newblock {\em Foundations of Cryptography: Basic Applications}, volume~2.
\newblock Cambridge University Press, Cambridge, UK, 2004.
\newblock \href {https://doi.org/10.1017/CBO9780511721656}
  {\path{doi:10.1017/CBO9780511721656}}.

\bibitem[GY26]{GY26a}
Ziyi Guan and Eylon Yogev.
\newblock {Witness Encryption from Merkle Puzzles}.
\newblock Cryptology {ePrint} Archive, Paper 2026/3124, 2026.
\newblock URL: \url{https://eprint.iacr.org/2026/3124}.

\bibitem[H{\r a}s86]{STOC:Hastad86}
Johan H{\r a}stad.
\newblock Almost optimal lower bounds for small depth circuits.
\newblock In {\em 18th Annual {ACM} Symposium on Theory of Computing}, pages
  6--20, Berkeley, CA, USA, May~28--30, 1986. {ACM} Press.
\newblock \href {https://doi.org/10.1145/12130.12132}
  {\path{doi:10.1145/12130.12132}}.

\bibitem[HGH26]{HGH26}
Xuyuan Han, Yiming Gao, and Honggang Hu.
\newblock A provable subexponential-time algorithm for {LWE} from {$n+o(n)$}
  samples via {Wagner}-style {Gaussian} sampling.
\newblock Cryptology {ePrint} Archive, Paper 2026/2261, 2026.
\newblock URL: \url{https://eprint.iacr.org/2026/2261}.

\bibitem[HMO{\etalchar{+}}19]{ITCS:HMORY19}
Iftach Haitner, Noam Mazor, Rotem Oshman, Omer Reingold, and Amir Yehudayoff.
\newblock On the communication complexity of key-agreement protocols.
\newblock In Avrim Blum, editor, {\em ITCS 2019: 10th Innovations in
  Theoretical Computer Science Conference}, volume 124, pages 40:1--40:16, San
  Diego, CA, USA, January~10--12, 2019. Leibniz International Proceedings in
  Informatics (LIPIcs).
\newblock \href {https://doi.org/10.4230/LIPIcs.ITCS.2019.40}
  {\path{doi:10.4230/LIPIcs.ITCS.2019.40}}.

\bibitem[HMYZ23]{TCC:HMYZ23}
Mi-Ying~(Miryam) Huang, Xinyu Mao, Guangxu Yang, and Jiapeng Zhang.
\newblock Communication lower bounds of key-agreement protocols via density
  increment arguments.
\newblock In Guy~N. Rothblum and Hoeteck Wee, editors, {\em TCC~2023: 21st
  Theory of Cryptography Conference, Part~III}, volume 14371 of {\em Lecture
  Notes in Computer Science}, pages 185--206, Taipei, Taiwan,
  November~29~--~December~2, 2023. Springer, Cham, Switzerland.
\newblock \href {https://doi.org/10.1007/978-3-031-48621-0_7}
  {\path{doi:10.1007/978-3-031-48621-0_7}}.

\bibitem[Hå14]{SICOMP:Hastad14b}
Johan Håstad.
\newblock On the correlation of parity and small-depth circuits.
\newblock {\em SIAM Journal on Computing}, 43(5):1699--1708, 2014.
\newblock \href {https://doi.org/10.1137/120897432}
  {\path{doi:10.1137/120897432}}.

\bibitem[IMP12]{SODA:ImpMatPat12}
Russell Impagliazzo, William Matthews, and Ramamohan Paturi.
\newblock A satisfiability algorithm for {AC0}.
\newblock In Yuval Rabani, editor, {\em 23rd Annual {ACM}-{SIAM} Symposium on
  Discrete Algorithms}, pages 961--972, Kyoto, Japan, January~17--19, 2012.
  {ACM-SIAM}.

\bibitem[IR89]{STOC:ImpRud89}
Russell Impagliazzo and Steven Rudich.
\newblock Limits on the provable consequences of one-way permutations.
\newblock In {\em 21st Annual {ACM} Symposium on Theory of Computing}, pages
  44--61, Seattle, WA, USA, May~15--17, 1989. {ACM} Press.
\newblock \href {https://doi.org/10.1145/73007.73012}
  {\path{doi:10.1145/73007.73012}}.

\bibitem[Kil88]{STOC:Kilian88}
Joe Kilian.
\newblock Founding cryptography on oblivious transfer.
\newblock In {\em 20th Annual {ACM} Symposium on Theory of Computing}, pages
  20--31, Chicago, IL, USA, May~2--4, 1988. {ACM} Press.
\newblock \href {https://doi.org/10.1145/62212.62215}
  {\path{doi:10.1145/62212.62215}}.

\bibitem[Lin26]{L26}
Haoxing Lin.
\newblock {Fine-Grained {AC}$^0$ Lower Bounds for $k$-{OV}, $k$-{XOR}, and
  $k$-{SUM} via Colored Subgraph Isomorphism}, 2026.
\newblock \href {https://arxiv.org/abs/2608.08578} {\path{arXiv:2608.08578}},
  \href {https://doi.org/10.48550/arXiv.2608.08578}
  {\path{doi:10.48550/arXiv.2608.08578}}.

\bibitem[LLW19]{C:LaVLinWil19}
Rio LaVigne, Andrea Lincoln, and Virginia~Vassilevska Williams.
\newblock Public-key cryptography in the fine-grained setting.
\newblock In Alexandra Boldyreva and Daniele Micciancio, editors, {\em Advances
  in Cryptology -- {CRYPTO}~2019, Part~III}, volume 11694 of {\em Lecture Notes
  in Computer Science}, pages 605--635, Santa Barbara, CA, USA, August~18--22,
  2019. Springer, Cham, Switzerland.
\newblock \href {https://doi.org/10.1007/978-3-030-26954-8_20}
  {\path{doi:10.1007/978-3-030-26954-8_20}}.

\bibitem[LV26]{LV26a}
Haoxing Lin and Prashant~Nalini Vasudevan.
\newblock Provably subexponential algorithms for bounded-error {LWE} with few
  samples.
\newblock arXiv preprint arXiv:2610.13043, October 2026.
\newblock Version 1, October 9, 2026.
\newblock URL: \url{https://arxiv.org/abs/2610.13043v1}.

\bibitem[Mau92]{JC:Maurer92b}
Ueli~M. Maurer.
\newblock Conditionally-perfect secrecy and a provably-secure randomized
  cipher.
\newblock {\em Journal of Cryptology}, 5(1):53--66, January 1992.
\newblock \href {https://doi.org/10.1007/BF00191321}
  {\path{doi:10.1007/BF00191321}}.

\bibitem[Mer78]{M78}
Ralph~C. Merkle.
\newblock {Secure Communications over Insecure Channels}.
\newblock {\em Communications of the {ACM}}, 21(4):294--299, 1978.
\newblock \href {https://doi.org/10.1145/359460.359473}
  {\path{doi:10.1145/359460.359473}}.

\bibitem[MV91]{STOC:MatVis91}
Yossi Matias and Uzi Vishkin.
\newblock Converting high probability into nearly-constant time-with
  applications to parallel hashing (extended abstract).
\newblock In {\em 23rd Annual {ACM} Symposium on Theory of Computing}, pages
  307--316, New Orleans, LA, USA, May~6--8, 1991. {ACM} Press.
\newblock \href {https://doi.org/10.1145/103418.103453}
  {\path{doi:10.1145/103418.103453}}.

\bibitem[NP01]{SODA:NaoPin01}
Moni Naor and Benny Pinkas.
\newblock Efficient oblivious transfer protocols.
\newblock In S.~Rao Kosaraju, editor, {\em 12th Annual {ACM}-{SIAM} Symposium
  on Discrete Algorithms}, pages 448--457, Washington, DC, USA, January~7--9,
  2001. {ACM-SIAM}.

\bibitem[{Ope}26]{O26a}
{OpenAI}.
\newblock The exponential time hypothesis is false.
\newblock Research manuscript and Lean formalization, October 2026.
\newblock October 25 version; publicly released October 26, 2026.
\newblock URL:
  \url{https://github.com/openai/math/blob/main/preprints/The-Exponential-Time-Hypothesis-is-False-October-25-2026/paper.pdf}.

\bibitem[PW08]{STOC:PeiWat08}
Chris Peikert and Brent Waters.
\newblock Lossy trapdoor functions and their applications.
\newblock In Richard~E. Ladner and Cynthia Dwork, editors, {\em 40th Annual
  {ACM} Symposium on Theory of Computing}, pages 187--196, Victoria, BC,
  Canada, May~17--20, 2008. {ACM} Press.
\newblock \href {https://doi.org/10.1145/1374376.1374406}
  {\path{doi:10.1145/1374376.1374406}}.

\bibitem[Ros14]{STOC:Rossman14}
Benjamin Rossman.
\newblock Formulas vs. circuits for small distance connectivity.
\newblock In David~B. Shmoys, editor, {\em 46th Annual {ACM} Symposium on
  Theory of Computing}, pages 203--212, New York, NY, USA, May~31~--~June~3,
  2014. {ACM} Press.
\newblock \href {https://doi.org/10.1145/2591796.2591828}
  {\path{doi:10.1145/2591796.2591828}}.

\bibitem[Sha49]{Shannon49}
Claude~E. Shannon.
\newblock Communication theory of secrecy systems.
\newblock {\em Bell Systems Technical Journal}, 28(4):656--715, 1949.

\bibitem[vAH04]{EC:vAhHop04}
Luis von Ahn and Nicholas~J. Hopper.
\newblock Public-key steganography.
\newblock In Christian Cachin and Jan Camenisch, editors, {\em Advances in
  Cryptology -- {EUROCRYPT}~2004}, volume 3027 of {\em Lecture Notes in
  Computer Science}, pages 323--341, Interlaken, Switzerland, May~2--6, 2004.
  Springer Berlin Heidelberg, Germany.
\newblock \href {https://doi.org/10.1007/978-3-540-24676-3_20}
  {\path{doi:10.1007/978-3-540-24676-3_20}}.

\bibitem[Vio10]{FOCS:Viola10}
Emanuele Viola.
\newblock The complexity of distributions.
\newblock In {\em 51st Annual Symposium on Foundations of Computer Science},
  pages 202--211, Las Vegas, NV, USA, October~23--26, 2010. {IEEE} Computer
  Society Press.
\newblock \href {https://doi.org/10.1109/FOCS.2010.27}
  {\path{doi:10.1109/FOCS.2010.27}}.

\bibitem[WP22]{AC:WanPan22}
Yuyu Wang and Jiaxin Pan.
\newblock Unconditionally secure {NIZK} in the fine-grained setting.
\newblock In Shweta Agrawal and Dongdai Lin, editors, {\em Advances in
  Cryptology -- {ASIACRYPT}~2022, Part~II}, volume 13792 of {\em Lecture Notes
  in Computer Science}, pages 437--465, Taipei, Taiwan, December~5--9, 2022.
  Springer, Cham, Switzerland.
\newblock \href {https://doi.org/10.1007/978-3-031-22966-4_15}
  {\path{doi:10.1007/978-3-031-22966-4_15}}.

\end{thebibliography}
